\documentclass[format=acmsmall,review=false,nonacm]{acmart}
\renewcommand\footnotetextcopyrightpermission[1]{}
\usepackage{booktabs,amsmath}
\usepackage{iftex}
\ifPDFTeX
  \usepackage{amssymb}
\fi
\setcitestyle{authoryear}
\title[Optimistic Multiplicative Weights in Zero-Sum Games]{Optimistic Multiplicative Weights in Zero-Sum Games: Linear Convergence and Sharp Optimism Thresholds}
\author{Michael Sullins}
\affiliation{%
  \institution{University of Illinois Chicago}
  \city{Chicago}
  \state{Illinois}
  \country{USA}}
\email{sullins2@uic.edu}

\newcommand{\Gap}{\operatorname{Gap}}
\newcommand{\KL}{\operatorname{KL}}
\newcommand{\MW}{\operatorname{MW}}
\theoremstyle{acmplain}
\newtheorem{mainthm}{Theorem}
\newtheorem{maincor}{Corollary}
\newtheorem{mainprop}{Proposition}
\newtheorem{mainlemma}{Lemma}
\begin{abstract}
Optimistic Multiplicative Weights Update (OMWU) is a fundamental algorithm for learning in two-player zero-sum games. Prior work established linear last-iterate convergence under uniqueness of the Nash equilibrium \citep{wei} and asymptotic convergence without uniqueness \citep{orabo}. Resolving the conjecture of \citet{wei}, we establish linear last-iterate convergence without uniqueness for simultaneous OMWU in finite two-player zero-sum matrix games and extend this result to alternating updates under explicit sufficient learning-rate conditions. We show that OMWU converges to a strictly complementary equilibrium in the relative interior of the Nash set, ensuring exponential decay of the probabilities of unused actions.

We characterize exactly how much optimism is necessary for convergence. Let $\lambda_X,\lambda_Y\geq 0$ be the players' prediction strengths, where zero gives ordinary multiplicative weights and one gives standard OMWU. For fixed prediction strengths, convergence in every game with payoffs in $[-1,1]$ from every strictly positive initialization is guaranteed for all sufficiently small positive learning rates if and only if $\lambda_X+\lambda_Y>1$ under simultaneous updates or $\lambda_X+\lambda_Y>0$ under alternating updates. We give explicit sufficient learning-rate thresholds throughout both regions.

For two-player zero-sum extensive-form games with perfect recall, we establish linear last-iterate convergence without uniqueness for Kernelized OMWU (KOMWU), equivalently formulated as optimistic mirror descent with unit-weight dilated entropy. The matrix-game optimism thresholds and sufficient learning-rate conditions extend to both update orders, independently of game-tree size and depth. Beyond realization plans, we establish linear convergence of behavioral strategies at every information set, including those with vanishing own reach probability.
\end{abstract}

\begin{document}
\maketitle
\hypersetup{pdfauthor={Michael Sullins}}
\section{Introduction}
Multiplicative Weights Update (MWU) is one of the fundamental algorithms in online learning and algorithmic game theory. In two-player zero-sum games, when both players employ no-regret learning algorithms such as MWU, their time-averaged strategies approach the set of Nash equilibria \citep{fs}. However, the strategies played at individual iterations need not converge and may instead oscillate indefinitely. This distinction between \emph{average-iterate convergence} and \emph{last-iterate convergence} has motivated considerable interest in developing and understanding learning algorithms whose current strategies approach equilibrium.

Optimism has been used to accelerate convergence of average strategies in zero-sum games \citep{rs} and to obtain faster regret guarantees in multiplayer games \citep{syr}. Optimistic Multiplicative Weights Update (OMWU) incorporates a prediction of future utilities based on previously observed utilities, while retaining the basic multiplicative structure of MWU. \citet{dp} established asymptotic last-iterate convergence of OMWU in two-player zero-sum matrix games with a unique Nash equilibrium. \citet{wei} subsequently established linear convergence under the same uniqueness assumption and conjectured that this assumption could be relaxed. More recently, \citet{orabo} established asymptotic convergence without uniqueness in smooth convex-concave saddle-point problems. Whether OMWU achieves linear convergence without uniqueness remains unresolved.

We resolve the conjecture of \citet{wei}, establishing linear last-iterate convergence of simultaneous OMWU without assuming uniqueness of the Nash equilibrium. We extend this result to alternating updates. Moreover, we characterize exactly how much optimism is necessary for convergence under each update order and extend our results to extensive-form games.

\subsection{Linear Convergence Without Uniqueness}\label{introlinear}
Multiple Nash equilibria introduce a fundamental difficulty: different equilibria may admit different local convergence rates. Consider the game
\[
 A=\begin{pmatrix}0&0\\1&-1\end{pmatrix},
\]
where the row player minimizes and the column player maximizes the expected payoff. Let $p$ denote the probability assigned to the second row and $q$ the probability assigned to the first column. The expected payoff is $p(2q-1)$. The row player guarantees at most zero exactly when $p=0$, and the column player guarantees at least zero exactly when $q\ge1/2$. Hence the value is zero and the Nash set is
\[
 \mathcal Z=\{(p,q):p=0,\ 1/2\le q\le1\}.
\]
Although the second row receives zero probability at every Nash equilibrium, it is strictly suboptimal when $q>1/2$ and remains a best response when $q=1/2$. At $q=1$ the unused second column is a best response. Strict complementarity (strict suboptimality of all unused actions) holds precisely in the relative interior, $1/2<q<1$.

Suppose that OMWU from a strictly positive initialization converges to $(0,q^*)$. At iteration $t$, the utility of the first row minus that of the second row is $2q_t-1$, and the corresponding predicted utility difference is $2q_t-1+2\lambda_X(q_t-q_{t-1})$, where $\lambda_X$ is the row player's prediction strength. This tends to $2q^*-1$. If $q^*>1/2$, the multiplicative update eliminates the second row exponentially. If instead $q^*=1/2$, the per-iteration change in its log probability ratio tends to zero, precluding exponential decay (Section~\ref{mainrateobstacle}).

In general, even one action that receives zero limiting probability while remaining a best response prevents linear convergence. We must therefore understand which equilibrium OMWU selects, not merely show that it converges.

Our main observation is that the dynamics themselves rule out these problematic limiting equilibria. We establish that every action receiving positive probability in at least one Nash equilibrium retains positive probability at the limiting equilibrium, while every remaining action is strictly suboptimal against the limiting opponent strategy. Consequently, OMWU converges to a strictly complementary Nash equilibrium in the relative interior of the Nash equilibrium set.

The central difficulty is establishing strict suboptimality of the disappearing actions. Suppose that an action disappears while remaining a best response at the limiting equilibrium. Although the utility of a supported action minus that of the disappearing action approaches zero, the logarithmic form of the multiplicative update requires the cumulative difference to diverge to $+\infty$. We exploit the zero-sum structure of the game to relate these cumulative utility differences to changes in the strategies over supported actions. Through two complementary comparison arguments, we show that the required divergence is impossible.

Strict complementarity ensures that unused actions disappear exponentially. Relating the remaining distance to equilibrium to the movements of the supported strategies and the probabilities of unused actions then yields linear convergence of the entire profile.

For standard OMWU in games with payoffs in $[-1,1]$, our analysis establishes linear convergence from every strictly positive initialization whenever
\[
 \begin{cases}
 \sqrt{\eta_X\eta_Y}\le 1/2,&\text{under simultaneous updates},\\
 \sqrt{\eta_X\eta_Y}<2/3,&\text{under alternating updates},
 \end{cases}
\]
where $\eta_X,\eta_Y>0$ are the players' learning rates. In both cases, the current strategies converge linearly to a single Nash equilibrium, and the last-iterate Nash gap converges linearly to zero.

\subsection{How Much Optimism Is Necessary?}
While standard OMWU incorporates a full prediction based on the most recent change in utilities, it is natural to ask whether this amount of optimism is necessary for convergence.

To study this question, we introduce a prediction strength $\lambda\ge0$ into the multiplicative update. For a player with utility vectors $g_t$ and learning rate $\eta>0$, the update takes the form
\[
 p_{t+1,i}\propto p_{t,i}\exp\big(\eta[g_{t,i}+\lambda(g_{t,i}-g_{t-1,i})]\big).
\]
Taking $\lambda=0$ recovers ordinary MWU, while taking $\lambda=1$ recovers standard OMWU. Intermediate values correspond to weaker predictions, and values greater than one place greater emphasis on recent changes in utilities.

We allow the two players to employ different prediction strengths, $\lambda_X$ and $\lambda_Y$, and study both simultaneous and alternating updates. Our results reveal a fundamental difference between these update orders.

For fixed prediction strengths, all sufficiently small positive learning rates guarantee last-iterate convergence in every finite two-player zero-sum matrix game if and only if
\[
 \boxed{\begin{array}{ll}
 \lambda_X+\lambda_Y>1,&\text{under simultaneous updates},\\
 \lambda_X+\lambda_Y>0,&\text{under alternating updates}.
 \end{array}}
\]
Theorem~\ref{cut} in Appendix~\ref{rate} provides explicit sufficient learning rates, depending only on the strengths and update order, that guarantee linear convergence to a single strictly complementary Nash equilibrium.

Thus, when both players employ the same prediction strength, simultaneous updates require more than half prediction, whereas alternating updates require only a strictly positive prediction strength. More remarkably, under alternating updates, an arbitrarily small amount of optimism from just one player suffices, even when the other player uses ordinary MWU.

Our analysis explains this difference through the timing of the players' updates. Under simultaneous play, both players respond to the same previously observed strategy profile. Under alternating play, the second player observes the first player's newly updated strategy before making its own update. We show that incorporating this more recent information contributes an additional decrease to the potential governing the joint dynamics. This additional contribution accounts for the exact difference between the two prediction thresholds.

We establish necessity through two counterexamples. For simultaneous updates, we construct a single $9\times4$ game in which, from repeated uniform initialization, the Nash gap remains bounded away from zero whenever $\lambda_X+\lambda_Y\le1$, regardless of the positive learning rates. For alternating updates without optimism, we construct $2\times2$ games exhibiting nonconstant periodic trajectories from repeated uniform initialization for any prescribed positive learning rates. Together, these results characterize exactly when adding optimism to MWU guarantees last-iterate convergence for sufficiently small learning rates.

\subsection{Learning-Rate Guarantees}
In addition to determining how much optimism is necessary, we investigate the learning rates for which convergence is guaranteed.

Our explicit sufficient learning-rate conditions are independent of the number of actions and cover both prediction-strength regions, including unequal strengths and, under alternation, arbitrarily small positive prediction by just one player. For equal alternating prediction strengths $\lambda_X=\lambda_Y=\lambda\ge1/2$, linear convergence holds whenever $\sqrt{\eta_X\eta_Y}<2/(1+2\lambda)$.

\subsection{Extension to Extensive-Form Games}
The question of linear convergence without uniqueness is also important beyond matrix games. Extensive-form games provide a representation for sequential decision-making under imperfect information, where the exponential size of the equivalent normal-form game makes directly applying normal-form learning algorithms impractical.

\citet{lee} established linear last-iterate convergence of Dilated Optimistic Multiplicative Weights Update (DOMWU) in two-player zero-sum extensive-form games with perfect recall, assuming a unique sequence-form Nash equilibrium and using dilation weights chosen to ensure strong convexity in the Euclidean norm. \citet{komwu} subsequently introduced Kernelized Optimistic Multiplicative Weights Update (KOMWU), which efficiently simulates OMWU in extensive-form games without explicitly constructing their normal-form representations. Their linear convergence guarantee, however, requires uniqueness in the induced normal-form game, a potentially stronger condition than uniqueness in the original extensive-form representation. \citet[Section~5.3]{komwu} explicitly observed that resolving the conjecture of \citet{wei} would establish linear convergence of KOMWU without uniqueness.

Our matrix-game results resolve this outstanding question. KOMWU admits an equivalent formulation as optimistic mirror descent with unit-weight dilated entropy in sequence form \citep{bai,dilent}. Both formulations produce the same realization-plan iterates as normal-form OMWU when initialized correspondingly and run with the same learning rates, prediction strengths, and update order. Our convergence guarantees thus transfer to KOMWU in arbitrary finite two-player zero-sum extensive-form games with perfect recall, without assuming a unique equilibrium. Our guarantees cover both simultaneous and alternating updates, retain the same exact prediction thresholds as in matrix games, and establish sufficient learning-rate conditions independent of the number of information sets, the number of available actions, and the depth of the game tree.

We further establish convergence at the level of behavioral strategies. This requires an additional argument: convergence of realization plans does not necessarily imply convergence of the local strategies at information sets where a player's own realization probability approaches zero. By analyzing the multiplicative updates over complete assignments of actions to information sets, we establish that the behavioral strategy at every information set converges linearly, including those with vanishing own reach probability.

\subsection{Summary of Contributions}
Our results provide a more complete characterization of optimistic multiplicative weights dynamics in two-player zero-sum games:
\begin{itemize}
 \item \textbf{Linear last-iterate convergence without uniqueness.} We resolve the conjecture of \citet{wei} for simultaneous OMWU and establish the analogous result for alternating updates, proving linear convergence to a single strictly complementary Nash equilibrium (Theorem~\ref{standard}, Section~\ref{overview}).
 \item \textbf{Exact prediction thresholds.} We characterize the prediction strengths necessary and sufficient for last-iterate convergence at sufficiently small learning rates, revealing a fundamental difference between simultaneous and alternating updates (Theorem~\ref{threshold}, Section~\ref{mainprediction}).
 \item \textbf{Learning-rate guarantees.} We establish explicit, game-size-independent sufficient learning rates for every prediction-strength pair in the guaranteed regions of both update orders (Theorem~\ref{cut}, Appendix~\ref{mainrates}).
 \item \textbf{Extensive-form games.} We prove linear convergence without uniqueness for KOMWU and its equivalent sequence-form formulation, including behavioral convergence at information sets with vanishing own reach (Theorem~\ref{efgth}, Section~\ref{mainextensive}).
\end{itemize}

\section{Related Work}
\subsection{Last-Iterate Convergence of OMWU}
Table~\ref{tab:prior} summarizes the closest convergence guarantees for standard simultaneous OMWU.

\begin{table}[htbp]
\caption{Last-iterate convergence of standard simultaneous OMWU in two-player zero-sum matrix games. Numerical learning-rate conditions assume payoffs in $[-1,1]$ and a common learning rate.}
\label{tab:prior}
\small
\begin{tabular*}{\linewidth}{@{}l@{\extracolsep{\fill}}lll@{}}
\toprule
Work & Equilibrium assumption & Learning rate & Convergence\\\midrule
\citet{dp} & Unique & Game-dependent & Asymptotic\\
\citet{wei} & Unique & $\eta\le1/8$ & Linear\\
\citet{laz} & Unique, interior & Game-dependent & Linear\\
\citet{orabo} & None & $\eta<1/3$ & Asymptotic\\
\textbf{This work} & \textbf{None} & $\boldsymbol{\eta\le1/2}$ & \textbf{Linear}\\\bottomrule
\end{tabular*}
\end{table}

\citet{dp} established last-iterate convergence under uniqueness through a combination of KL divergence estimates and local stability analysis. \citet{wei} subsequently established linear convergence and presented numerical evidence suggesting that uniqueness could be relaxed. \citet{laz} obtained improved dependence on game-specific parameters for games admitting a unique interior equilibrium.

\citet{orabo} established asymptotic convergence without uniqueness for smooth convex-concave saddle-point problems on products of simplices. For matrix games with payoffs in $[-1,1]$, the learning-rate condition in their Theorem~2 holds whenever $0<\eta<1/3$, since the saddle-point operator is $1$-Lipschitz in the product norm $(\|x\|_1^2+\|y\|_1^2)^{1/2}$. A central component of the analysis establishes the optimality conditions for actions whose probabilities vanish. For linear convergence in matrix games, we establish a stronger property. Every action whose probability vanishes is strictly suboptimal against the limiting opponent strategy, even when the game admits equilibria that violate this property.

Our results are consistent with existing worst-case lower bounds. \citet{cai} showed that, for arbitrarily large horizons, there exist $2\times2$ games in which OMWU retains a constant Nash gap at those horizons. The constants in our linear convergence guarantees may depend on the game and initialization.

\subsection{Optimism and Alternating Updates}
\citet{bailey} established bounded regret under an alternating payoff convention and recurrent behavior for alternating gradient descent-ascent in unconstrained bilinear zero-sum games. \citet{nan} subsequently established an $O(\log T)$ upper bound on the sum of the players' external regrets for alternating mirror descent with a horizon-dependent learning rate, including alternating MWU.

For unconstrained bilinear zero-sum games, \citet{zhangyu} characterized the convergence regions of generalized optimistic gradient descent under simultaneous and alternating updates. We investigate the corresponding convergence questions for multiplicative updates on probability simplices. We demonstrate that alternating MWU admits nonconstant periodic trajectories and characterize precisely how much prediction is necessary to guarantee convergence under both update orders.

\subsection{Extensive-Form Games}
\citet{lee} established linear last-iterate convergence of dilated OMWU in two-player zero-sum extensive-form games under uniqueness of the sequence-form Nash equilibrium, with dilation weights chosen for strong convexity in the Euclidean norm.

\citet{komwu} introduced Kernelized Optimistic Multiplicative Weights Update (KOMWU), which efficiently simulates OMWU over the vertices of a player's sequence-form strategy space. \citet{bai} showed that the same dynamics admit a sequence-form formulation using mirror descent with unit-weight dilated entropy, including the optimistic variant. \citet{dilent} further investigated the properties of this regularizer.

We use this correspondence to extend our matrix-game guarantees to realization plans. Establishing convergence of behavioral strategies at information sets with vanishing parent realization probabilities requires an additional argument.

\section{Preliminaries}\label{pre}
\subsection{Two-Player Zero-Sum Games}
Throughout the matrix-game analysis, consider a finite two-player zero-sum game with payoff matrix $A\in[-1,1]^{m\times n}$. The row player $X$ selects a strategy $x\in\Delta_m$ to minimize $x^\top Ay$, while the column player $Y$ selects a strategy $y\in\Delta_n$ to maximize it, where $\Delta_d$ denotes the probability simplex over $d$ actions.

We write $z=(x,y)$ for a strategy profile and $v$ for the value of the game. A profile $(x^*,y^*)$ is a Nash equilibrium if
\[
 (x^*)^\top Ay\le (x^*)^\top Ay^*\le x^\top Ay^*
\]
for every $x\in\Delta_m$ and $y\in\Delta_n$. We denote the set of Nash equilibria by $\mathcal Z$. The \emph{Nash gap} is
\[
 \Gap(x,y)=\max_j(A^\top x)_j-\min_i(Ay)_i.
\]
It is nonnegative and equals zero if and only if $(x,y)\in\mathcal Z$.

An equilibrium is \emph{fully mixed} if both players assign positive probability to every action. It is \emph{strictly complementary} if every action assigned zero probability is strictly suboptimal against the opposing equilibrium strategy, i.e.,
\[
 x_i^*=0\implies (Ay^*)_i>v,\qquad y_j^*=0\implies (A^\top x^*)_j<v.
\]
We write $\operatorname{ri}(\mathcal Z)$ for the relative interior of the equilibrium set, namely its interior within its affine hull. Strictly complementary equilibria belong to this relative interior (Corollary~\ref{relative}) but need not be fully mixed, as Section~\ref{introlinear} illustrates. The support of a strategy $p$ is $\operatorname{supp}(p)=\{i:p_i>0\}$.

For $p,q\in\Delta_d$, the Kullback--Leibler (KL) divergence is $\KL(p\Vert q)=\sum_{i:p_i>0}p_i\log(p_i/q_i)$, with value $+\infty$ whenever $\operatorname{supp}(p)\nsubseteq\operatorname{supp}(q)$.

\subsection{Optimistic Multiplicative Weights}
Given a strategy $p\in\Delta_d$, a utility vector $g\in\mathbb R^d$, and a learning rate $\eta>0$, define the multiplicative weights update by
\begin{equation}
 [\MW_\eta(p,g)]_i=\frac{p_i\exp(\eta g_i)}{\sum_j p_j\exp(\eta g_j)}.
\end{equation}
OMWU uses the predicted utility $\widehat g_t=g_t+\lambda(g_t-g_{t-1})$ with prediction strength $\lambda\ge0$: $\lambda=0$ gives ordinary MWU and $\lambda=1$ standard OMWU. The players may use different learning rates and prediction strengths. Many of our learning-rate conditions depend on the geometric mean of the two players' learning rates, $\sqrt{\eta_X\eta_Y}$.

Under simultaneous updates, both players respond to the current profile. Under alternating updates, $X$ updates first and $Y$ observes $x_{t+1}$ before updating. We denote these orders by $\chi=0$ and $\chi=1$, respectively.

\begin{center}
\begin{minipage}{\linewidth}
\hrule\smallskip
\textbf{Algorithm 1.} Optimistic Multiplicative Weights in Two-Player Zero-Sum Games\par
\smallskip\hrule\smallskip
\textbf{Input.} Payoff matrix $A$, rates $\eta_X,\eta_Y>0$, strengths $\lambda_X,\lambda_Y\ge0$, and update order $\chi\in\{0,1\}$.\\
\textbf{Initialize.} Choose strictly positive $(x_0,y_0)$ and set $(x_{-1},y_{-1})=(x_0,y_0)$.\\
\textbf{For} $t=0,1,\ldots$ \textbf{do}
\begin{enumerate}
\item Update player $X$.
\[
 \widehat g_t^X=-Ay_t-\lambda_XA(y_t-y_{t-1}),\qquad x_{t+1}=\MW_{\eta_X}(x_t,\widehat g_t^X).
\]
\item Update player $Y$.
\[
 \widehat g_t^Y=A^\top x_{t+\chi}+\lambda_YA^\top(x_{t+\chi}-x_{t-1+\chi}),\qquad y_{t+1}=\MW_{\eta_Y}(y_t,\widehat g_t^Y).
\]
\end{enumerate}
\textbf{End for}\par\smallskip\hrule
\end{minipage}
\end{center}
One iteration consists of one update of each player. Algorithm~1 uses repeated initialization ($z_{-1}=z_0$), so both prediction corrections vanish at $t=0$ under simultaneous updates. Under alternating updates, $Y$ can already incorporate $x_1-x_0$ into its first prediction.

Unless otherwise stated, our convergence guarantees assume strictly positive initialization. By this we mean that both $z_{-1}$ and $z_0$ assign positive probability to every action; they need not coincide. All counterexamples use repeated uniform initialization, meaning that both initial profiles are uniform.

\subsection{Last-Iterate Convergence}
We say that the last iterate converges to a Nash equilibrium if there exists a particular $z^*\in\mathcal Z$ such that $z_t\to z^*$. Convergence is \emph{linear} if there exist constants $C<\infty$ and $q\in(0,1)$ such that, for every $t\ge0$,
\[
 \|z_t-z^*\|_1=\|x_t-x^*\|_1+\|y_t-y^*\|_1\le Cq^t .
\]
This is $R$-linear convergence. The constants may depend on the game, initialization, learning rates, prediction strengths, and update order. Our learning-rate conditions are independent of the dimensions and equilibrium structure of the game.

\newpage
\section{Linear Last-Iterate Convergence}\label{overview}
Our first result establishes linear convergence of standard OMWU without requiring uniqueness of the Nash equilibrium.
\begin{mainthm}[Linear last-iterate convergence]\label{standard}
Suppose both players use standard OMWU with $\lambda_X=\lambda_Y=1$ and positive learning rates $\eta_X,\eta_Y$. Assume that
\[
 \begin{array}{ll}
 \sqrt{\eta_X\eta_Y}\le 1/2 & \text{under simultaneous updates},\\
 \sqrt{\eta_X\eta_Y}< 2/3 & \text{under alternating updates}.
 \end{array}
\]
In either case, from every strictly positive initialization, the last iterate converges linearly to a single strictly complementary Nash equilibrium $z^*=(x^*,y^*)$ in $\operatorname{ri}(\mathcal Z)$. Specifically, there exist constants $C>0$ and $q\in(0,1)$, which may depend on the game, initialization, learning rates, and update order, such that, for every $t\ge0$,
\[
 \boxed{\KL(x^*\Vert x_t)+\KL(y^*\Vert y_t)\le Cq^t.}
\]
Both $\|z_t-z^*\|_1$ and $\Gap(z_t)$ converge linearly to zero.
\end{mainthm}
The last claim follows immediately from Pinsker's inequality and the payoff normalization, which give $\Gap(z_t)\le\|z_t-z^*\|_1\le 2\sqrt{C}\,q^{t/2}$.

Theorem~\ref{standard} applies even when the game admits infinitely many equilibria and no fully mixed equilibrium exists. As we show below, strict complementarity of the selected equilibrium is essential to the linear rate.

As a further consequence, if the game admits a fully mixed Nash equilibrium, the limit uniquely minimizes $\KL(x\Vert x_0)/\eta_X+\KL(y\Vert y_0)/\eta_Y$ over $(x,y)\in\mathcal Z$. With uniform initialization and equal learning rates, it maximizes the sum of the players' entropies (Corollary~\ref{selection} in Appendix~\ref{selectionappendix}).

\paragraph{Proof overview.} We first explain the argument for standard simultaneous OMWU with $\sqrt{\eta_X\eta_Y}\le1/2$, highlighting the difficulty caused by nonunique equilibria. Appendices~\ref{common}--\ref{rate} give the complete proof for both update orders and general prediction strengths.

The proof proceeds in three steps.
\begin{enumerate}
\item We establish convergence to a single Nash equilibrium and identify precisely which actions retain positive probability.
\item We prove that every action whose probability approaches zero is strictly suboptimal against the limiting opponent strategy.
\item We establish linear convergence of the entire strategy profile.
\end{enumerate}
The second step is the central difficulty introduced by the possibility of multiple equilibria.

\subsection{Convergence to a Single Nash Equilibrium}\label{mainpoint}
For a fixed comparison profile $z=(x,y)$, define the weighted KL divergence
\[
 D(z\Vert z_t)=\frac{\KL(x\Vert x_t)}{\eta_X}+\frac{\KL(y\Vert y_t)}{\eta_Y}.
\]
Our potential adds two terms accounting for prediction and a penalty for strategy movements.
\begin{equation}\label{mainenergy}
\begin{aligned}
 \Phi_t(z)={}&D(z\Vert z_t)+(x_t-x)^\top Ay_{t-1}-x_{t-1}^\top A(y_t-y)\\
 &+\frac{\sqrt{\eta_X\eta_Y}}2\left(\frac{\|x_t-x_{t-1}\|_1^2}{\eta_X}+
 \frac{\|y_t-y_{t-1}\|_1^2}{\eta_Y}\right).
\end{aligned}
\end{equation}
For every such $z$, Appendix~\ref{common}, equation~\eqref{standardineq}, gives
\begin{equation}\label{maindec}
 \begin{aligned}
 \Phi_t(z)-\Phi_{t+1}(z)\ge{}&x_t^\top Ay-x^\top Ay_t+
 \left(\frac12-\sqrt{\eta_X\eta_Y}\right)\sum_{i=X,Y}\frac{\|z_{t+1}^i-z_t^i\|_1^2}{\eta_i}\\
 &+\frac1{36}\sum_{i=X,Y}\frac{\|z_{t+1}^i-z_t^i\|_1^4}{\eta_i},
 \end{aligned}
\end{equation}
where $z_t^X=x_t$ and $z_t^Y=y_t$. We first choose a strictly complementary reference equilibrium $\bar z$ to identify which actions retain positive probability, then compare with a subsequential limit $z^*$ to establish convergence. Unlike $\bar z$, the equilibrium selected by OMWU is not yet known to be strictly complementary.

\paragraph{Identifying the actions that retain positive probability.}
Every finite two-player zero-sum matrix game admits a strictly complementary Nash equilibrium (Lemma~\ref{refeq}). Fix one such equilibrium $\bar z=(\bar x,\bar y)$ and let $S_X=\operatorname{supp}(\bar x)$ and $S_Y=\operatorname{supp}(\bar y)$. These sets contain precisely the actions receiving positive probability in at least one Nash equilibrium. Define the total probability assigned to the remaining actions by
\[
 m_t=\sum_{i\notin S_X}x_{t,i}+\sum_{j\notin S_Y}y_{t,j}.
\]
Against $\bar z$, each unused action has strictly lower utility than the supported actions of its player, so $x_t^\top A\bar y-\bar x^\top Ay_t\ge\kappa m_t$ for some $\kappa>0$. The nonnegative KL terms and bounded corrections give a lower bound on the potential. Summing \eqref{maindec} with $z=\bar z$ yields
\begin{equation}\label{mainmass}
 \sum_{t=0}^\infty m_t<\infty,\qquad \|z_{t+1}-z_t\|_1\longrightarrow0.
\end{equation}
The fourth-order term ensures vanishing movements even at $\sqrt{\eta_X\eta_Y}=1/2$, where the quadratic coefficient is zero. Moreover, $\Phi_t(\bar z)$ is nonincreasing, so $D(\bar z\Vert z_t)$ remains bounded. A supported probability approaching zero would make this divergence unbounded; hence all actions in $S_X$ or $S_Y$ retain probability bounded away from zero.

\paragraph{Convergence to a single profile.}
By compactness, fix a convergent subsequence $z_{t_k}\to z^*=(x^*,y^*)$. By \eqref{mainmass}, the preceding and succeeding profiles have the same limit. The log probability ratio of any two supported actions therefore changes by a vanishing amount along this subsequence. The prediction corrections vanish as well, so the supported actions of each player have equal limiting payoffs. Hence $\bar x^\top Ay^*=(x^*)^\top Ay^*=(x^*)^\top A\bar y$. Optimality of $\bar x$ and $\bar y$ forces this common value to be $v$, giving
\begin{equation}\label{mainequal}
 (Ay^*)_i=v\quad(i\in S_X),\qquad(A^\top x^*)_j=v\quad(j\in S_Y).
\end{equation}

We now apply \eqref{maindec} with $z=z^*$. We have yet to prove that $z^*$ is an equilibrium, so the payoff difference may be negative. By \eqref{mainequal}, only unsupported actions contribute, giving
\[
 |x_t^\top Ay^*-(x^*)^\top Ay_t|\le 2m_t.
\]
By \eqref{maindec}, the potential can increase by at most $2m_t$ in one iteration. Adding a tail sum that decreases by exactly this amount makes $\Phi_t(z^*)+2\sum_{k=t}^\infty m_k$ nonincreasing and bounded below. Since the tail sum tends to zero, $\Phi_t(z^*)$ converges. By \eqref{mainenergy} and \eqref{mainmass}, $\Phi_t(z^*)=D(z^*\Vert z_t)+o(1)$. Since $D(z^*\Vert z_{t_k})\to0$, the divergence converges to zero along the entire trajectory. Pinsker's inequality gives $z_t\to z^*$.

\paragraph{Showing that the limit is a Nash equilibrium.}
Fix an unused row action $i\notin S_X$ and a supported row action $k\in S_X$. Taking logarithms of their probability ratio and summing the updates gives
\begin{equation}\label{mainratio}
 \log\frac{x_{T,i}}{x_{T,k}}=\log\frac{x_{0,i}}{x_{0,k}}-\eta_X\sum_{t=0}^{T-1}\big((Ay_t)_i-(Ay_t)_k\big)+O(1),
\end{equation}
where the prediction terms telescope. Since $x_{T,k}$ remains bounded away from zero and $y_t\to y^*$, dividing by $T$ and exponentiating yields
\begin{equation}\label{mainroot}
 \boxed{\lim_{T\to\infty}x_{T,i}^{1/T}=\exp\big(-\eta_X((Ay^*)_i-v)\big).}
\end{equation}
An unused row action with strictly higher limiting utility than a supported row action would make the right-hand side exceed one, contradicting that $x_{T,i}\le1$. Consequently, $(Ay^*)_i\ge v$. The analogous argument for player $Y$ establishes $(A^\top x^*)_j\le v$ for every unused column action $j$. Together with \eqref{mainequal}, these are precisely the Nash equilibrium conditions.

\subsection{Why Convergence to Equilibrium Does Not Imply a Linear Rate}\label{mainrateobstacle}
Section~\ref{mainpoint} establishes convergence to a single Nash equilibrium. How quickly the iterates approach that equilibrium depends on which equilibrium OMWU selects.

Recall the example from Section~\ref{introlinear},
\[
 A=\begin{pmatrix}0&0\\1&-1\end{pmatrix},
\]
where $p_t$ and $q_t$ denote the probabilities of the second row and the first column, respectively. Every Nash equilibrium satisfies $p^*=0$ and $q^*\geq 1/2$. The second row therefore disappears regardless of which equilibrium the players approach.

What changes with $q^*$ is the incentive to eliminate the second row. The utility of the first row minus that of the second is $2q_t-1$. If $q^*>1/2$, this difference is eventually bounded away from zero, so each update reduces the relative probability of the second row by a factor bounded away from one. If $q^*=1/2$, the two rows become equally attractive and this factor approaches one.

Equation~\eqref{mainroot} makes the distinction precise. Taking the $t$-th root extracts the exponential decay factor, just as $(C\rho^t)^{1/t}\to\rho$ for $C,\rho>0$. Here,
\[
 \lim_{t\to\infty}p_t^{1/t}=\exp\big(-\eta_X(2q^*-1)\big).
\]
Thus $q^*>1/2$ gives exponential decay, whereas $q^*=1/2$ gives a limit of one and rules out exponential decay even though $p_t\to0$.

The same difficulty arises in arbitrary games. Equation~\eqref{mainroot} shows that an unused action disappears exponentially if and only if it is strictly suboptimal against the limiting opponent strategy. Furthermore, since
\begin{equation}\label{maingap}
 \Gap(z_t)\ge x_t^\top A\bar y-\bar x^\top Ay_t\ge\kappa m_t,
\end{equation}
even a single unused best response at the limit would prevent linear convergence of the Nash gap.

In Section~\ref{mainpoint}, we were free to choose a strictly complementary equilibrium $\bar z$ for our analysis. We must now establish that the equilibrium $z^*$ selected by OMWU is itself strictly complementary.

\subsection{Why Unused Actions Cannot Remain Best Responses}\label{maintie}
How could OMWU eliminate an action whose utility approaches that of the actions it continues to play? By \eqref{mainratio}, the utility difference would have to converge to zero while its cumulative sum diverges to $+\infty$. The harmonic series illustrates how both properties can hold. We show that the interaction between the players' updates rules out this possibility.

\paragraph{The two-action example.}
Suppose $p_t\to0$ and $q_t\to1/2$. For the second row to disappear, the first row must cumulatively outperform it by an unbounded amount. Thus
\[
 \sum_{t=1}^T(2q_t-1)\longrightarrow+\infty.
\]
Now consider what the column player learns. The first row gives both columns the same payoff, whereas the second row gives the first column two units more than the second. Playing the second row therefore encourages the column player to increase $q_t$, making the second row even less attractive.

To see why this prevents convergence to $q^*=1/2$, work backward from the proposed limit. The column player's log probability ratio must end at zero. How far can it be above zero at iteration $t$, given the incentives the column player will face from then on?

For standard simultaneous OMWU, the change in the log ratio is $2\eta_Y[p_s+(p_s-p_{s-1})]$ at iteration $s$. Summing from $s=t$ to infinity and using $p_s\to0$ gives
\[
 \log\frac{q_t}{1-q_t}
 =2\eta_Y\left(p_{t-1}-\sum_{s=t}^{\infty}p_s\right).
\]
The more probability the row player will assign to the second row, the lower the current log ratio must be to end at zero. Only the prediction correction $p_{t-1}$ can raise the right-hand side above zero. Since $2q_t-1$ is the hyperbolic tangent of half the log ratio and $\tanh u\le u$ for $u\ge0$,
\[
 2q_t-1\le \tanh(\eta_Y p_{t-1})\le \eta_Y p_{t-1}.
\]
By \eqref{mainmass}, $\sum_t p_t<\infty$. The first row's cumulative utility gain over the second is therefore bounded above, a contradiction.

In larger games, several unused actions can influence the opponent's strategy in opposing ways. We first identify which changes in the supported strategies could account for the elimination of unused best responses. We then examine how playing those very actions influences the supported strategies.

\paragraph{What eliminating an unused best response requires.}
Let $S$ denote the combined support of the limiting strategies, indexing the players' actions separately. For each unused action $j$, fix a supported action $k(j)$ of the same player. Write $a_j(z_t)$ for the utility of $k(j)$ minus that of $j$ at iteration $t$. For a displacement $h$, write $a_j(h)$ for the change it induces in this difference.

Let $J=\{j\notin S:a_j(z^*)=0\}$ be the set of unused actions that remain best responses at the limit. Suppose $J\ne\varnothing$. For each $j\in J$, \eqref{mainratio} and its column-player counterpart imply
\begin{equation}\label{maindiverge}
 \sum_{t=1}^T a_j(z_t)\longrightarrow+\infty,
\end{equation}
since the probability of $j$ vanishes while that of $k(j)$ stays bounded away from zero.
Since $a_j(z^*)=0$ for $j\in J$, this divergence must come entirely from deviations of the players' strategies from their limit.

\paragraph{Which strategy changes could produce this divergence?}
Form $z_t^S$ by moving the probability of each unused action $j$ to $k(j)$. Since $\|z_t^S-z_t\|_1\le2m_t$ and $\sum_t m_t<\infty$, this changes cumulative utility differences by at most a finite amount.

Next consider two supported actions of the same player. Both probabilities stay bounded away from zero, so their log ratio remains bounded. Summing their updates shows that their cumulative utility difference remains bounded as well.

There is an important exception to what we can learn from these ratios. A change in strategy may preserve all utility differences among supported actions while changing how attractive an unused action is. In our example, varying $q_t$ changes the utility of the second row without disturbing any tie among supported actions. Only the first row is supported, and it gives both columns the same payoff.

Let $\mathcal N$ consist of all displacements that preserve these utility differences, are zero outside $S$, and sum to zero for each player separately. We split the deviation from the limit into two components,
\begin{equation}\label{mainsplit}
 z_t^S-z^*=
 \underbrace{n_t}_{\text{preserves supported ties}}
 +\underbrace{(z_t^S-z^*-n_t)}_{\text{orthogonal component}},
 \qquad n_t=\operatorname{proj}_{\mathcal N}(z_t^S-z^*).
\end{equation}
The changes in supported utility differences uniquely determine the orthogonal component, since any two displacements producing the same changes differ by an element of $\mathcal N$. By linearity, the bounded cumulative utility differences therefore give (Lemma~\ref{component})
\begin{equation}\label{mainpartial}
 \sup_{T\ge1}\left\|\sum_{t=1}^T (z_t^S-z^*-n_t)\right\|_2<\infty.
\end{equation}
Only the accumulated projections $N_T=\sum_{t=1}^T n_t$ can therefore produce the divergence in \eqref{maindiverge}. Since $a_j(z^*)=0$ for $j\in J$, linearity and \eqref{maindiverge}--\eqref{mainpartial} give
\begin{equation}\label{mainaj}
 \boxed{a_j(N_T)\longrightarrow+\infty\qquad(j\in J).}
\end{equation}
In particular, $\|N_T\|_2\to\infty$.

\paragraph{How unused actions affect the supported strategies.}
We now reverse the question. If a change in the supported strategies makes an unused action less attractive, how does playing that action influence the incentive to make the change?
To consider both players simultaneously, define
\[
 M=\begin{pmatrix}0&A\\-A^\top&0\end{pmatrix},\qquad
 Mz_t=\begin{pmatrix}Ay_t\\-A^\top x_t\end{pmatrix}.
\]
Thus $-Mz_t$ contains the utilities of both players' actions. The zero-sum structure makes $M$ skew-symmetric,
\begin{equation}\label{mainskew}
 \langle Mu,w\rangle=-\langle Mw,u\rangle.
\end{equation}
In this notation, $a_j(h)=(Mh)_j-(Mh)_{k(j)}$. For $h\in\mathcal N$, $Mh$ is constant on each player's support. Since $z^*$ equalizes supported utilities, $\langle Mz^*,h\rangle=0$, and skew-symmetry gives $\langle Mz_t^S,h\rangle=0$ as well. Undoing the probability transfers gives
\begin{equation}\label{mainsign}
 \langle Mz_t,h\rangle=-\langle Mh,z_t-z_t^S\rangle
 =-\sum_{j\notin S}z_{t,j}a_j(h).
\end{equation}
If $a_j(h)>0$, moving in direction $h$ makes action $j$ less attractive. Conversely, playing $j$ contributes $z_{t,j}a_j(h)$ to the utility incentive $\langle -Mz_t,h\rangle$ in that same direction. In our example, increasing $q_t$ makes the second row worse, and playing the second row encourages the column player to increase $q_t$.

As in the example, we work backward from the limit. For each unused action, let $B_{j,t}=\sum_{s=t}^\infty z_{s,j}$ be its remaining total probability from iteration $t$ onward. Write $B_t=\sum_{j\in J}B_{j,t}$. Both quantities are finite and tend to zero by \eqref{mainmass}.

Summing the supported log probability updates from $t$ to infinity in direction $h$ replaces each $z_{t,j}$ in \eqref{mainsign} by $B_{j,t}$, up to summable prediction corrections. To convert log differences to probability differences, we use $\log z_{t,j}-\log z_j^*\approx(z_{t,j}-z_j^*)/z_j^*$ on $S$. Together with the inverse learning rates, this gives the positive diagonal matrix $W$ with entries $W_{jj}=1/(\eta_i z_j^*)$ for actions of player $i$. Summing over $t$ and using \eqref{mainpartial} gives, for every $h\in\mathcal N$,
\begin{equation}\label{mainkey}
 \boxed{\left|\langle WN_T,h\rangle+\sum_{t=1}^T\sum_{j\in J}B_{j,t}a_j(h)\right|
 \le C\left(1+\sum_{t=1}^T B_t^2\right)\|h\|_2.}
\end{equation}
The sign is the same as in the two-action example. Up to the error on the right, the cumulative deviation from the limit in direction $h$, weighted by $W$, has the opposite sign to the cumulative incentive from future play of the unused best responses. Crucially, the error involves the \emph{squares} of the remaining probabilities.

Lemmas~\ref{component}--\ref{displacement} in Appendix~\ref{tie} establish \eqref{mainkey}. Unused actions outside $J$ already disappear exponentially by \eqref{mainroot}. To estimate the quadratic error in the logarithmic approximation, the proof uses square summability of the strategy movements,
\begin{equation}\label{mainsq}
 \sum_{t=0}^{\infty}\|z_{t+1}-z_t\|_2^2<\infty.
\end{equation}
For $\sqrt{\eta_X\eta_Y}<1/2$, this follows from \eqref{maindec} with $z=\bar z$. At $\sqrt{\eta_X\eta_Y}=1/2$, the proof of Proposition~\ref{stable} in Appendix~\ref{rate} establishes \eqref{mainsq} by linearizing the update on the limiting support, before invoking strict complementarity of $z^*$.

\paragraph{The contradiction.}
We apply \eqref{mainkey} in two directions. The first is the cumulative displacement $N_T$ required to eliminate the unused best responses. The second points toward the strictly complementary reference equilibrium $\bar z$ from Section~\ref{mainpoint}.

First take $h=N_T$. By \eqref{mainaj}, all $a_j(N_T)$ for $j\in J$ are positive for sufficiently large $T$. Since $B_{j,t}\ge0$, we obtain
\[
 \langle WN_T,N_T\rangle\le C\left(1+\sum_{t=1}^T B_t^2\right)\|N_T\|_2.
\]
Positive definiteness of $W$ gives
\begin{equation}\label{mainN}
 \|N_T\|_2\le C\left(1+\sum_{t=1}^T B_t^2\right).
\end{equation}

It remains to show that the error on the right cannot grow without limit. Take $h=\bar z-z^*$. Both equilibria are supported on $S$ and equalize all supported actions, so $\bar z-z^*\in\mathcal N$. Crucially, moving toward $\bar z$ makes \emph{every} action in $J$ strictly worse simultaneously. Each is a best response at $z^*$ and strictly suboptimal at $\bar z$, so $a_j(\bar z-z^*)\ge\kappa'>0$ for all $j\in J$ for some common $\kappa'$. Applying \eqref{mainkey} and then \eqref{mainN} yields
\[
 \kappa'\sum_{t=1}^T B_t\le\sum_{t=1}^T\sum_{j\in J}B_{j,t}a_j(\bar z-z^*)\le C\|N_T\|_2+C\left(1+\sum_{t=1}^T B_t^2\right).
\]
Consequently, for a constant $C$ independent of $T$,
\begin{equation}\label{mainB}
 \boxed{\sum_{t=1}^T B_t\le C\left(1+\sum_{t=1}^T B_t^2\right).}
\end{equation}
Since $B_t\to0$, we have $CB_t^2\le B_t/2$ for all sufficiently large $t$. Collecting the finitely many initial terms into a constant gives $\sum_{t=1}^T B_t\le C'+\frac12\sum_{t=1}^T B_t$. Hence $\sum_t B_t<\infty$, and \eqref{mainN} now implies that $\|N_T\|_2$ remains bounded, contradicting \eqref{mainaj}.

We conclude that $J=\varnothing$. Every unused action is strictly suboptimal at $z^*$, so $z^*$ is strictly complementary and belongs to $\operatorname{ri}(\mathcal Z)$ by Corollary~\ref{relative}. By \eqref{mainroot} and its column-player counterpart, there exist $C<\infty$ and $\rho\in(0,1)$ such that
\begin{equation}\label{mainoutside}
 m_t\le C\rho^t.
\end{equation}
It remains to establish linear convergence of the strategies within the limiting support.

\subsection{Establishing Linear Convergence}\label{maincontraction}
Small strategy movements need not imply proximity to a particular equilibrium when the game admits multiple equilibria. The analysis in Section~\ref{maintie} supplies the additional information needed to establish this relationship.

Write $d_t=\|z_{t+1}-z_t\|_2^2$. Recall that $n_t$ is the projection in \eqref{mainsplit}. The logarithmic updates relate the remaining component $z_t^S-z^*-n_t$ to the current and preceding strategy movements. The argument establishing \eqref{mainkey} relates $n_t$ to the remaining cumulative probabilities of unused actions, which now decrease exponentially.

Combining these observations, Lemma~\ref{distance} in Appendix~\ref{rate} establishes that, for all sufficiently large $t$,
\begin{equation}\label{maindistance}
 \boxed{\|z_t-z^*\|_2^2\le C(d_t+d_{t-1}+\rho^t).}
\end{equation}
The corresponding estimate on the potential (Lemma~\ref{potestimate}) is
\begin{equation}\label{mainpotupper}
 \Phi_t(z^*)\le C(d_t+d_{t-1}+\rho^t).
\end{equation}

\paragraph{Linear convergence for $\sqrt{\eta_X\eta_Y}<1/2$.}
Since $z^*$ is a Nash equilibrium, \eqref{maindec} gives $\Phi_t(z^*)-\Phi_{t+1}(z^*)\ge\gamma d_t$ for some $\gamma>0$. Moreover, $\Phi_t(z^*)\to0$ by Section~\ref{mainpoint}, so $\Phi_t(z^*)\ge0$. Summing over two consecutive iterations and applying \eqref{mainpotupper} yields
\[
 \Phi_{t-1}(z^*)-\Phi_{t+1}(z^*)\ge\gamma(d_{t-1}+d_t)
 \ge\frac{\gamma}{C}\Phi_t(z^*)-\gamma\rho^t
 \ge\frac{\gamma}{C}\Phi_{t+1}(z^*)-\gamma\rho^t.
\]
Rearranging gives
\begin{equation}\label{maincontract}
 \boxed{\Phi_{t+1}(z^*)\le\theta \Phi_{t-1}(z^*)+C'\rho^t}
\end{equation}
for some $\theta\in(0,1)$ and $C'<\infty$. Applying \eqref{maincontract} separately to the even and odd iterations establishes linear convergence of $\Phi_t(z^*)$. Since $d_t\le \Phi_t(z^*)/\gamma$, equation~\eqref{maindistance} gives linear convergence of the strategies. Since supported probabilities are bounded away from zero, Appendix~\ref{rate} gives $D(z^*\Vert z_t)\le C(m_t+\|z_t-z^*\|_2^2)$. This and $\Gap(z_t)\le\|z_t-z^*\|_1$ establish the remaining claims of Theorem~\ref{standard}.

\paragraph{Linear convergence at $\sqrt{\eta_X\eta_Y}=1/2$.}
At equality, the quadratic coefficient in \eqref{maindec} vanishes. We instead linearize the update on pairs of consecutive strategies restricted to the limiting support. The eigenvalue-one directions correspond to identical displacements of both profiles preserving all supported payoff differences. Every sufficiently small such displacement produces another fixed point of the supported dynamics, though not necessarily an equilibrium of the full game. By Lemma~\ref{linear}, payoff normalization ensures that each nonzero supported singular mode has effective learning rate in $(0,1/2]$. The explicit roots in the proof of Theorem~\ref{standard} in Appendix~\ref{rate} then have modulus strictly less than one; the remaining non-unit eigenvalues are zero.

The probability assigned to unused actions introduces a perturbation that is summable by \eqref{mainmass}. Proposition~\ref{stable} in Appendix~\ref{rate} shows that contraction in the remaining directions implies summability of the strategy movements, establishing \eqref{mainsq} without assuming strict complementarity of $z^*$.

Section~\ref{maintie} then establishes strict complementarity, so the perturbation decreases exponentially by \eqref{mainoutside}. Applying the same stability argument with this stronger estimate yields linear convergence of the entire profile. This completes the simultaneous case of Theorem~\ref{standard}. For alternating updates, \eqref{standardalt} gives a positive coefficient on the squared movements throughout $\sqrt{\eta_X\eta_Y}<2/3$, so the strict decrease argument applies directly.

\section{How Much Optimism Is Necessary?}\label{mainprediction}
We next characterize the prediction strengths for which sufficiently small learning rates guarantee convergence in every game.
\begin{mainthm}[Exact prediction thresholds]\label{threshold}
Fix $\lambda_X,\lambda_Y\ge0$. There exists $h>0$ such that the last iterate converges to a Nash equilibrium in every game, from every strictly positive initialization, for all $0<\eta_X,\eta_Y\le h$, if and only if
\[
\boxed{\begin{array}{ll}
\lambda_X+\lambda_Y>1&\text{under simultaneous updates},\\
\lambda_X+\lambda_Y>0&\text{under alternating updates}.
\end{array}}
\]
In either case, $h$ can be chosen to guarantee the conclusion of Theorem~\ref{standard}.
\end{mainthm}
Here $h$ may depend on the prediction strengths and update order, but not on the game or initialization. Our analysis also provides explicit sufficient learning-rate conditions throughout both prediction-strength regions, independent of the number of actions (Theorem~\ref{cut} in Appendix~\ref{rate}). For equal alternating prediction strengths $\lambda_X=\lambda_Y=\lambda\ge1/2$, linear convergence holds whenever $\sqrt{\eta_X\eta_Y}<2/(1+2\lambda)$. When one player uses standard OMWU and the other uses ordinary MWU, alternating updates guarantee linear convergence whenever $\sqrt{\eta_X\eta_Y}\le1$. The general conditions also cover unequal strengths and arbitrarily small positive prediction under alternation.

For simultaneous updates, we establish necessity using a \emph{single} $9\times4$ game in which repeated uniform initialization gives
\[
 \inf_{t\ge0}\Gap(z_t)>0
\]
for every pair of prediction strengths satisfying $\lambda_X+\lambda_Y\le1$ and every pair of positive learning rates. For alternating updates without prediction, every pair of positive learning rates admits a $2\times2$ game in which the iterates follow a nonconstant periodic orbit from repeated uniform initialization.

Changing only the update order can therefore change the outcome. For example, take $\lambda_X=\lambda_Y=1/2$ and $0<\sqrt{\eta_X\eta_Y}<1$. On the same $9\times4$ game from the same uniform initialization, the simultaneous Nash gap stays bounded away from zero, whereas alternating OMWU converges linearly.

\paragraph{Proof overview.} We first explain sufficiency: alternation contributes an additional unit to the coefficients governing the decrease in our potential. We then establish necessity through the two counterexamples. The complete sufficiency argument is in Appendix~\ref{rate}; Appendices~\ref{fixed} and~\ref{lower} contain the counterexample proofs.

\subsection{How Alternation Changes the Prediction Threshold}
Player $Y$ observes $x_{t+\chi}=x_t+\chi(x_{t+1}-x_t)$. With simultaneous updates ($\chi=0$) this is $x_t$. With alternation ($\chi=1$), $Y$ sees the latest change in $X$'s strategy before incorporating its own prediction.

For each player $i\in\{X,Y\}$, define
\[
 K_i=\frac{\KL(z_t^i\Vert z_{t+1}^i)}{\eta_i},\qquad
 J_i=K_i+\frac{\KL(z_{t+1}^i\Vert z_t^i)}{\eta_i}.
\]
For a fixed comparison profile $z=(x,y)$, let $\Psi_t(z)$ denote the potential before adding the squared strategy movements. Generalizing the payoff terms of \eqref{mainenergy}, we set
\begin{equation}\label{mainBpred}
\begin{aligned}
 \Psi_t(z)={}&D(z\Vert z_t)+\lambda_X(x_t-x)^\top Ay_{t-1}\\
 &-\lambda_Y x_{t-1+\chi}^\top A(y_t-y)-\ell(x_t^\top Ay_t-x^\top Ay).
\end{aligned}
\end{equation}
The free parameter $\ell$ belongs to the proof, not the algorithm: it redistributes the contribution of the current payoff between the players. Expanding the logarithmic updates and using bilinearity gives
\begin{equation}\label{mainidentity}
\begin{aligned}
 \Psi_{t+1}(z)-\Psi_t(z)={}&x^\top Ay_t-x_{t+\chi}^\top Ay\\
 &+K_X-k_XJ_X+K_Y-k_YJ_Y+\mathcal R_t,
\end{aligned}
\end{equation}
where $\mathcal R_t$ consists of products of strategy movements (Lemma~\ref{identity} in Appendix~\ref{common}). The coefficients are
\[
 k_X=\lambda_X+\chi-\ell,\qquad k_Y=\lambda_Y+\ell.
\]
Consequently, independently of our choice of $\ell$,
\begin{equation}\label{mainksum}
 \boxed{k_X+k_Y=\lambda_X+\lambda_Y+\chi.}
\end{equation}
Here $J_i$ is the sum of the two orientations of the weighted KL divergence between consecutive strategies. The estimate from Appendix~\ref{common} gives
\[
 K_i\le\left(\frac12+\frac{\eta_i(1+2\lambda_i)}6\right)J_i.
\]
The upper coefficient approaches $1/2$ as $\eta_i$ decreases. Hence choosing $k_i>1/2$ makes $k_iJ_i-K_i$ at least a positive multiple of $J_i$ for sufficiently small learning rates. Choosing $\ell=(\lambda_X+\chi-\lambda_Y)/2$ gives $k_X=k_Y=(\lambda_X+\lambda_Y+\chi)/2$. Such a choice is possible precisely when their sum exceeds one, namely
\[
 \boxed{\begin{array}{ll}\lambda_X+\lambda_Y>1&\text{under simultaneous updates},\\\lambda_X+\lambda_Y>0&\text{under alternating updates}.\end{array}}
\]
Lemma~\ref{commondecrease} shows that, for sufficiently small learning rates, augmenting the potential with squared movements from the preceding iteration allows us to absorb $\mathcal R_t$ into this decrease. The arguments of Section~\ref{overview}, generalized in Appendices~\ref{point}--\ref{rate}, then establish linear convergence. It remains to show that these conditions are necessary.

\subsection{A Fixed Counterexample for Simultaneous Updates}
We construct a single game for which simultaneous OMWU fails to approach equilibrium whenever $\lambda_X+\lambda_Y\le1$, regardless of the positive learning rates employed by the players. Begin by duplicating the first row of matching pennies,
\[
 B=\begin{pmatrix}-1&1\\-1&1\\1&-1\end{pmatrix}.
\]
Uniform initialization now assigns total probability $2/3$ to the first two rows and probability $1/3$ to the third, whereas equilibrium requires each group to receive probability $1/2$.

For simultaneous OMWU run directly on the unscaled game $B$, Appendix~\ref{fixed} establishes two nonconvergence regimes from repeated uniform initialization whenever $\lambda_X+\lambda_Y\le1$:
\begin{itemize}
\item \textbf{Small learning rates.} If the geometric mean of the learning rates on $B$ is less than $1/8$, an invariant restriction on consecutive iterates prevents the trajectory from approaching equilibrium along a stable direction (Lemma~\ref{smallfail}).
\item \textbf{Large learning rates.} If this geometric mean is at least $30$, whenever the player with the larger learning rate leaves a neighborhood of pure play over the two groups of actions, the opposing strategy is bounded away from equilibrium (Lemma~\ref{largefail}).
\end{itemize}
Both results keep the Nash gap bounded away from zero but leave intermediate learning rates uncovered. We therefore combine two copies of $B$ at different payoff scales, chosen in the ratio $30/(1/8)=240$ so that at least one component falls into a nonconvergence regime.

\paragraph{Constructing the game.}
Player $X$ chooses a row pair $(i,k)\in\{1,2,3\}^2$ and player $Y$ a column pair $(j,\ell)\in\{1,2\}^2$. The payoff is the weighted sum of the component payoffs:
\begin{equation}\label{mainfixed}
 \boxed{A_{(i,k),(j,\ell)}=\frac{240B_{ij}+B_{k\ell}}{241}.}
\end{equation}
This defines a single $9\times4$ matrix game with payoffs in $[-1,1]$.

\paragraph{Decomposing the dynamics.}
Let $\eta_X,\eta_Y$ denote the players' learning rates on the combined game $A$. For player $X$'s predicted utilities $g_1,g_2$ in the unscaled copies of $B$, the multiplicative factor separates:
\[
 e^{\eta_X(240g_1+g_2)/241}=e^{(240/241)\eta_Xg_1}e^{(1/241)\eta_Xg_2}.
\]
The normalization constant also separates. Scaling a utility by a positive constant is equivalent to scaling the learning rate by that constant. Thus, from repeated uniform initialization, the components evolve independently as OMWU on the unscaled game $B$, with unchanged prediction strengths and effective learning rates $\frac{240}{241}(\eta_X,\eta_Y)$ and $\frac{1}{241}(\eta_X,\eta_Y)$, respectively (Lemma~\ref{product}). Their geometric means are
\[
 \frac{240}{241}\sqrt{\eta_X\eta_Y}\qquad\text{and}\qquad\frac{1}{241}\sqrt{\eta_X\eta_Y}.
\]

\paragraph{Why one component must fail.}
Since each component follows OMWU on $B$, the two lemmas apply to the effective learning rates, not the rates on $A$. If $\frac{240}{241}\sqrt{\eta_X\eta_Y}\ge30$, Lemma~\ref{largefail} applies to the first component. Otherwise, $\frac{240}{241}\sqrt{\eta_X\eta_Y}<30$. Dividing both sides by $240$ gives $\frac{1}{241}\sqrt{\eta_X\eta_Y}<\frac{30}{240}=\frac18$, so Lemma~\ref{smallfail} applies to the second component.

Let $z_t^{(1)},z_t^{(2)}$ be the two component profiles. Since each player can choose a best response independently in each component,
\begin{equation}\label{mainproductgap}
 \boxed{\Gap(z_t)=\frac{240}{241}\Gap(z_t^{(1)})+\frac1{241}\Gap(z_t^{(2)}).}
\end{equation}
Both component gaps are nonnegative and at least one remains bounded away from zero, so
\[
 \boxed{\inf_{t\ge0}\Gap(z_t)>0.}
\]
The game and initialization are independent of the prediction strengths and learning rates, although the positive lower bound on the Nash gap may depend on them.

\subsection{Alternating MWU without Prediction}
For alternating updates, the only remaining case is $\lambda_X=\lambda_Y=0$. For any prescribed positive learning rates, we construct a game in which alternating MWU cycles indefinitely from uniform initialization. Consider the game and its unique Nash equilibrium:
\[
 A=\sigma\begin{pmatrix}1-\delta&-1-\delta\\-1+\delta&1+\delta\end{pmatrix},
 \qquad x^*=\left(\tfrac12,\tfrac12\right),\quad
 y^*=\left(\tfrac{1+\delta}{2},\tfrac{1-\delta}{2}\right).
\]
The scale $\sigma>0$ adjusts the payoffs, while $0<\delta<1$ ensures that uniform play is not a Nash equilibrium. Both players start at uniform play, so player $X$ starts at its equilibrium strategy, while player $Y$ does not.

Writing $u_t=\frac12\log(x_{t,1}/x_{t,2})$ and $v_t=\frac12\log(y_{t,1}/y_{t,2})$, alternating MWU becomes
\begin{equation}\label{mainperiod}
 u_{t+1}=u_t-\sigma\eta_X(\tanh v_t-\delta),\qquad
 v_{t+1}=v_t+\sigma\eta_Y\tanh u_{t+1}.
\end{equation}
Uniform initialization corresponds to $u_0=v_0=0$, and negating either coordinate exchanges the corresponding player's two action probabilities.

\paragraph{Why returning to uniform play produces a cycle.}
We only need to ensure that player $X$ returns to uniform play. Suppose this occurs after $n\ge2$ iterations, so $u_n=0$. By~\eqref{mainperiod}, player $Y$ does not change its strategy, giving $v_n=v_{n-1}$.

Player $X$ therefore faces the same opponent strategy in two consecutive updates and makes exactly the same change to its half log-odds. Since its preceding update took $u_{n-1}$ to zero, its next takes zero to $-u_{n-1}$. Thus, $u_{n+1}=-u_{n-1}$, meaning that player $X$ has exchanged its earlier action probabilities.

Because $\tanh(-u)=-\tanh(u)$, exchanging player $X$'s action probabilities reverses player $Y$'s earlier update:
\[
 \begin{aligned}
 v_{n+1}&=v_n+\sigma\eta_Y\tanh u_{n+1}\\
 &=v_{n-1}-\sigma\eta_Y\tanh u_{n-1}\\
 &=v_{n-2}.
 \end{aligned}
\]
Repeating this argument, player $X$ visits its earlier strategies in reverse order with its action probabilities exchanged, while player $Y$ visits its earlier strategies in reverse order. Induction using~\eqref{mainperiod} gives
\[
 u_{n+j}=-u_{n-j},\qquad v_{n+j}=v_{n-j-1}
 \qquad (0\le j\le n-1).
\]
In particular, $u_{2n-1}=-u_1$ and $v_{2n-1}=v_0$. Since player $Y$ is playing its initial strategy, player $X$'s next update makes the same change as its first update, taking $-u_1$ to zero. Player $Y$'s subsequent update is zero, giving $u_{2n}=v_{2n}=0$. Both players have returned to their initial strategies. Since there is no prediction and the updates are deterministic, the trajectory repeats indefinitely.

\paragraph{Ensuring a return to uniform play.}
For any prescribed positive learning rates, we seek two payoff scales for which player $X$ assigns more than half and less than half its probability to its first action, respectively, at the same iteration $n$. By continuity, an intermediate scale must give $u_n=0$.

When $\delta=0$, uniform play is a Nash equilibrium and $u_t=v_t=0$ for every iteration. To understand how the trajectory changes for small positive $\delta$, Proposition~\ref{periodic} in Appendix~\ref{lower} derives
\[
 \left.\frac{\partial u_n}{\partial\delta}\right|_{\delta=0}
 =\sigma\eta_X\frac{\sin(n\theta)}{\sin\theta},
 \qquad
 \cos\theta=1-\frac{\sigma^2\eta_X\eta_Y}{2},
\]
where $0<\theta<\pi$ for $0<\sigma\sqrt{\eta_X\eta_Y}<2$.

Increasing $\sigma$ increases $\theta$. Since $\theta$ approaches zero as $\sigma$ approaches zero, for sufficiently large $n$ we can choose two scales smaller than one such that $n\theta$ is slightly below and slightly above $\pi$, respectively.

The derivative is positive at the smaller scale and negative at the larger scale. Thus, for sufficiently small fixed $\delta>0$, we obtain opposite signs of $u_n$ at the two scales. By continuity in $\sigma$, an intermediate scale satisfies $u_n=0$. Choosing $\delta$ sufficiently small also preserves payoffs in $[-1,1]$, since both scales are smaller than one.

Since $u_1=\sigma\eta_X\delta>0$, the trajectory is nonconstant, and the initial Nash gap $\sigma\delta>0$ recurs every $2n$ iterations, completing the proof of Theorem~\ref{threshold}.

\section{Extension to Extensive-Form Games}\label{mainextensive}
Our final result extends the matrix-game guarantees to extensive-form games through KOMWU.
\begin{mainthm}[Extensive-form games]\label{efgth}
Consider a finite two-player zero-sum extensive-form game with perfect recall and terminal payoffs in $[-1,1]$. Suppose both players use the sequence-form formulation of KOMWU, namely exact optimistic mirror descent with unit-weight dilated entropy, initialized with strictly positive local strategies.

The sufficient learning-rate conditions and exact prediction thresholds established for matrix games continue to hold. In every regime of linear convergence,
\begin{enumerate}
\item the realization plans converge linearly to a single Nash equilibrium in the relative interior of the equilibrium set,
\item the Nash gap converges linearly to zero, and
\item the behavioral strategy at every information set converges linearly, including information sets at which the player's own realization probability converges to zero.
\end{enumerate}
\end{mainthm}
The learning-rate conditions are independent of the number of information sets, the number of available actions, and the depth of the game tree.

\paragraph{Equivalence with normal-form OMWU.} We first transfer the matrix-game guarantees to realization plans using the equivalent sequence-form formulation of KOMWU as optimistic mirror descent with unit-weight dilated entropy \citep{komwu,bai}. We then establish convergence of the behavioral strategies. Appendix~\ref{efg} gives the complete proof. A realization plan records each own-sequence probability, excluding chance and opponent probabilities. The dilated KL divergence weights local KL terms by the comparison plan's preceding own-sequence probabilities (Appendix~\ref{efg}). The update maximizes predicted utility minus this divergence divided by the learning rate over the entire realization plan, rather than applying independent local updates with raw counterfactual utilities.

A complete assignment chooses one action at every information set, inducing a deterministic realization plan. Matrices $V_X$ and $V_Y$ contain these plans as columns and map distributions over assignments to realization plans. The induced matrix game is
\[
 B=V_X^\top A V_Y,
\]
where the sequence-form payoff matrix $A$ incorporates chance probabilities. Every entry of $B$ is an expected terminal payoff and hence belongs to $[-1,1]$. Independent draws of local actions represent every realization plan as an expectation over assignments and give a strictly positive assignment distribution from positive local strategies.

Lemma~\ref{efgequiv} in Appendix~\ref{efg} shows that the optimistic mirror descent iterates are precisely the realization plans induced by OMWU on complete assignments. This correspondence preserves both update orders, the prediction strengths, the learning rates, and the Nash gap. The map from mixed strategies to realization plans sends the matrix game's Nash set onto the sequence-form Nash set and hence maps their relative interiors onto one another.

Our matrix-game guarantees therefore transfer directly to realization plans. Necessity of the prediction thresholds follows because every matrix game admits an extensive-form representation in which each player acts once.

\paragraph{Convergence of behavioral strategies.}
At information set $I$, let $E$ consist of the player's assignments agreeing with the preceding own sequence $\sigma(I)$, and let $F\subseteq E$ additionally require action $a$ at $I$. Writing $p_{Ia,t}$ for the local action probability and $x_{Ia,t}$ and $x_{\sigma(I),t}$ for the corresponding realization weights, we have under the current distribution on assignments:
\begin{equation}\label{mainlocalratio}
 p_{Ia,t}=\frac{x_{Ia,t}}{x_{\sigma(I),t}}=\frac{\Pr_t(F)}{\Pr_t(E)}.
\end{equation}
When the denominator tends to zero, convergence of the two realization weights alone does not imply convergence of their ratio. Lemma~\ref{efglocal} in Appendix~\ref{efg} cancels the common normalization and factors out the leading exponential term from each sum of assignment weights. The remaining factors converge linearly to positive constants. Since $F\subseteq E$, the ratio of the leading exponential factors either equals one or decays exponentially. Thus the ratio converges linearly even when both probabilities approach zero. This establishes linear convergence of the behavioral strategy at every information set, not just those reached with positive probability in the limit.

\section{Discussion and Open Questions}\label{discussion}
Our results establish linear last-iterate convergence without uniqueness and identify the exact optimism thresholds for both update orders. For standard simultaneous OMWU, can the sufficient learning-rate condition in Theorem~\ref{standard} be improved to the exact universal threshold? For alternating OMWU, can our sufficient learning-rate conditions be improved when optimism is small or concentrated in one player?

\clearpage
\bibliographystyle{ACM-Reference-Format}
\bibliography{references}
\clearpage
\appendix
\numberwithin{equation}{section}
\renewcommand{\theHequation}{appendix.\thesection.\arabic{equation}}
\section{Common Analysis and Sufficient Learning Rates}\label{common}
We develop a common analysis of simultaneous and alternating OMWU to isolate the effect of the update order. Alternation contributes an additional unit to the sum of the coefficients governing the decrease in our potential. This observation will explain the different prediction thresholds in Theorem~\ref{threshold}.

\subsection{A Common Representation of the Updates}
Recall that player $X$ minimizes $x^\top Ay$, while player $Y$ maximizes it. Let $\chi=0$ for simultaneous updates and $\chi=1$ for alternating updates. We consider a single iteration and suppress the time indices by writing
\[
\begin{aligned}
x_-&=x_{t-1}, & x&=x_t, & x'&=x_{t+1},\\
y_-&=y_{t-1}, & y&=y_t, & y'&=y_{t+1}.
\end{aligned}
\]
Let $u=x'-x$ and $v=y'-y$ denote the changes in the players' strategies during the current iteration, and let $u_-=x-x_-$ and $v_-=y-y_-$ denote the corresponding changes during the preceding iteration. In the one-step calculations, $v$ denotes the column player's movement. We write the game value explicitly whenever needed.

The only difference between the two update orders is the strategy observed by player $Y$. Let $\widetilde x$ and $\widetilde x_-$ denote the current and preceding observations of player $Y$, respectively. We then have
\[
 \widetilde x=x+\chi u,\qquad \widetilde x_-=x-(1-\chi)u_-.
\]
Consequently, the change in the observed strategy is
\[
 w=\widetilde x-\widetilde x_-=(1-\chi)u_-+\chi u.
\]
\begin{center}
\begin{tabular}{@{}lll@{}}
\toprule
 & Simultaneous & Alternating\\\midrule
Strategy observed by $X$ & $y_t$ & $y_t$\\
Strategy observed by $Y$ & $x_t$ & $x_{t+1}$\\
Previous strategy observed by $Y$ & $x_{t-1}$ & $x_t$\\
Observed change $w$ & $u_-$ & $u$\\\bottomrule
\end{tabular}
\end{center}
For convenience, in the technical appendices write $a=\lambda_X$, $b=\lambda_Y$, $s=a+b$, and $r=\sqrt{\eta_X\eta_Y}$ (unless a rescaled learning rate is specified). Taking coordinatewise logarithms of the multiplicative updates gives
\begin{align}
 \frac{\log x'-\log x}{\eta_X}&=-A(y+av_-)-\beta_X\mathbf 1,\label{logx}\\
 \frac{\log y'-\log y}{\eta_Y}&=A^\top(\widetilde x+bw)-\beta_Y\mathbf 1,\label{logy}
\end{align}
where $\beta_X$ and $\beta_Y$ are the log normalizers divided by the respective learning rates. These constants disappear whenever we take an inner product with a difference of strategies.

\subsection{Measuring Changes in Strategies}
For each player $i\in\{X,Y\}$, define $D_i(p\Vert q)=\KL(p\Vert q)/\eta_i$. Here $x,y$ denote current strategies, so we write the fixed comparison profile as $z=(p,q)$. Set $D(z\Vert z_t)=D_X(p\Vert x_t)+D_Y(q\Vert y_t)$. We will also use the divergences between consecutive strategies,
\[
\begin{aligned}
 K_X&=D_X(x\Vert x'),& K_Y&=D_Y(y\Vert y'),\\
 P_X&=D_X(x'\Vert x),& P_Y&=D_Y(y'\Vert y),
\end{aligned}
\]
and their symmetric sums $J_X=K_X+P_X$ and $J_Y=K_Y+P_Y$.

\begin{mainlemma}[Changes in consecutive strategies]\label{movement}
For either update order,
\begin{align}
 J_X&=-u^\top A(y+av_-),\label{jx}\\
 J_Y&=(\widetilde x+bw)^\top Av.\label{jy}
\end{align}
\end{mainlemma}
\begin{proof}
By the definition of KL divergence,
\[
 J_X=\frac{\KL(x\Vert x')+\KL(x'\Vert x)}{\eta_X}
 =\frac{(x'-x)^\top(\log x'-\log x)}{\eta_X}.
\]
Substituting \eqref{logx} and using $u^\top\mathbf 1=0$ gives \eqref{jx}. The identity for player $Y$ follows analogously from \eqref{logy}.
\end{proof}
Lemma~\ref{movement} expresses the effect of each player's movement on its predicted payoff exactly in terms of a nonnegative divergence.

\subsection{The Change in KL Divergence}
We consider the change in the weighted KL divergence relative to an arbitrary fixed profile $z=(p,q)$. This generality will allow us to use a subsequential limit as the comparison profile before establishing that it is Nash.

\begin{mainlemma}[Change in weighted KL divergence]\label{change}
For every fixed comparison profile $z=(p,q)$,
\begin{equation}\label{changeeq}
\begin{aligned}
 D(z\Vert z_{t+1})-D(z\Vert z_t)
 ={}&K_X+K_Y-(x-p)^\top A(y+av_-)\\
 &+(\widetilde x+bw)^\top A(y-q).
\end{aligned}
\end{equation}
\end{mainlemma}
\begin{proof}
For player $X$, expanding the KL divergences gives
\[
\begin{aligned}
 D_X(p\Vert x')-D_X(p\Vert x)
 &=\frac{1}{\eta_X}p^\top(\log x-\log x')\\
 &=K_X+\frac{1}{\eta_X}(p-x)^\top(\log x-\log x')\\
 &=K_X-(x-p)^\top A(y+av_-),
\end{aligned}
\]
where the last equality follows from \eqref{logx}. Similarly, applying \eqref{logy} gives
\[
 D_Y(q\Vert y')-D_Y(q\Vert y)=K_Y+(\widetilde x+bw)^\top A(y-q).
\]
Adding the two identities proves the claim.
\end{proof}

To understand the additional terms in \eqref{changeeq}, first consider simultaneous updates without prediction. Setting $a=b=\chi=0$ gives
\[
 D(z\Vert z_{t+1})-D(z\Vert z_t)=K_X+K_Y-(x^\top Aq-p^\top Ay).
\]
If $z$ is a fully mixed Nash equilibrium, then $x^\top Aq$ and $p^\top Ay$ both equal the game value. Hence the change is $K_X+K_Y\ge0$. Ordinary simultaneous MWU therefore increases the KL divergence from a fully mixed equilibrium whenever either player changes its strategy. Prediction and alternation introduce terms that can reverse this inequality.

\subsection{Incorporating Prediction into the Potential}
Define
\begin{equation}\label{potential}
\begin{aligned}
 \Psi_t(z)={}&D(z\Vert z_t)+a(x-p)^\top Ay_-\\
 &-b\widetilde x_-^\top A(y-q)-\ell(x^\top Ay-p^\top Aq),
\end{aligned}
\end{equation}
where $\ell\in\mathbb R$ is a parameter we will choose later. The second and third terms correspond to the players' predictions. Their changes between consecutive iterations cancel the prediction terms in \eqref{changeeq}. The final term allows us to redistribute the contribution of the current payoff between the two players. This flexibility will be particularly useful when the players use different prediction strengths.

For a comparison profile $z=(p,q)$, define $G_t(z)=\widetilde x^\top Aq-p^\top Ay$. When $z$ is a Nash equilibrium, the saddle-point inequalities imply $\widetilde x^\top Aq\ge p^\top Aq\ge p^\top Ay$, so $G_t(z)\ge0$. Finally, define
\begin{equation}\label{coeff}
 k_X=a+\chi-\ell,\qquad k_Y=b+\ell.
\end{equation}
Independently of our choice of $\ell$,
\begin{equation}\label{coeffsum}
 \boxed{k_X+k_Y=a+b+\chi.}
\end{equation}

\begin{mainlemma}[Common potential identity]\label{identity}
For every fixed comparison profile $z=(p,q)$, every $\ell\in\mathbb R$, and either update order,
\begin{equation}\label{identityeq}
\begin{aligned}
 \Psi_{t+1}(z)-\Psi_t(z)
 ={}&-G_t(z)+K_X-k_XJ_X+K_Y-k_YJ_Y\\
 &-ak_Xu^\top Av_-+bk_Yw^\top Av-(1-\chi)\ell u^\top Av.
\end{aligned}
\end{equation}
\end{mainlemma}
\begin{proof}
The changes in the prediction terms in \eqref{potential} are
\[
\begin{aligned}
 a(x'-p)^\top Ay-a(x-p)^\top Ay_-&=au^\top Ay+a(x-p)^\top Av_-,\\
 -b\widetilde x^\top A(y'-q)+b\widetilde x_-^\top A(y-q)
 &=-b\widetilde x^\top Av-bw^\top A(y-q).
\end{aligned}
\]
Adding these expressions to \eqref{changeeq} cancels the terms $-a(x-p)^\top Av_-$ and $bw^\top A(y-q)$ arising from the predictions. The remaining payoff terms satisfy
\[
\begin{aligned}
 -(x-p)^\top Ay+\widetilde x^\top A(y-q)
 &=p^\top Ay-\widetilde x^\top Aq+(\widetilde x-x)^\top Ay\\
 &=-G_t(z)+\chi u^\top Ay.
\end{aligned}
\]
Consequently,
\begin{equation}\label{prepay}
\begin{aligned}
 \Psi_{t+1}(z)-\Psi_t(z)
 ={}&-G_t(z)+K_X+K_Y+(a+\chi)u^\top Ay\\
 &-b\widetilde x^\top Av-\ell(x'^\top Ay'-x^\top Ay).
\end{aligned}
\end{equation}
By bilinearity and $x'=\widetilde x+(1-\chi)u$,
\[
 x'^\top Ay'-x^\top Ay=u^\top Ay+x'^\top Av
 =u^\top Ay+\widetilde x^\top Av+(1-\chi)u^\top Av.
\]
Substituting into \eqref{prepay} and using \eqref{coeff} gives
\begin{equation}\label{beforej}
\begin{aligned}
 \Psi_{t+1}(z)-\Psi_t(z)
 ={}&-G_t(z)+K_X+K_Y+k_Xu^\top Ay\\
 &-k_Y\widetilde x^\top Av-(1-\chi)\ell u^\top Av.
\end{aligned}
\end{equation}
Finally, Lemma~\ref{movement} implies
\[
 u^\top Ay=-J_X-au^\top Av_-,\qquad
 \widetilde x^\top Av=J_Y-bw^\top Av.
\]
Substituting these equalities into \eqref{beforej} proves \eqref{identityeq}.
\end{proof}

\subsection{The Effect of the Update Order}
Lemma~\ref{identity} separates the change in the potential into three groups of terms. First, $-G_t(z)$ is nonpositive whenever $z$ is a Nash equilibrium. Second, each player's movement contributes
\begin{equation}\label{orientation}
 K_i-k_iJ_i=-\left(k_i-\frac12\right)J_i+\frac12(K_i-P_i).
\end{equation}
For sufficiently small learning rates and fixed prediction strengths, the two orientations of KL divergence agree to second order. Thus the leading contribution is $-(k_i-1/2)J_i$. Third, the remaining terms
\[
 -ak_Xu^\top Av_-+bk_Yw^\top Av-(1-\chi)\ell u^\top Av
\]
involve products of the players' movements. In the next section we establish when these terms can be absorbed by the decrease in \eqref{orientation}.

By \eqref{coeffsum}, a choice of $\ell$ giving $k_X>1/2$ and $k_Y>1/2$ exists precisely when $a+b+\chi>1$. For example, choosing $\ell=(a+\chi-b)/2$ gives $k_X=k_Y=(a+b+\chi)/2$.
\begin{center}
\begin{tabular}{@{}lll@{}}
\toprule
 & Simultaneous & Alternating\\\midrule
$k_X+k_Y$ & $a+b$ & $a+b+1$\\
Balanced choice of $k_X,k_Y$ & $(a+b)/2$ & $(a+b+1)/2$\\
$k_i-1/2$ & $(a+b-1)/2$ & $(a+b)/2$\\
Positive leading decrease & $a+b>1$ & $a+b>0$\\\bottomrule
\end{tabular}
\end{center}
Alternation also eliminates the final term in \eqref{identityeq} for every choice of $\ell$. This gives us additional flexibility when optimizing the learning rates for alternating updates.

When both players use half prediction, the balanced choice gives $k_X=k_Y=1/2$ for simultaneous updates and $k_X=k_Y=1$ for alternating updates. Thus alternating OMWU with half prediction has the same leading coefficients as standard simultaneous OMWU with full prediction.

The identity alone does not establish convergence or the necessity of these prediction conditions. We next derive a quantitative decrease inequality that establishes sufficiency in conjunction with the convergence argument. Necessity will follow from our counterexamples.

\label{decrease}
We start from the potential identity in Lemma~\ref{identity}. We first derive two estimates for KL divergence and then determine when the decrease associated with each player's movement is sufficient to offset the remaining terms in the identity.

Define the scaled movements
\[
 U=\frac{\|u\|_1}{\sqrt{\eta_X}},\qquad V=\frac{\|v\|_1}{\sqrt{\eta_Y}},
\]
and similarly define $U_-$ and $V_-$ for the preceding iteration. We also write $U_X=U$ and $U_Y=V$. Recall that $r=\sqrt{\eta_X\eta_Y}$. Since every entry of $A$ belongs to $[-1,1]$,
\begin{equation}\label{movementproduct}
 |u^\top Av|\le\|u\|_1\|v\|_1=rUV.
\end{equation}
The same inequality holds when either movement is taken from the preceding iteration.

\subsection{Two Estimates for KL Divergence}
Pinsker's inequality provides a quadratic lower estimate on KL divergence. Retaining a fourth-order term will allow us to establish convergence at the critical learning rate, where the quadratic decrease in our potential vanishes.

\begin{mainlemma}[Fourth-order Pinsker inequality]\label{pinsker}
For any two strictly positive probability distributions $p$ and $q$,
\begin{equation}\label{pinskerineq}
 \KL(p\Vert q)\ge\frac12\|p-q\|_1^2+\frac1{36}\|p-q\|_1^4.
\end{equation}
\end{mainlemma}
\begin{proof}
The claim is immediate when $p=q$. Otherwise, let
\[
 S=\{j:p_j>q_j\},\qquad Q=\sum_{j\in S}q_j,\qquad d=\frac12\|p-q\|_1.
\]
By the log-sum inequality, $\KL(p\Vert q)\ge f(Q+d)$, where
\[
 f(x)=x\log\frac{x}{Q}+(1-x)\log\frac{1-x}{1-Q}.
\]
We have $f(Q)=f'(Q)=0$ and $f''(x)=1/[x(1-x)]\ge4+16(x-1/2)^2$. Integrating twice gives
\[
\begin{aligned}
 f(Q+d)&\ge2d^2+16\int_0^d(d-t)(Q+t-1/2)^2\,dt\\
 &\ge2d^2+16d^4\min_{c\in\mathbb R}\int_0^1(1-t)(c+t)^2\,dt
 =2d^2+\frac49d^4.
\end{aligned}
\]
Substituting $d=\|p-q\|_1/2$ proves the claim.
\end{proof}

Applying Lemma~\ref{pinsker} to consecutive strategies gives $K_i,P_i\ge U_i^2/2+\eta_i U_i^4/36$, and consequently
\begin{equation}\label{symkl}
 J_i\ge U_i^2+\frac{\eta_i}{18}U_i^4.
\end{equation}
Our second estimate quantifies the difference between the two orientations of KL divergence. This will be useful when $k_i<1$.

\begin{mainlemma}[Comparing the two orientations of KL divergence]\label{comparekl}
For either update order and each player $i\in\{X,Y\}$,
\begin{equation}\label{klratio}
 K_i\le\left(\frac12+\frac{\eta_i(1+2\lambda_i)}6\right)J_i.
\end{equation}
\end{mainlemma}
\begin{proof}
Consider a coordinate whose probability changes from $p>0$ to $q>0$, and write $h=\log(q/p)$. Taylor's formula with integral remainder gives
\[
 p\log(p/q)-p+q=ph^2\int_0^1(1-t)e^{th}\,dt,\qquad
 (q-p)h=ph^2\int_0^1e^{th}\,dt.
\]
The difference between the first integral and half the second satisfies
\[
 \int_0^1(1/2-t)e^{th}\,dt=-\frac h2\int_0^1t(1-t)e^{th}\,dt.
\]
Moreover, integrating by parts twice gives
\[
 \int_0^1\big(1-6t(1-t)\big)e^{th}\,dt
 =\frac{h^2}{2}\int_0^1t^2(1-t)^2e^{th}\,dt\ge0.
\]
It follows that $\int_0^1t(1-t)e^{th}\,dt\le\frac16\int_0^1e^{th}\,dt$. Combining these estimates yields
\[
 p\log(p/q)-p+q\le\left(\frac12+\frac{|h|}{12}\right)(q-p)h.
\]
Every predicted utility belongs to $[-(1+2\lambda_i),1+2\lambda_i]$. The log normalizer lies between the smallest and largest unnormalized log increments, so $|h|\le2\eta_i(1+2\lambda_i)$. Summing over coordinates cancels the terms $-p+q$. Dividing by $\eta_i$ gives \eqref{klratio}.
\end{proof}

\subsection{The Decrease Associated with Each Player}
We now return to the terms $K_i-k_iJ_i$ in Lemma~\ref{identity}. Recall that we may choose any coefficients satisfying $k_X+k_Y=a+b+\chi$. For each player $i$, define
\begin{equation}\label{margins}
 \sigma_i=\begin{cases}
 0,&k_i\ge1,\\
 \eta_i(1+2\lambda_i)/6,&k_i<1,
 \end{cases}
 \qquad c_i=k_i-\tfrac12-\sigma_i.
\end{equation}
Throughout the remainder of this section, we assume $c_X,c_Y>0$. The distinction between the two cases in \eqref{margins} avoids an unnecessary restriction on the learning rates when $k_i\ge1$.

\begin{mainlemma}[Individual decrease]\label{individual}
For each player $i\in\{X,Y\}$,
\begin{equation}\label{individualeq}
 k_iJ_i-K_i\ge c_i\left(U_i^2+\frac{\eta_i}{18}U_i^4\right).
\end{equation}
\end{mainlemma}
\begin{proof}
Suppose first that $k_i<1$. Lemma~\ref{comparekl} gives
\[
 k_iJ_i-K_i\ge\left(k_i-\frac12-\frac{\eta_i(1+2\lambda_i)}6\right)J_i=c_iJ_i.
\]
The result follows from \eqref{symkl}. Now suppose $k_i\ge1$. Since $J_i=K_i+P_i$, Lemma~\ref{pinsker} gives
\[
\begin{aligned}
 k_iJ_i-K_i&=(k_i-1)J_i+P_i\\
 &\ge(k_i-1)\left(U_i^2+\frac{\eta_i}{18}U_i^4\right)
 +\frac12U_i^2+\frac{\eta_i}{36}U_i^4\\
 &=\left(k_i-\frac12\right)\left(U_i^2+\frac{\eta_i}{18}U_i^4\right).
\end{aligned}
\]
Since $\sigma_i=0$ in this case, the claim follows.
\end{proof}

\subsection{A Common Decrease Inequality}
It remains to account for the three terms in Lemma~\ref{identity} involving products of the players' movements. Define
\[
 L_X=ak_X,\qquad L_Y=bk_Y,\qquad C=L_X+L_Y+(1-\chi)|\ell|.
\]
Using \eqref{movementproduct} and $w=(1-\chi)u_-+\chi u$, the sum of these terms is at most
\begin{equation}\label{mixed}
 r\big[L_XUV_-+L_Y\big((1-\chi)U_-+\chi U\big)V+(1-\chi)|\ell|UV\big].
\end{equation}
Two of the products may involve movements from different iterations. To account for these terms, we augment our potential by the corresponding squared movements from the preceding iteration. Let $\tau=\sqrt{c_Y/c_X}$ and define
\begin{equation}\label{augmented}
 \Phi_t(z)=\Psi_t(z)+\frac r2\left((1-\chi)\frac{L_Y}{\tau}U_-^2+L_X\tau V_-^2\right).
\end{equation}
Our choice of $\tau$ balances the decrease associated with the two players.

\begin{mainlemma}[Common decrease inequality]\label{commondecrease}
Suppose $c_X,c_Y>0$, and define
\begin{equation}\label{rc}
 r_c=\frac{2\sqrt{c_Xc_Y}}{ak_X+bk_Y+(1-\chi)|\ell|}.
\end{equation}
Then, for every fixed comparison profile $z$,
\begin{equation}\label{descent}
\begin{aligned}
 \Phi_t(z)-\Phi_{t+1}(z)\ge{}&G_t(z)+\left(1-\frac r{r_c}\right)(c_XU^2+c_YV^2)\\
 &+\frac1{18}\left(c_X\eta_XU^4+c_Y\eta_YV^4\right).
\end{aligned}
\end{equation}
\end{mainlemma}
\begin{proof}
The positive coefficients imply $s+\chi>1$, hence $s>0$ and $C>0$. Applying Young's inequality to the products in \eqref{mixed} that involve preceding movements gives
\[
\begin{aligned}
 rL_XUV_-&\le\frac{rL_X}{2}\left(\frac{U^2}{\tau}+\tau V_-^2\right),\\
 r(1-\chi)L_YU_-V&\le\frac{r(1-\chi)L_Y}{2}\left(\frac{U_-^2}{\tau}+\tau V^2\right).
\end{aligned}
\]
For the remaining products we use
\[
 r\big(\chi L_Y+(1-\chi)|\ell|\big)UV
 \le\frac r2\big(\chi L_Y+(1-\chi)|\ell|\big)\left(\frac{U^2}{\tau}+\tau V^2\right).
\]
By \eqref{augmented}, the terms involving $U_-^2$ and $V_-^2$ cancel when computing the change in the augmented potential. Combining these estimates with Lemmas~\ref{identity} and~\ref{individual} gives
\[
\begin{aligned}
 \Phi_t(z)-\Phi_{t+1}(z)\ge{}&G_t(z)+c_XU^2+c_YV^2
 -\frac{rC}{2}\left(\frac{U^2}{\tau}+\tau V^2\right)\\
 &+\frac1{18}\left(c_X\eta_XU^4+c_Y\eta_YV^4\right).
\end{aligned}
\]
Since $U^2/\tau+\tau V^2=(c_XU^2+c_YV^2)/\sqrt{c_Xc_Y}$, substituting \eqref{rc} proves \eqref{descent}.
\end{proof}

\subsection{Consequences of the Decrease Inequality}
\paragraph{Strictly below the critical learning rate.}
Suppose $r<r_c$ and let $z$ be a Nash equilibrium. Since $G_t(z)\ge0$, the potential decreases by at least a positive multiple of the squared movements. The terms added to $D(z\Vert z_t)$ in $\Phi_t(z)$ are bounded for fixed algorithm parameters. Hence $\Phi_t(z)$ is bounded below. Summing \eqref{descent} gives
\begin{equation}\label{squares}
 \sum_{t=0}^\infty\left(\|x_{t+1}-x_t\|_1^2+\|y_{t+1}-y_t\|_1^2\right)<\infty.
\end{equation}
We also obtain
\begin{equation}\label{sumg}
 \sum_{t=0}^\infty G_t(z)<\infty
\end{equation}
and
\begin{equation}\label{boundedd}
 \sup_{t\ge0}D(z\Vert z_t)<\infty.
\end{equation}
Together with the update identities and strict decrease, these properties will allow us to establish linear convergence to a single strictly complementary equilibrium.

\paragraph{At the critical learning rate.}
Suppose instead that $r=r_c$. The quadratic term in \eqref{descent} vanishes. However, the fourth-order term remains strictly positive whenever either player changes its strategy. Consequently,
\begin{equation}\label{fourths}
 \sum_{t=0}^\infty\left(\|x_{t+1}-x_t\|_1^4+\|y_{t+1}-y_t\|_1^4\right)<\infty.
\end{equation}
In particular, $\|z_{t+1}-z_t\|_1\to0$. Equations \eqref{sumg} and \eqref{boundedd} also continue to hold. These weaker properties will suffice to establish convergence to a single Nash equilibrium. Determining whether convergence remains linear at equality requires a separate analysis of the local dynamics.

\subsection{Sufficient Learning Rates for Simultaneous OMWU}
Suppose $\chi=0$ and $s=a+b>1$. Choose $k_X=k_Y=s/2$ and $\ell=(a-b)/2$. Then $c_i=(s-1)/2-\sigma_i$ and $C=(s^2+|a-b|)/2$. Since $\sqrt{c_Xc_Y}\ge\min_i c_i$ for positive $c_i$, a sufficient condition for $c_X,c_Y>0$ and $r<r_c$ is
\begin{equation}\label{simsufficient}
 \max_i\sigma_i+r\left(\frac{s^2}{4}+\frac{|a-b|}{4}\right)<\frac{s-1}{2}.
\end{equation}
For every fixed $a,b\ge0$ satisfying $a+b>1$, this condition holds for all sufficiently small positive learning rates. This is the joint sufficient learning-rate condition used to obtain the simultaneous conditions in Theorem~\ref{cut}.

\begin{maincor}[Standard simultaneous OMWU]\label{standarddec}
Suppose $a=b=1$ and $\chi=0$. With the balanced coefficients above, for every fixed comparison profile $z$,
\begin{equation}\label{standardineq}
 \Phi_t(z)-\Phi_{t+1}(z)\ge G_t(z)+\frac{1-2r}{2}(U^2+V^2)+\frac1{36}(\eta_XU^4+\eta_YV^4).
\end{equation}
Consequently, the potential is nonincreasing relative to every Nash equilibrium whenever $\sqrt{\eta_X\eta_Y}\le1/2$.
\end{maincor}
\begin{proof}
Taking $a=b=1$ gives $k_X=k_Y=1$ and $\ell=0$. Hence $c_X=c_Y=1/2$, $C=2$, and $r_c=1/2$. Substituting into \eqref{descent} proves the claim.
\end{proof}
The restriction depends only on the geometric mean of the learning rates. Either learning rate may exceed $1/2$ provided that the other is sufficiently small.

\section{Sharp Learning Rates for Alternating OMWU}\label{alt}
We now specialize Lemma~\ref{commondecrease} to alternating updates. Alternation increases the sum of the coefficients $k_X$ and $k_Y$ by one. It also eliminates the term involving $|\ell|$ in the denominator of \eqref{rc}, allowing us to redistribute these coefficients without introducing an additional penalty.

Write $a=\lambda_X$, $b=\lambda_Y$, $s=a+b$, and $r=\sqrt{\eta_X\eta_Y}$. Throughout this section, let $M=\max\{a,b\}$ and $m=\min\{a,b\}$. Under alternating updates, $\chi=1$ and $k_X+k_Y=1+s$. The augmented potential in \eqref{augmented} simplifies to $\Phi_t(z)=\Psi_t(z)+(r/2)ak_X\tau V_-^2$, while the critical learning rate in \eqref{rc} becomes
\begin{equation}\label{altrc}
 r_c=\frac{2\sqrt{c_Xc_Y}}{ak_X+bk_Y}.
\end{equation}
Our objective is to choose $k_X$ and $k_Y$ to maximize the range of learning rates for which Lemma~\ref{commondecrease} guarantees a decrease.

\subsection{Equal Prediction Strengths}
Suppose $a=b=\lambda\ge1/2$. Choosing the coefficients equally gives $k_X=k_Y=1/2+\lambda$. Since both coefficients are at least one, \eqref{margins} gives $c_X=c_Y=\lambda$. Substituting into \eqref{altrc}, we obtain
\[
 r_c=\frac{2\lambda}{2\lambda(1/2+\lambda)}=\frac{2}{1+2\lambda}.
\]
Consequently, Lemma~\ref{commondecrease} yields the following result.

\begin{maincor}[Equal prediction strengths]\label{equalalt}
Suppose both players use alternating OMWU with prediction strength $\lambda\ge1/2$. With the equal coefficients above, for every fixed comparison profile $z$,
\begin{equation}\label{equalaltineq}
\begin{aligned}
 \Phi_t(z)-\Phi_{t+1}(z)\ge{}&G_t(z)+\lambda\left(1-\frac{r(1+2\lambda)}2\right)(U^2+V^2)\\
 &+\frac{\lambda}{18}(\eta_XU^4+\eta_YV^4).
\end{aligned}
\end{equation}
In particular, the potential is nonincreasing relative to every Nash equilibrium whenever $r\le2/(1+2\lambda)$.
\end{maincor}

For standard alternating OMWU, taking $\lambda=1$ gives
\begin{equation}\label{standardalt}
 \Phi_t(z)-\Phi_{t+1}(z)\ge G_t(z)+\left(1-\frac{3r}{2}\right)(U^2+V^2)
 +\frac1{18}(\eta_XU^4+\eta_YV^4).
\end{equation}
Thus, for $r<2/3$, the potential decreases by at least a positive multiple of the squared movements whenever $z$ is a Nash equilibrium. At $r=2/3$, the coefficient on the squared movements vanishes. However, \eqref{standardalt} still gives
\[
 \Phi_t(z)-\Phi_{t+1}(z)\ge G_t(z)+\frac1{18}(\eta_XU^4+\eta_YV^4).
\]
As we will establish in Appendix~\ref{point}, this remaining decrease suffices for convergence to a single Nash equilibrium. The counterexamples presented later establish that the threshold $2/3$ is sharp.

\subsection{Optimizing the Learning Rate for Unequal Prediction Strengths}
Suppose now that $s\ge1$. We restrict our attention to $k_X,k_Y\ge1$. This allows us to apply the second case of Lemma~\ref{individual} to both players, avoiding the learning-rate-dependent corrections in \eqref{margins}. We therefore have $c_X=k_X-1/2$ and $c_Y=k_Y-1/2$. The constraints become
\begin{equation}\label{altconstraints}
 c_X+c_Y=s,\qquad c_X,c_Y\ge\frac12.
\end{equation}
Using $a+b=s=c_X+c_Y$, we can rewrite the denominator in \eqref{altrc} as
\[
 ak_X+bk_Y=a(c_X+1/2)+b(c_Y+1/2)=(a+1/2)c_X+(b+1/2)c_Y.
\]
Hence
\begin{equation}\label{altrewrite}
 r_c=\frac{2\sqrt{c_Xc_Y}}{(a+1/2)c_X+(b+1/2)c_Y}.
\end{equation}

\begin{mainlemma}[Optimizing the alternating learning rate]\label{optalt}
Suppose $s\ge1$. Among all coefficients satisfying \eqref{altconstraints}, the largest value of $r_c$ is
\begin{equation}\label{altcases}
 R_{\mathrm{alt}}=\begin{cases}
 \displaystyle\frac{2}{\sqrt{(1+2a)(1+2b)}},&2sm\ge1,\\[8pt]
 \displaystyle\frac{\sqrt{2s-1}}{M+sm},&2sm<1.
 \end{cases}
\end{equation}
\end{mainlemma}
\begin{proof}
Define $r_*=2/\sqrt{(1+2a)(1+2b)}$. From \eqref{altrewrite}, we obtain
\begin{equation}\label{altdifference}
 \frac1{r_c^2}-\frac1{r_*^2}
 =\frac{\big((a+1/2)c_X-(b+1/2)c_Y\big)^2}{4c_Xc_Y}\ge0.
\end{equation}
Consequently, $r_c\le r_*$, with equality precisely when
\begin{equation}\label{altbalance}
 (a+1/2)c_X=(b+1/2)c_Y.
\end{equation}
Combining this equality with $c_X+c_Y=s$ gives
\begin{equation}\label{altopt}
 c_X=\frac{s(1+2b)}{2(1+s)},\qquad c_Y=\frac{s(1+2a)}{2(1+s)}.
\end{equation}
The smaller of these quantities is $s(1+2m)/(2(1+s))$. Thus, the choice in \eqref{altopt} satisfies both lower constraints in \eqref{altconstraints} precisely when $s(1+2m)\ge1+s$, or equivalently $2sm\ge1$. This establishes the first case.

For the second case, suppose without loss of generality that $a\ge b$. The unconstrained maximizer in \eqref{altopt} then satisfies $c_X<1/2$. To determine the constrained maximizer, write
\[
 \frac2{r_c}=\left(a+\frac12\right)\sqrt{\frac{c_X}{c_Y}}
 +\left(b+\frac12\right)\sqrt{\frac{c_Y}{c_X}}.
\]
As a function of $\sqrt{c_X/c_Y}$, this expression decreases until reaching its unconstrained minimum and increases thereafter. The constrained minimum therefore occurs at $c_X=1/2$ and $c_Y=s-1/2$, or equivalently $k_X=1$ and $k_Y=s$. Substituting into \eqref{altrc} gives
\[
 r_c=\frac{2\sqrt{(1/2)(s-1/2)}}{a+bs}=\frac{\sqrt{2s-1}}{M+sm}.
\]
The case $b\ge a$ follows by interchanging the coefficients.
\end{proof}

The condition $2sm\ge1$ in the first alternating case of Theorem~\ref{cut} therefore arises directly from the feasibility of the optimal coefficients in \eqref{altopt}. When this condition fails and $s\ge1$, the two expressions in \eqref{altcases} satisfy
\begin{equation}\label{altgap}
 \frac1{R_{\mathrm{alt}}^2}-\frac1{r_*^2}
 =\frac{(1-2sm)^2}{4(2s-1)}>0.
\end{equation}
Thus, in this region, our sufficient learning-rate condition lies strictly below $r_*$. Whether the larger threshold guarantees convergence in every game remains open.

\subsection{Arbitrarily Small Positive Prediction}
The preceding argument requires $s\ge1$ to ensure that both coefficients can be chosen to be at least one. We now consider $0<s<1$. In this regime, we use the comparison between the two orientations of KL divergence in Lemma~\ref{comparekl}.

\begin{mainlemma}[Small positive prediction strengths]\label{smallalt}
Suppose $0<s<1$ and
\begin{equation}\label{smallaltstep}
 \max\{\eta_X,\eta_Y\}\le\frac{s}{1+2M}.
\end{equation}
Then there exists a choice of coefficients for which $c_X,c_Y>0$ and $r<r_c$.
\end{mainlemma}
\begin{proof}
Choose $k_X=k_Y=(1+s)/2$. Since both coefficients are smaller than one, \eqref{margins} and \eqref{smallaltstep} give
\[
 c_i=\frac s2-\frac{\eta_i(1+2\lambda_i)}6\ge\frac s2-\frac s6=\frac s3>0.
\]
Moreover, $C=ak_X+bk_Y=s(1+s)/2$. Since $2M\ge s$,
\[
 rC\le\frac{s}{1+2M}\cdot\frac{s(1+s)}2\le\frac{s^2}{2}
 <\frac{2s}{3}\le2\sqrt{c_Xc_Y}.
\]
It follows that $r<2\sqrt{c_Xc_Y}/C=r_c$.
\end{proof}

In particular, suppose player $X$ uses prediction strength $\varepsilon\in(0,1)$ and player $Y$ uses ordinary MWU. The condition $\max\{\eta_X,\eta_Y\}\le\varepsilon/(1+2\varepsilon)$ suffices for a decrease proportional to the squared movements relative to every Nash equilibrium. Thus, arbitrarily small prediction by a single player suffices under alternation for sufficiently small learning rates.

\subsection{Summary of Learning-Rate Guarantees}
Table~\ref{tab:steps} summarizes the linear convergence guarantees established in the subsequent sections and the impossibility results established by our counterexamples.
\begin{table}[htbp]
\caption{Sufficient learning-rate conditions for linear last-iterate convergence, where $r=\sqrt{\eta_X\eta_Y}$. A failure means that every positive learning-rate pair admits a game in which the last iterate fails to converge to equilibrium.}
\label{tab:steps}
\centering
\begin{tabular}{@{}lll@{}}
\toprule
Prediction strengths $(a,b)$ & Simultaneous & Alternating\\\midrule
$(0,0)$ & Fails & Fails\\
$(1/2,1/2)$ & Fails & $r<1$\\
$(1,0)$ or $(0,1)$ & Fails & $r\le1$\\
$(1,1)$ & $r\le1/2$ & $r<2/3$\\
$0<a+b<1$ & Fails & $\max_i\eta_i\le s/(1+2M)$\\\bottomrule
\end{tabular}
\Description{Alternating updates admit linear convergence for positive prediction strengths even when simultaneous updates can fail for all positive learning rates.}
\end{table}
Alternating updates permit linear convergence throughout a region of prediction strengths where simultaneous updates can fail for every positive learning rate. The distinction between strict and non-strict inequalities in Table~\ref{tab:steps} is deliberate. When both players use half prediction, alternating updates guarantee convergence at $r=1$, but convergence can be polynomially slow. When only one player uses full prediction and the other uses ordinary MWU, alternating updates guarantee linear convergence even at $r=1$.

We next show how the decrease properties established above imply convergence to a particular Nash equilibrium, including in games that admit infinitely many equilibria.

\section{Convergence to a Single Nash Equilibrium}\label{point}
We now establish that the decrease inequalities derived in the preceding sections imply convergence of the last iterate to a single Nash equilibrium. Our argument applies to both update orders, including the critical learning rates at which the quadratic decrease in the potential vanishes.

We first identify precisely which actions retain positive probability. We then establish convergence to a single strategy profile by changing the comparison profile in our potential. Finally, we show that the limiting profile is a Nash equilibrium. Throughout this section, let $v$ denote the value of the game and write $r=\sqrt{\eta_X\eta_Y}$.

\subsection{A Strictly Complementary Reference Equilibrium}
\begin{mainlemma}[Existence of a strictly complementary equilibrium]\label{refeq}
Every finite two-player zero-sum matrix game admits a Nash equilibrium $(\bar x,\bar y)$ satisfying
\[
 \bar x_i=0\implies (A\bar y)_i>v,\qquad
 \bar y_j=0\implies (A^\top\bar x)_j<v.
\]
\end{mainlemma}
\begin{proof}
Let $B=A-v\mathbf 1\mathbf 1^\top$. The sets of optimal strategies are
\[
 \mathcal X^*=\{x\in\Delta_m:B^\top x\le0\},\qquad
 \mathcal Y^*=\{y\in\Delta_n:By\ge0\}.
\]
Consider a row action $i$ receiving zero probability under every optimal row strategy. The system $x\ge0$, $B^\top x\le0$, $x_i>0$ is infeasible, since any feasible vector could be normalized to obtain an optimal row strategy assigning positive probability to $i$. By Farkas' lemma, there exists $\mu\ge0$ satisfying $B\mu\ge\mathbf e_i$, where $\mathbf e_i$ is the $i$-th standard basis vector. Normalizing $\mu$ gives an optimal column strategy $y^{(i)}$ satisfying $(Ay^{(i)})_i>v$.

Thus, every row action absent from all equilibria is strictly suboptimal against some optimal column strategy. The analogous statement for column actions follows by applying the same argument to $-A^\top$.

For each player, average the finitely many optimal strategies witnessing these strict inequalities together with one optimal strategy witnessing positive probability for each action that occurs in some equilibrium. By convexity, the resulting strategies remain optimal. Every action absent from their supports is strictly suboptimal against the corresponding opponent strategy.
\end{proof}

Fix such an equilibrium $\bar z=(\bar x,\bar y)$ and define
\[
 S_X=\operatorname{supp}(\bar x),\qquad S_Y=\operatorname{supp}(\bar y).
\]
These sets contain precisely the actions that receive positive probability in at least one Nash equilibrium. Indeed, an optimal strategy cannot assign positive probability to an action that is strictly suboptimal against an optimal opponent strategy. Moreover, every Nash equilibrium $(p,q)$ satisfies
\begin{equation}\label{allequal}
 (Aq)_i=v\quad(i\in S_X),\qquad (A^\top p)_j=v\quad(j\in S_Y).
\end{equation}
Since $\bar x$ and $q$ are optimal strategies, $\bar x^\top Aq=v$. Every coordinate of $Aq$ is at least $v$, so equality requires every action receiving positive probability under $\bar x$ to yield exactly $v$. The column player's statement follows analogously.

We use $\bar z$ as a reference equilibrium throughout the proof. The equilibrium reached by the dynamics may differ from $\bar z$.

\subsection{Which Actions Retain Positive Probability?}
Define
\[
 m_t^X=\sum_{i\notin S_X}x_{t,i},\qquad
 m_t^Y=\sum_{j\notin S_Y}y_{t,j},\qquad m_t=m_t^X+m_t^Y.
\]
Thus, $m_t$ is the total probability assigned to actions absent from every Nash equilibrium.

\begin{mainlemma}[Limiting support]\label{support}
Suppose the conditions of Lemma~\ref{commondecrease} hold with $r\le r_c$. Then
\begin{equation}\label{mass}
 \sum_{t=0}^\infty m_t<\infty,
\end{equation}
and there exists $\delta>0$ such that, for every $t\ge0$,
\begin{equation}\label{supported}
 x_{t,i}\ge\delta\quad(i\in S_X),\qquad y_{t,j}\ge\delta\quad(j\in S_Y).
\end{equation}
Furthermore,
\begin{equation}\label{vanishing}
 \|z_{t+1}-z_t\|_1\longrightarrow0.
\end{equation}
\end{mainlemma}
\begin{proof}
Applying Lemma~\ref{commondecrease} with comparison profile $\bar z$ gives
\[
 \Phi_t(\bar z)-\Phi_{t+1}(\bar z)\ge G_t(\bar z)\ge0.
\]
By strict complementarity and finiteness of the action sets, there exists $\kappa>0$ such that
\[
 (A\bar y)_i-v\ge\kappa\quad(i\notin S_X),\qquad
 v-(A^\top\bar x)_j\ge\kappa\quad(j\notin S_Y).
\]
Recall that $\widetilde x=x_{t+\chi}$. Consequently,
\begin{equation}\label{slackmass}
\begin{aligned}
 G_t(\bar z)&=\widetilde x^\top A\bar y-\bar x^\top Ay_t\\
 &=\sum_i\widetilde x_i\big((A\bar y)_i-v\big)
 +\sum_j y_{t,j}\big(v-(A^\top\bar x)_j\big)\\
 &\ge\kappa\big(m_{t+\chi}^X+m_t^Y\big).
\end{aligned}
\end{equation}
Since the potential is bounded below, summing over $t$ establishes \eqref{mass}. Under alternating updates, the row player's sum begins at $t=1$, which only omits its initial term.

The terms added to $D(\bar z\Vert z_t)$ in $\Phi_t(\bar z)$ are bounded. Since $\Phi_t(\bar z)$ is nonincreasing, $\sup_t D(\bar z\Vert z_t)<\infty$. Suppose some coordinate $x_{t,i}$, with $i\in S_X$, approached zero along a subsequence. Since $\bar x_i>0$, its contribution $\bar x_i\log(\bar x_i/x_{t,i})$ would diverge to infinity, while all remaining contributions are bounded below. This contradicts boundedness of the KL divergence. Applying the same argument to every supported action of both players establishes \eqref{supported}.

Finally, the fourth-order terms in Lemma~\ref{commondecrease} imply
\[
 \sum_{t=0}^\infty\left(\|x_{t+1}-x_t\|_1^4+\|y_{t+1}-y_t\|_1^4\right)<\infty,
\]
which proves \eqref{vanishing}.
\end{proof}
Every subsequential limit therefore has support exactly $S_X$ and $S_Y$. An action disappears along the trajectory if and only if it is absent from every Nash equilibrium.

\subsection{Equalization of Supported Actions}
\begin{mainlemma}[Equalization of supported actions]\label{equalize}
Let $z^*=(x^*,y^*)$ be any subsequential limit under the assumptions of Lemma~\ref{support}. Then
\begin{equation}\label{limitpayoffs}
 (Ay^*)_i=v\quad(i\in S_X),\qquad (A^\top x^*)_j=v\quad(j\in S_Y).
\end{equation}
\end{mainlemma}
\begin{proof}
Let $z_{t_k}\to z^*$. By \eqref{vanishing}, $z_{t_k-1},z_{t_k+1}\to z^*$. For two supported row actions $i,j\in S_X$, subtracting their logarithmic updates gives
\[
 \frac1{\eta_X}\left(\log\frac{x_{t+1,i}}{x_{t,i}}-\log\frac{x_{t+1,j}}{x_{t,j}}\right)
 =-(\mathbf e_i-\mathbf e_j)^\top A\big(y_t+a(y_t-y_{t-1})\big).
\]
By Lemma~\ref{support}, both probabilities remain bounded away from zero. Along the chosen subsequence, the left-hand side converges to zero. The prediction term also vanishes, giving $(Ay^*)_i=(Ay^*)_j$. An analogous argument for player $Y$, using the observations corresponding to its update order, establishes that all supported column actions have equal payoffs.

Since $x^*$ and $y^*$ are supported on $S_X$ and $S_Y$, respectively, equalization implies
\[
 \bar x^\top Ay^*=(x^*)^\top Ay^*=(x^*)^\top A\bar y.
\]
Optimality of $\bar x$ and $\bar y$ gives $\bar x^\top Ay^*\le v$ and $(x^*)^\top A\bar y\ge v$. Hence all three quantities equal $v$.
\end{proof}
Every subsequential limit has the same support and equalizes the supported actions at the game value. These properties alone do not establish convergence to a single profile. We have also yet to verify the equilibrium inequalities for unused actions.

\subsection{Convergence to a Single Strategy Profile}
We now exploit the fact that Lemma~\ref{commondecrease} holds for every fixed comparison profile.

\begin{mainlemma}[Convergence to a single profile]\label{single}
Under the assumptions of Lemma~\ref{support}, there exists a strategy profile $z^*$ such that $z_t\to z^*$.
\end{mainlemma}
\begin{proof}
By compactness, the trajectory admits a subsequential limit. Fix one such limit $z^*=(x^*,y^*)$. We apply Lemma~\ref{commondecrease} using $z^*$ as the comparison profile. Since we have yet to establish that $z^*$ is a Nash equilibrium, we cannot immediately conclude that $G_t(z^*)\ge0$. However, Lemma~\ref{equalize} implies
\[
\begin{aligned}
 G_t(z^*)&=\widetilde x^\top Ay^*-(x^*)^\top Ay_t\\
 &=\sum_{i\notin S_X}\widetilde x_i\big((Ay^*)_i-v\big)
 +\sum_{j\notin S_Y}y_{t,j}\big(v-(A^\top x^*)_j\big).
\end{aligned}
\]
All contributions from supported actions vanish. Since payoffs belong to $[-1,1]$, $|G_t(z^*)|\le2(m_{t+\chi}^X+m_t^Y)$. Lemma~\ref{support} therefore gives
\begin{equation}\label{absg}
 \sum_{t=0}^\infty|G_t(z^*)|<\infty.
\end{equation}
By Lemma~\ref{commondecrease}, $\Phi_{t+1}(z^*)\le \Phi_t(z^*)+|G_t(z^*)|$. Consequently,
\[
 \Phi_t(z^*)+\sum_{k=t}^\infty|G_k(z^*)|
\]
is nonincreasing and bounded below. Since the remaining sum converges to zero, $\Phi_t(z^*)$ has a finite limit.

Now consider any subsequential limit $w=(p,q)$, and let $z_{t_k}\to w$. By Lemma~\ref{equalize},
\begin{equation}\label{cross}
 p^\top Aq=(x^*)^\top Ay^*=p^\top Ay^*=(x^*)^\top Aq=v.
\end{equation}
The preceding and succeeding strategies converge to $w$ along the same subsequence. It follows from \eqref{cross} that all payoff corrections in $\Psi_{t_k}(z^*)$ converge to zero. The remaining terms in the augmented potential involve squared strategy movements and therefore also converge to zero. Since the coordinates in the support of $z^*$ stay bounded away from zero,
\begin{equation}\label{potentiallimit}
 \lim_{k\to\infty}\Phi_{t_k}(z^*)=D(z^*\Vert w).
\end{equation}
Taking the original subsequence converging to $z^*$ gives $\lim_{t\to\infty}\Phi_t(z^*)=D(z^*\Vert z^*)=0$. Since the entire potential sequence has the same limit, \eqref{potentiallimit} implies $D(z^*\Vert w)=0$ for every subsequential limit $w$. Therefore $w=z^*$. Compactness now implies that the entire trajectory converges to $z^*$.
\end{proof}
This argument requires neither uniqueness nor prior knowledge of which equilibrium the dynamics will select.

\subsection{Optimality of Unused Actions}
It remains to show that neither player can benefit by deviating to an unused action. The logarithmic form of the multiplicative update also identifies the asymptotic decay rate of every unused action, which will be important in the following section.

\begin{mainlemma}[Asymptotic decay of unused actions]\label{roots}
Let $z_t\to z^*=(x^*,y^*)$ as established in Lemma~\ref{single}. Then
\begin{align}
 \lim_{t\to\infty}x_{t,i}^{1/t}&=\exp\big(-\eta_X((Ay^*)_i-v)\big)\quad(i\notin S_X),\label{rowroot}\\
 \lim_{t\to\infty}y_{t,j}^{1/t}&=\exp\big(-\eta_Y(v-(A^\top x^*)_j)\big)\quad(j\notin S_Y).\label{colroot}
\end{align}
In particular, $z^*$ is a Nash equilibrium.
\end{mainlemma}
\begin{proof}
Fix an unused row action $i\notin S_X$ and a supported row action $k\in S_X$. Taking the logarithm of their probability ratio gives
\[
 \log\frac{x_{t+1,i}}{x_{t+1,k}}=\log\frac{x_{t,i}}{x_{t,k}}
 -\eta_X(\mathbf e_i-\mathbf e_k)^\top A\big(y_t+a(y_t-y_{t-1})\big).
\]
Summing from $t=0$ to $T-1$ yields
\begin{equation}\label{logratio}
\begin{aligned}
 \log\frac{x_{T,i}}{x_{T,k}}
 ={}&\log\frac{x_{0,i}}{x_{0,k}}-\eta_X\sum_{t=0}^{T-1}\big((Ay_t)_i-(Ay_t)_k\big)\\
 &-\eta_Xa(\mathbf e_i-\mathbf e_k)^\top A(y_{T-1}-y_{-1}).
\end{aligned}
\end{equation}
The final term is bounded independently of $T$, and $x_{T,k}$ remains bounded away from zero. Dividing by $T$ gives
\[
 \frac{\log x_{T,i}}T=-\frac{\eta_X}{T}\sum_{t=0}^{T-1}\big((Ay_t)_i-(Ay_t)_k\big)+O(T^{-1}).
\]
Since $y_t\to y^*$ and $(Ay^*)_k=v$, the right-hand side tends to $-\eta_X((Ay^*)_i-v)$. Exponentiating proves \eqref{rowroot}. The same argument applies to player $Y$. Under alternating updates, the observed row strategies are $x_{t+1}$ instead of $x_t$, which have the same limit. This establishes \eqref{colroot}.

Since probabilities belong to $[0,1]$, the limits in \eqref{rowroot} and \eqref{colroot} cannot exceed one. Thus $(Ay^*)_i\ge v$ for every $i\notin S_X$ and $(A^\top x^*)_j\le v$ for every $j\notin S_Y$. Together with Lemma~\ref{equalize}, these are precisely the Nash equilibrium conditions.
\end{proof}

\begin{mainprop}[Last-iterate convergence]\label{pointprop}
Suppose the coefficients in Lemma~\ref{commondecrease} satisfy $c_X,c_Y>0$ and $r\le r_c$. Then, from every strictly positive initialization, the last iterate converges to a single Nash equilibrium $z^*$. Moreover,
\[
 \operatorname{supp}(x^*)=\bigcup_{(p,q)\in\mathcal Z}\operatorname{supp}(p),\qquad
 \operatorname{supp}(y^*)=\bigcup_{(p,q)\in\mathcal Z}\operatorname{supp}(q).
\]
\end{mainprop}
This establishes convergence to a single equilibrium in the positive regions of Theorems~\ref{standard}, \ref{threshold}, and~\ref{cut}, as well as at the critical alternating learning rate in Theorem~\ref{sharpalt}. Establishing the claimed linear rates requires the additional arguments in the following sections.

\section{Why Unused Actions Cannot Remain Best Responses}\label{tie}
Proposition~\ref{pointprop} establishes convergence to a single Nash equilibrium $z^*=(x^*,y^*)$. Suppose a row action $i$ receives zero probability at this equilibrium but remains a best response, so that $x_i^*=0$ and $(Ay^*)_i=v$. By Lemma~\ref{roots}, $x_{t,i}^{1/t}\to1$. Although the probability of this action converges to zero, it does so more slowly than any geometric sequence.

Moreover, strict complementarity of the reference equilibrium $\bar z$ implies
\[
 \Gap(z_t)\ge x_t^\top A\bar y-\bar x^\top Ay_t\ge\kappa m_t
\]
for some $\kappa>0$. Thus, even one such action would prevent linear convergence of the Nash gap. The main result of this section rules out this possibility.

\begin{mainprop}[Strict complementarity of the limiting equilibrium]\label{strict}
Under the assumptions of Proposition~\ref{pointprop}, suppose additionally that
\begin{equation}\label{sqmove}
 \sum_{t=0}^\infty\|z_{t+1}-z_t\|_2^2<\infty.
\end{equation}
Then the limiting equilibrium $z^*$ is strictly complementary. In particular,
\[
 x_i^*=0\implies(Ay^*)_i>v,\qquad y_j^*=0\implies(A^\top x^*)_j<v.
\]
Consequently, there exist $C<\infty$ and $\rho\in(0,1)$ such that $m_t\le C\rho^t$.
\end{mainprop}
Condition \eqref{sqmove} follows from Lemma~\ref{commondecrease} whenever $\sqrt{\eta_X\eta_Y}<r_c$. We will establish it separately for the remaining learning-rate endpoints at which we claim linear convergence.

\subsection{A Necessary Condition for an Action to Disappear}
Define the linear operator
\[
 M=\begin{pmatrix}0&A\\-A^\top&0\end{pmatrix},\qquad
 Mz_t=\begin{pmatrix}Ay_t\\-A^\top x_t\end{pmatrix}.
\]
Thus $-Mz_t$ is the vector of utilities of the two players' actions. The zero-sum structure implies that $M$ is skew-symmetric. In particular,
\begin{equation}\label{skew}
 \langle Mu,w\rangle=-\langle Mw,u\rangle
\end{equation}
for every pair of vectors $u,w$.

Let $S$ denote the combined support of $x^*$ and $y^*$, with the two players' coordinates indexed separately. For each unused action $j\notin S$, choose a fixed supported action $k(j)$ of the same player and define $g_j=\mathbf e_j-\mathbf e_{k(j)}$. Thus, $\langle Mz_t,g_j\rangle$ is the signed utility shortfall of action $j$: the utility of the supported comparison action minus that of $j$.

Define the corrected logarithmic vector
\begin{equation}\label{correctedlog}
 L_t=\begin{pmatrix}
 \eta_X^{-1}\log x_t+aAy_{t-1}\\
 \eta_Y^{-1}\log y_t-(b+\chi)A^\top x_{t-1+\chi}
 \end{pmatrix}.
\end{equation}
The additional terms in \eqref{correctedlog} eliminate the predictions from the logarithmic updates. Substituting \eqref{logx} and \eqref{logy} gives
\begin{equation}\label{logdiff}
 L_t-L_{t+1}=Mz_t
\end{equation}
up to additive constants within each player's coordinates. For the column player, this uses $\widetilde x+bw-(b+\chi)w=x_t$. The constants disappear when taking inner products with any vector whose coordinates sum to zero separately for each player.

\begin{mainlemma}[Cumulative utility shortfall of a disappearing action]\label{diverge}
For every $j\notin S$,
\begin{equation}\label{costdiv}
 \sum_{t=1}^T\langle Mz_t,g_j\rangle\longrightarrow+\infty.
\end{equation}
\end{mainlemma}
\begin{proof}
Taking the inner product of \eqref{logdiff} with $g_j$ and summing gives
\[
 \sum_{t=1}^T\langle Mz_t,g_j\rangle=\langle L_1-L_{T+1},g_j\rangle.
\]
Since action $j$ disappears, $\log z_{T+1,j}\to-\infty$. By Lemma~\ref{support}, the probability assigned to its supported comparison action remains bounded away from zero. Its logarithm therefore remains bounded. The additional payoff terms in \eqref{correctedlog} are also bounded. Consequently, $\langle L_{T+1},g_j\rangle\to-\infty$.
\end{proof}
Let $J=\{j\notin S:\langle Mz^*,g_j\rangle=0\}$ be the unused best responses at the limit. If $j\in J$, the utility difference $\langle Mz_t,g_j\rangle$ tends to zero, but Lemma~\ref{diverge} requires its cumulative sum to diverge. We show that these properties are incompatible under \eqref{sqmove}.

\subsection{Separating Changes in Supported Strategies}
Strategy movements may preserve supported utility differences while changing unused actions' utilities. First move each unused action's probability to its supported comparison action. Define
\begin{equation}\label{transfer}
 z_t^S=z_t-\sum_{j\notin S}z_{t,j}g_j.
\end{equation}
The resulting profile is supported entirely on $S$, and $\|z_t^S-z_t\|_1\le2m_t$. Since $\sum_t m_t<\infty$, this modification changes cumulative utility differences by at most a finite amount.

Let $q_t=z_t^S-z^*$ denote the displacement of the modified profile from the limiting equilibrium. Every $q_t$ belongs to the subspace
\[
 \mathcal T=\{h:h_j=0\text{ for }j\notin S,\ \mathbf1^\top h_X=\mathbf1^\top h_Y=0\}.
\]
Let $\Pi$ denote the orthogonal projection onto $\mathcal T$, and define
\begin{equation}\label{null}
 \mathcal N=\{h\in\mathcal T:\Pi Mh=0\}.
\end{equation}
A displacement in $\mathcal T$ belongs to $\mathcal N$ precisely when it preserves all utility differences between supported actions of each player. We decompose $q_t$ orthogonally as
\begin{equation}\label{decompose}
 q_t=n_t+e_t,\qquad n_t\in\mathcal N,\quad e_t\in\mathcal T\cap\mathcal N^\perp.
\end{equation}
The component $n_t$ preserves these utility differences, while $e_t$ captures changes in them. Below, $C$ denotes a finite positive constant that may change between inequalities.

\begin{mainlemma}[Supported utility differences]\label{component}
Under the assumptions of Proposition~\ref{strict},
\begin{equation}\label{eestimate}
 \|e_t\|_2\le C\left(\|z_{t+1}-z_t\|_2+\|z_t-z_{t-1}\|_2+m_t\right).
\end{equation}
Moreover,
\begin{equation}\label{esquare}
 \sum_{t=1}^\infty\|e_t\|_2^2<\infty
\end{equation}
and
\begin{equation}\label{epartial}
 \sup_{T\ge1}\left\|\sum_{t=1}^T e_t\right\|_2<\infty.
\end{equation}
\end{mainlemma}
\begin{proof}
By definition of $\mathcal N$, the linear operator $\Pi M$ is injective on $\mathcal T\cap\mathcal N^\perp$. Since this space is finite-dimensional, $\|h\|_2\le C\|\Pi Mh\|_2$ for every $h$ in this space.

By Lemma~\ref{equalize}, $\Pi Mz^*=0$. Moreover, $\Pi Mn_t=0$. Combining \eqref{logdiff}, \eqref{transfer}, and \eqref{decompose} gives
\begin{equation}\label{projected}
 \Pi Me_t=\Pi(L_t-L_{t+1})-\sum_{j\notin S}z_{t,j}\Pi Mg_j.
\end{equation}
On the supported coordinates, all probabilities remain bounded away from zero. The logarithm is therefore Lipschitz on the range of probabilities visited by the trajectory. The change in each prediction correction in \eqref{correctedlog} is also at most a constant multiple of the current and preceding strategy movements. Hence
\[
 \|\Pi(L_t-L_{t+1})\|_2\le C\big(\|z_{t+1}-z_t\|_2+\|z_t-z_{t-1}\|_2\big).
\]
The remaining term in \eqref{projected} has norm at most $Cm_t$. Applying the inverse estimate proves \eqref{eestimate}. Equation \eqref{esquare} follows from \eqref{sqmove}, \eqref{eestimate}, and summability of $m_t$.

To establish \eqref{epartial}, sum \eqref{projected} before applying the inverse estimate. This gives
\[
 \Pi M\sum_{t=1}^T e_t=\Pi(L_1-L_{T+1})-\sum_{t=1}^T\sum_{j\notin S}z_{t,j}\Pi Mg_j.
\]
The first term remains bounded because the supported logarithms and prediction corrections remain bounded. The second remains bounded because $\sum_t m_t<\infty$. Since $\sum_{t=1}^T e_t\in\mathcal T\cap\mathcal N^\perp$, the inverse estimate proves \eqref{epartial}.
\end{proof}
For an unused action that remains a best response, the divergence required by Lemma~\ref{diverge} must therefore arise from cumulative changes that preserve utility differences between supported actions.

\subsection{How Unused Actions Affect the Supported Strategies}
For each unused action $j$, define $a_j(h)=\langle Mh,g_j\rangle$. This linear functional measures how a displacement $h$ changes the utility of the supported comparison action minus that of $j$.

For every $h\in\mathcal N$,
\[
 \langle Mz_t^S,h\rangle=\langle Mz^*,h\rangle+\langle Mq_t,h\rangle
 =-\langle Mh,q_t\rangle=0.
\]
The second equality follows from equalization on the support and skew-symmetry. The final equality follows from $q_t\in\mathcal T$ and $\Pi Mh=0$. Substituting \eqref{transfer} therefore yields
\begin{equation}\label{sign}
 \langle Mz_t,h\rangle=\sum_{j\notin S}z_{t,j}\langle Mg_j,h\rangle
 =-\sum_{j\notin S}z_{t,j}a_j(h).
\end{equation}
The negative sign in \eqref{sign} will be essential.

For each unused action, define its remaining cumulative probability
\begin{equation}\label{tails}
 B_{j,t}=\sum_{k=t}^\infty z_{k,j}.
\end{equation}
These quantities are finite by Lemma~\ref{support} and converge to zero. Combining \eqref{logdiff} and \eqref{sign} and summing from $t$ to infinity gives
\begin{equation}\label{logtail}
 \langle L_t,h\rangle-\lim_{k\to\infty}\langle L_k,h\rangle
 =-\sum_{j\notin S}B_{j,t}a_j(h).
\end{equation}
The limit exists because $h$ is supported on $S$.

\subsection{From Logarithms to Probabilities}
We use the same argument twice. In this section we remove the mass outside $S$ as in \eqref{transfer}. At the alternating threshold we will also rescale groups of identical supported actions. In either case the logarithms tested against $\mathcal N$ change very little.

Write $\ell_S(p)$ for the vector of supported log probabilities divided by the respective learning rates. Let $W$ be diagonal on $S$ with $W_{jj}=1/(\eta_i z_j^*)$ for an action of player $i$. Write $B_t=\sum_{j\in J}B_{j,t}$.
\begin{mainlemma}[Effect of unused actions]\label{taillemma}
Suppose $p_t$ is supported on $S$, positive there, and converges to $z^*$. Suppose also that
\[
 |\langle\ell_S(p_t)-\ell_S(z_t),h\rangle|\le C m_t\|h\|_2\qquad(h\in\mathcal N).
\]
For some $\rho\in(0,1)$ and all $h\in\mathcal N$,
\begin{equation}\label{exacttail}
 \left|\langle\ell_S(p_t)-\ell_S(z^*),h\rangle+\sum_{j\in J}B_{j,t}a_j(h)\right|
 \le C(m_t+m_{t-1}+\rho^t)\|h\|_2.
\end{equation}
Consequently,
\begin{equation}\label{tailineq}
 \left|\langle W(p_t-z^*),h\rangle+\sum_{j\in J}B_{j,t}a_j(h)\right|
 \le C\big(\|p_t-z^*\|_2^2+m_t+m_{t-1}+\rho^t\big)\|h\|_2.
\end{equation}
\end{mainlemma}
\begin{proof}
Since $M$ has zero diagonal blocks, $(h_X,0)$ and $(0,h_Y)$ both belong to $\mathcal N$. Applying \eqref{sign} to them separately at the observation times in \eqref{correctedlog} shows that the prediction terms contribute at most $C(m_t+m_{t-1})\|h\|_2$ and vanish in the limit. By Lemma~\ref{roots}, unused actions outside $J$ have exponentially decreasing probabilities and hence exponentially decreasing tails. Equation~\eqref{logtail} now gives \eqref{exacttail}. Taylor's theorem on the supported coordinates, which stay bounded away from zero, gives \eqref{tailineq}.
\end{proof}

\begin{mainlemma}[Supported displacement]\label{displacement}
Under the assumptions of Lemma~\ref{taillemma}, for any $n\in\mathcal N$,
\begin{equation}\label{displacementineq}
 \|p_t-z^*\|_2\le C\big(\|p_t-z^*-n\|_2+B_t+m_t+m_{t-1}+\rho^t\big).
\end{equation}
\end{mainlemma}
\begin{proof}
Take $n$ to be the orthogonal projection of $p_t-z^*$ onto $\mathcal N$, since this minimizes the right side. The derivative of $\log x$ is at least one on $(0,1]$. Thus
\[
 c\|p_t-z^*\|_2^2\le
 \langle\ell_S(p_t)-\ell_S(z^*),n\rangle+
 \langle\ell_S(p_t)-\ell_S(z^*),p_t-z^*-n\rangle .
\]
By \eqref{exacttail}, the first term is at most $C(B_t+m_t+m_{t-1}+\rho^t)\|n\|_2$. Lipschitz continuity of the supported logarithms gives an upper estimate of $C\|p_t-z^*\|_2\|p_t-z^*-n\|_2$ for the second. Since $\|n\|_2\le\|p_t-z^*\|_2$, division proves the claim whenever $p_t\ne z^*$. Otherwise it is immediate.
\end{proof}
For $p_t=z_t^S$, the hypothesis on logarithms follows from $\|z_t^S-z_t\|_1\le2m_t$ and Lipschitz continuity on $S$. Taking $n=n_t$ gives \eqref{displacementineq} with first term $\|e_t\|_2$. Neither lemma requires square summability of the movements.

\subsection{Ruling Out Unused Best Responses}
\begin{proof}[Proof of Proposition~\ref{strict}]
Suppose, toward a contradiction, that $J\ne\varnothing$. Define
\[
 N_T=\sum_{t=1}^T n_t.
\]

\emph{Divergence required by the multiplicative update.}
For each $j\in J$, we have $z_t=z^*+n_t+e_t+\sum_{k\notin S}z_{t,k}g_k$ and $\langle Mz^*,g_j\rangle=0$. Consequently,
\[
 \sum_{t=1}^T\langle Mz_t,g_j\rangle
 =a_j(N_T)+a_j\left(\sum_{t=1}^Te_t\right)+O(1),
\]
where the final term is bounded by summability of $m_t$. By Lemma~\ref{component}, the partial sums of $e_t$ remain bounded. Lemma~\ref{diverge} therefore implies
\begin{equation}\label{ajdiv}
 a_j(N_T)\longrightarrow+\infty\qquad\text{for every }j\in J.
\end{equation}
In particular, $\|N_T\|_2\to\infty$.

\emph{A restriction imposed by the zero-sum structure.}
Summing \eqref{tailineq} with $p_t=z_t^S$, using boundedness of the partial sums of $e_t$ and summability of $m_t$, gives
\begin{equation}\label{sumtail}
 \left|\langle WN_T,h\rangle+\sum_{t=1}^T\sum_{j\in J}B_{j,t}a_j(h)\right|
 \le C\left(1+\sum_{t=1}^T\|q_t\|_2^2\right)\|h\|_2
\end{equation}
for every $h\in\mathcal N$. By Lemmas~\ref{component} and~\ref{displacement}, together with summability of $m_t$,
\begin{equation}\label{qsum}
 \sum_{t=1}^T\|q_t\|_2^2\le C\left(1+\sum_{t=1}^T B_t^2\right).
\end{equation}
Combining \eqref{sumtail} and \eqref{qsum} gives, for every $h\in\mathcal N$,
\begin{equation}\label{keytie}
 \left|\langle WN_T,h\rangle+\sum_{t=1}^T\sum_{j\in J}B_{j,t}a_j(h)\right|
 \le C\left(1+\sum_{t=1}^T B_t^2\right)\|h\|_2.
\end{equation}
The constant $C$ is independent of $h$ and $T$.

\emph{The contradiction.}
By \eqref{ajdiv} and finiteness of $J$, all $a_j(N_T)$ with $j\in J$ are positive once $T$ is sufficiently large. Set $h=N_T$ in \eqref{keytie}. Since $B_{j,t}\ge0$ and $W$ is positive definite on $S$, for some $c>0$ we have
\[
 c\|N_T\|_2^2\le\langle WN_T,N_T\rangle
 \le C\left(1+\sum_{t=1}^T B_t^2\right)\|N_T\|_2.
\]
Dividing when $\|N_T\|_2>0$ and enlarging the constant to include the finitely many initial indices gives
\begin{equation}\label{appN}
 \|N_T\|_2\le C_1\left(1+\sum_{t=1}^T B_t^2\right).
\end{equation}

Now set $h=\bar z-z^*$. Both equilibria are supported on $S$ and equalize the supported actions, so $h\in\mathcal N$. For every $j\in J$ we have $a_j(h)=\langle M\bar z,g_j\rangle-\langle Mz^*,g_j\rangle>0$ by strict complementarity of $\bar z$ and the definition of $J$. Thus $\kappa'=\min_{j\in J}a_j(h)>0$. By \eqref{keytie}, Cauchy--Schwarz and \eqref{appN},
\[
 \kappa'\sum_{t=1}^T B_t\le\sum_{t=1}^T\sum_{j\in J}B_{j,t}a_j(h)
 \le \|Wh\|_2\|N_T\|_2+C\|h\|_2\left(1+\sum_{t=1}^T B_t^2\right)
 \le C_2\left(1+\sum_{t=1}^T B_t^2\right).
\]
Choose $t_0$ so that $C_2 B_t\le\kappa'/2$ for $t\ge t_0$, which is possible since $B_t\to0$. Then
\[
 \kappa'\sum_{t=1}^T B_t\le C_2\left(1+\sum_{t=1}^{t_0-1}B_t^2\right)+\frac{\kappa'}2 \sum_{t=1}^T B_t.
\]
Hence $\sum_{t=1}^T B_t$ stays bounded. In particular $\sum_t B_t^2<\infty$, so \eqref{appN} contradicts $\|N_T\|_2\to\infty$. Therefore $J=\varnothing$.

Every unused action is strictly suboptimal at the limiting equilibrium. Lemma~\ref{roots} now implies that every unused action's probability decreases exponentially. Since the game has finitely many actions, there exist $C<\infty$ and $\rho\in(0,1)$ such that $m_t\le C\rho^t$.
\end{proof}

\subsection{Convergence to the Relative Interior}
\begin{maincor}[Relative-interior convergence]\label{relative}
Under the assumptions of Proposition~\ref{strict}, $z^*\in\operatorname{ri}(\mathcal Z)$.
\end{maincor}
\begin{proof}
Every equilibrium is supported on $S$ and equalizes all supported actions at the game value. Consequently, $\mathcal Z\subseteq z^*+\mathcal N$.

Conversely, consider a sufficiently small displacement $h\in\mathcal N$. Since $z^*$ assigns positive probability to every supported action, $z^*+h$ remains a valid strategy profile. By the definition of $\mathcal N$, the supported actions continue to have equal payoffs for each player. Furthermore, Proposition~\ref{strict} establishes strict inequalities for all unused actions. By continuity and finiteness of the action sets, these inequalities persist under sufficiently small displacements. Thus every sufficiently close profile in $z^*+\mathcal N$ is a Nash equilibrium, proving $z^*\in\operatorname{ri}(\mathcal Z)$.
\end{proof}
We have established that the limiting equilibrium is strictly complementary and that all actions outside its support disappear exponentially. It remains to establish linear convergence of the strategies within the support.

\section{Linear Last-Iterate Convergence}\label{rate}
Proposition~\ref{strict} shows that, whenever the squared strategy movements are summable under our decrease conditions, every action outside the limiting support disappears exponentially. It remains to establish linear convergence of the strategies within the support.

We first establish linear convergence whenever the potential decreases by a positive multiple of the squared strategy movements. We then analyze the linearization of the update at certain learning-rate endpoints where this quadratic decrease vanishes. As in Appendices~\ref{common} and~\ref{alt}, write $a=\lambda_X$, $b=\lambda_Y$, $s=a+b$, and $r=\sqrt{\eta_X\eta_Y}$. Throughout this section, write
\[
 \Delta_t=z_{t+1}-z_t,\qquad d_t=\|\Delta_t\|_2^2.
\]

\subsection{Relating Distance to Strategy Movements}
When the equilibrium is nonunique, a strategy profile may be far from a particular equilibrium while exhibiting little movement. Indeed, every other equilibrium is itself a fixed point when initialized with a repeated history. The analysis in Appendix~\ref{tie} relates changes that preserve supported payoff differences to the remaining probability assigned to unused actions.

\begin{mainlemma}[Distance to the limiting equilibrium]\label{distance}
Under the assumptions of Proposition~\ref{strict}, there exist $C<\infty$ and $\rho\in(0,1)$ such that, for all sufficiently large $t$,
\begin{equation}\label{distanceeq}
 \|z_t-z^*\|_2^2\le C\left(d_t+d_{t-1}+\rho^t\right).
\end{equation}
\end{mainlemma}
\begin{proof}
By Proposition~\ref{strict}, the limiting equilibrium is strictly complementary. Hence the set $J$ of unused best responses is empty, so $B_t=\sum_{j\in J}B_{j,t}=0$. Moreover, $m_t\le C\rho^t$ for some $\rho\in(0,1)$. Enlarging $\rho$ if necessary, Lemma~\ref{displacement} gives
\[
 \|q_t\|_2\le C\left(\|e_t\|_2+\rho^t\right).
\]
By Lemma~\ref{component}, $\|e_t\|_2\le C(\|\Delta_t\|_2+\|\Delta_{t-1}\|_2+m_t)$. Recall that $q_t=z_t^S-z^*$, where $z_t^S$ is obtained by transferring the probability assigned to unused actions to supported actions. Since $\|z_t^S-z_t\|_2\le2m_t$, the triangle inequality gives
\[
 \|z_t-z^*\|_2\le C\left(\|\Delta_t\|_2+\|\Delta_{t-1}\|_2+\rho^t\right).
\]
Squaring both sides proves \eqref{distanceeq}.
\end{proof}
Lemma~\ref{distance} relates the current iterate directly to the particular equilibrium selected by the dynamics, even when the equilibrium set contains infinitely many points.

\subsection{Relating the Potential to Strategy Movements}
\begin{mainlemma}[Potential estimate]\label{potestimate}
Under the assumptions of Proposition~\ref{strict}, there exist $C<\infty$ and $\rho\in(0,1)$ such that, for all sufficiently large $t$,
\begin{equation}\label{potupper}
 \Phi_t(z^*)\le C\left(d_t+d_{t-1}+\rho^t\right).
\end{equation}
\end{mainlemma}
\begin{proof}
We separately estimate the KL divergence and the additional terms in the potential. For probability distributions $p,q$ with $q$ strictly positive, the inequality $\log x\le x-1$ gives
\[
 \KL(p\Vert q)\le\sum_jp_j\left(\frac{p_j}{q_j}-1\right)
 =\sum_j\frac{(p_j-q_j)^2}{q_j}.
\]
Applying this inequality to the limiting and current row strategies gives
\[
 \KL(x^*\Vert x_t)\le\sum_{i\notin S_X}x_{t,i}
 +\sum_{i\in S_X}\frac{(x_i^*-x_{t,i})^2}{x_{t,i}}.
\]
By Lemma~\ref{support}, the probabilities assigned to supported actions remain bounded away from zero. Applying the same argument to player $Y$ therefore gives
\begin{equation}\label{klupper}
 D(z^*\Vert z_t)\le C\left(m_t+\|z_t-z^*\|_2^2\right).
\end{equation}
For the row player's prediction term,
\[
 (x_t-x^*)^\top Ay_{t-1}=(x_t-x^*)^\top Ay^*
 +(x_t-x^*)^\top A(y_{t-1}-y^*).
\]
Since all supported actions yield the game value against $y^*$, $|(x_t-x^*)^\top Ay^*|\le Cm_t$. For the second term, $\|y_{t-1}-y^*\|_2\le\|y_t-y^*\|_2+\|\Delta_{t-1}\|_2$. Consequently,
\[
 |(x_t-x^*)^\top A(y_{t-1}-y^*)|\le C\left(\|z_t-z^*\|_2^2+d_{t-1}\right).
\]
The column player's prediction correction admits the same estimate. Similarly,
\[
\begin{aligned}
 x_t^\top Ay_t-(x^*)^\top Ay^*={}&(x_t-x^*)^\top Ay^*+(x^*)^\top A(y_t-y^*)\\
 &+(x_t-x^*)^\top A(y_t-y^*).
\end{aligned}
\]
The first two terms are at most $Cm_t$ in absolute value, and the final term is at most $C\|z_t-z^*\|_2^2$. The squared movement corrections in \eqref{augmented} are at most $Cd_{t-1}$. Combining these estimates with \eqref{klupper} gives
\[
 \Phi_t(z^*)\le C\left(m_t+\|z_t-z^*\|_2^2+d_{t-1}\right).
\]
The claim follows from Lemma~\ref{distance} and exponential decay of $m_t$.
\end{proof}

\subsection{Linear Convergence Below the Critical Learning Rate}
\begin{mainprop}[Linear convergence under strict decrease]\label{strictdec}
Suppose the coefficients in Lemma~\ref{commondecrease} satisfy $c_X,c_Y>0$ and $r<r_c$. Then, from every strictly positive initialization, the last iterate converges linearly to a single strictly complementary Nash equilibrium $z^*\in\operatorname{ri}(\mathcal Z)$. Specifically, there exist $C<\infty$ and $q\in(0,1)$ such that, for every $t\ge0$,
\begin{equation}\label{geometric}
 \|z_t-z^*\|_1+\Gap(z_t)+\KL(x^*\Vert x_t)+\KL(y^*\Vert y_t)\le Cq^t.
\end{equation}
\end{mainprop}
\begin{proof}
Proposition~\ref{pointprop} establishes convergence to a single equilibrium $z^*$. Since $r<r_c$, Lemma~\ref{commondecrease} gives $\sum_t d_t<\infty$. Proposition~\ref{strict} and Corollary~\ref{relative} therefore establish that $z^*$ is strictly complementary and belongs to the relative interior of the Nash set.

Since $z^*$ is a Nash equilibrium, Lemma~\ref{commondecrease} implies that there exists $\gamma>0$ such that
\begin{equation}\label{strictineq}
 \Phi_t(z^*)-\Phi_{t+1}(z^*)\ge\gamma d_t.
\end{equation}
Moreover, the proof of Lemma~\ref{single} establishes that $\Phi_t(z^*)\to0$. Hence $\Phi_t(z^*)\ge0$ for every $t$. Summing \eqref{strictineq} over two consecutive iterations gives
\begin{equation}\label{twostep}
 \Phi_{t-1}(z^*)-\Phi_{t+1}(z^*)\ge\gamma(d_{t-1}+d_t).
\end{equation}
On the other hand, Lemma~\ref{potestimate} gives $\Phi_t(z^*)\le C(d_t+d_{t-1}+\rho^t)$. Combining the two inequalities and using $\Phi_{t+1}(z^*)\le \Phi_t(z^*)$, we obtain
\[
 \Phi_{t-1}(z^*)-\Phi_{t+1}(z^*)\ge\frac{\gamma}{C}\Phi_t(z^*)-\gamma\rho^t
 \ge\frac{\gamma}{C}\Phi_{t+1}(z^*)-\gamma\rho^t.
\]
Rearranging yields
\begin{equation}\label{contraction}
 \boxed{\Phi_{t+1}(z^*)\le\theta \Phi_{t-1}(z^*)+C'\rho^t}
\end{equation}
for some $\theta\in(0,1)$ and $C'<\infty$. Choose $\alpha\in(\max\{\sqrt\theta,\rho\},1)$. Dividing \eqref{contraction} by $\alpha^{t+1}$ gives
\[
 \frac{\Phi_{t+1}(z^*)}{\alpha^{t+1}}\le\frac{\theta}{\alpha^2}\frac{\Phi_{t-1}(z^*)}{\alpha^{t-1}}
 +\frac{C'}{\alpha}\left(\frac{\rho}{\alpha}\right)^t.
\]
Since $\theta/\alpha^2<1$, applying this inequality separately to the even and odd iterations establishes $\Phi_t(z^*)=O(\alpha^t)$. By \eqref{strictineq}, $d_t\le \Phi_t(z^*)/\gamma=O(\alpha^t)$. Applying Lemma~\ref{distance} now gives $\|z_t-z^*\|_2^2=O(\alpha^t)$, and therefore $\|z_t-z^*\|_1=O(\alpha^{t/2})$.

Equation \eqref{klupper} establishes exponential decay of the KL divergence. Finally, since all payoffs belong to $[-1,1]$,
\[
 \Gap(z_t)=\max_j(A^\top x_t)_j-\min_i(Ay_t)_i
 \le\|x_t-x^*\|_1+\|y_t-y^*\|_1.
\]
Taking $q=\sqrt\alpha$ and increasing the constant to account for the finite initial portion of the trajectory proves \eqref{geometric}.
\end{proof}
Proposition~\ref{strictdec} establishes linear convergence for standard simultaneous OMWU whenever $r<1/2$, as well as the positive prediction-strength guarantees in Theorem~\ref{threshold} and the strict learning-rate guarantees in Theorem~\ref{cut}. It remains to examine the learning-rate endpoints.

\subsection{The Linearized Dynamics on the Limiting Support}
At $r=r_c$, the quadratic decrease in Lemma~\ref{commondecrease} vanishes. We examine the dynamics restricted to the limiting support. Let $A_S$ denote the submatrix of $A$ corresponding to $S_X$ and $S_Y$, and define
\[
 C_X=\operatorname{diag}(x^*)-x^*(x^*)^\top,\qquad
 C_Y=\operatorname{diag}(y^*)-y^*(y^*)^\top,
\]
where the strategies are restricted to their supported coordinates. These matrices arise when differentiating the normalization in the multiplicative update. The singular values of $\mathcal A=C_X^{1/2}A_SC_Y^{1/2}$ determine the local behavior of the dynamics.

\begin{mainlemma}[Linearization on the supported actions]\label{linear}
For every positive singular value $\sigma$ of $\mathcal A$, let $\tau=r\sigma$. The corresponding eigenvalues of the linearized history update are the roots of
\begin{equation}\label{poly}
 P_\chi(\zeta)=\zeta^{2-\chi}(\zeta-1)^2+
 \tau^2\big((1+a)\zeta-a\big)\big((1+b)\zeta-b\big).
\end{equation}
Under alternation, the redundant previous row strategy contributes an additional zero eigenvalue for each such pair. All remaining eigenvalues belong to $\{0,1\}$. The eigenspace associated with eigenvalue one consists precisely of histories $(h,h)$ with $h\in\mathcal N$, and this eigenvalue, when present, is semisimple. Furthermore, $\sigma\le1$.
\end{mainlemma}
\begin{proof}
At the limiting equilibrium, all supported actions yield the same payoff for each player. Differentiating the updates on the supported simplices gives
\[
\begin{aligned}
 \delta x'&=\delta x-\eta_XC_XA_S\big((1+a)\delta y-a\delta y_-\big),\\
 \delta y'&=\delta y+\eta_YC_YA_S^\top\big((1+b)\delta\widetilde x-b\delta\widetilde x_-\big).
\end{aligned}
\]
On the zero-sum tangent spaces of the supported simplices, $C_X$ and $C_Y$ are positive definite. Transforming displacements by $(\eta_XC_X)^{-1/2}$ and $(\eta_YC_Y)^{-1/2}$, respectively, and expressing the resulting vectors in the left and right singular-vector bases of $\mathcal A$ separates the dynamics into scalar pairs. For each positive singular value $\sigma$, the corresponding pair satisfies
\begin{align}
 X'&=X-\tau\big((1+a)Y-aY_-\big),\label{modeX}\\
 Y'&=Y+\tau\big((1+b)\widetilde X-b\widetilde X_-\big).\label{modeY}
\end{align}
For simultaneous updates, substituting a solution proportional to $\zeta^t$ with $\zeta\ne0$ gives
\[
 (\zeta-1)X=-\tau\left(1+a-\frac a\zeta\right)Y,\qquad
 (\zeta-1)Y=\tau\left(1+b-\frac b\zeta\right)X.
\]
For alternating updates the second equation becomes $(\zeta-1)Y=\tau((1+b)\zeta-b)X$. Eliminating $X$ and $Y$ gives \eqref{poly}. Equivalently, eliminating the two lagged variables in the characteristic determinant contributes a factor $\zeta^2$ times the determinant of these two equations, giving $\zeta^\chi P_\chi(\zeta)$ by polynomial identity, including at zero.

For zero singular directions, the current displacement remains unchanged, and the preceding displacement is replaced by the current displacement. The corresponding eigenvalues are zero and one. The eigenvalue-one directions are exactly the displacements preserving all supported payoff differences, which constitute $\mathcal N$.

Finally, for either player $i$, the variance identity gives
\[
 \|C_i^{1/2}\|_{2\to1}^2=\max_{\|w\|_\infty\le1}w^\top C_iw\le1.
\]
Since $\|A_S\|_{1\to\infty}\le1$, we obtain
\[
 \|\mathcal A\|_2\le\|C_X^{1/2}\|_{\infty\to2}\|A_S\|_{1\to\infty}
 \|C_Y^{1/2}\|_{2\to1}\le1.
\]
\end{proof}
The eigenvalues equal to one reflect the possibility of multiple equilibria. We need to establish contraction only in the remaining directions.

\subsection{From Local Stability to Linear Convergence}
Let $q_S$ denote the largest modulus among the roots of \eqref{poly} over all positive singular values of $\mathcal A$. For each unused action $j$, let $\lambda_j^*=\langle Mz^*,g_j\rangle$ denote its limiting utility shortfall relative to its supported comparison action, and define
\[
 q_O=\max_{j\notin S}\exp(-\eta_{i(j)}\lambda_j^*),
\]
where $i(j)$ denotes the player to whom action $j$ belongs. Take empty maxima to be zero. By Lemma~\ref{roots}, $q_O$ describes the slowest asymptotic decay among unused actions.

\begin{mainprop}[Linear convergence from stability on the support]\label{stable}
Suppose the conclusions of Proposition~\ref{pointprop} hold, together with $\sum_t m_t<\infty$. If $q_S<1$, then $z^*$ is strictly complementary and
\begin{equation}\label{factor}
 q_O\le\limsup_{t\to\infty}\|z_t-z^*\|_2^{1/t}\le\max\{q_S,q_O\}<1.
\end{equation}
The Nash gap and the KL divergences also converge linearly to zero.
\end{mainprop}
\begin{proof}
Recall the modified profiles $z_t^S$ from Appendix~\ref{tie}. Define the history $H_t=(z_t^S,z_{t-1}^S)$ and let $F$ denote the OMWU history update restricted to the supported game. Since exponential normalization is smooth near the limiting profile and $\|z_t^S-z_t\|_1\le2m_t$,
\begin{equation}\label{approxhistory}
 H_{t+1}=F(H_t)+O(m_{t-1}+m_t+m_{t+1}).
\end{equation}
Let $H^*=(z^*,z^*)$. By Lemma~\ref{linear}, the derivative of $F$ at $H^*$ decomposes the history space into its eigenvalue-one subspace and an invariant complementary subspace whose eigenvalues have modulus at most $q_S$. Write $H_t-H^*=u_t+h_t$ in these two subspaces, respectively.

Fix $\alpha\in(q_S,1)$. There exists a norm on the complementary subspace in which the restricted derivative has operator norm strictly smaller than $\alpha$, as seen by rescaling the vectors in each Jordan chain. Every sufficiently small displacement $u_t$ in the eigenvalue-one subspace gives a fixed history of the supported game. Both profiles coincide and continue to equalize the supported actions. Therefore $F(H^*+u_t)=H^*+u_t$.

Comparing $F(H_t)$ with this fixed history and projecting onto the invariant complement, continuity of the derivative gives, for all sufficiently large $t$,
\begin{equation}\label{stablepart}
 \|h_{t+1}\|\le\alpha\|h_t\|+C(m_{t-1}+m_t+m_{t+1}).
\end{equation}
The same comparison, using the equality of the two profiles in the fixed history, gives
\begin{equation}\label{stablechange}
 \|\Delta_t\|_2\le C\|h_t\|+C(m_{t-1}+m_t+m_{t+1}).
\end{equation}
Since $\sum_t m_t<\infty$, summing \eqref{stablepart} yields $\sum_t\|h_t\|<\infty$. Equation \eqref{stablechange} implies $\sum_t\|\Delta_t\|_2<\infty$. In particular, the squared movements are summable. The proof of Proposition~\ref{strict}, which uses only convergence with the stated support, summability of $m_t$, the update identities, and \eqref{sqmove}, now establishes strict complementarity of $z^*$. Hence $q_O<1$.

Choose any $q\in(\max\{q_S,q_O\},1)$ and take $\alpha\in(q_S,q)$. By Lemma~\ref{roots}, $m_t=O(q^t)$. Substituting into \eqref{stablepart} gives $\|h_{t+1}\|\le\alpha\|h_t\|+Cq^t$. Since $\alpha<q$, summing the geometric series yields $\|h_t\|=O(q^t)$. Equation \eqref{stablechange} gives $\|\Delta_t\|_2=O(q^t)$. Finally, since the trajectory converges to $z^*$,
\[
 \|z_t-z^*\|_2\le\sum_{k=t}^\infty\|\Delta_k\|_2=O(q^t).
\]
Taking $q$ arbitrarily close to $\max\{q_S,q_O\}$ proves the upper estimate in \eqref{factor}. For the lower estimate, every unused action satisfies $\|z_t-z^*\|_2\ge z_{t,j}$. Applying Lemma~\ref{roots} and maximizing over unused actions proves the claim. Linear decay of the Nash gap and KL divergences follows as in Proposition~\ref{strictdec}.
\end{proof}
When $q_O\ge q_S$, equation \eqref{factor} determines the exact asymptotic convergence factor.

\subsection{Completing the Proof for Standard OMWU}
\begin{proof}[Proof of Theorem~\ref{standard}]
For alternating updates, \eqref{standardalt} gives $r_c=2/3$ and a positive coefficient $1-3r/2$ on the squared movements whenever $r<2/3$. Proposition~\ref{strictdec} therefore gives the claimed linear convergence.

For simultaneous updates with $r<1/2$, the result follows from Corollary~\ref{standarddec} and Proposition~\ref{strictdec}. Suppose $r=1/2$. Corollary~\ref{standarddec} and Proposition~\ref{pointprop} establish convergence to a single Nash equilibrium, together with summability of $m_t$ by Lemma~\ref{support}.

For standard simultaneous OMWU, $a=b=1$ and $\chi=0$. The characteristic polynomial in Lemma~\ref{linear} factors as
\[
 P_0(\zeta)=\big(\zeta(\zeta-1)+i\tau(2\zeta-1)\big)
 \big(\zeta(\zeta-1)-i\tau(2\zeta-1)\big).
\]
Since $\sigma\le1$, $0<\tau=r\sigma\le1/2$. The roots are
\[
 \zeta=\frac{1\pm\sqrt{1-4\tau^2}}2\pm i\tau,
\]
where the two signs are independent. The largest root modulus is therefore
\[
 \sqrt{\frac{1+\sqrt{1-4\tau^2}}2}<1.
\]
Since the game has finitely many positive singular values, $q_S<1$. Proposition~\ref{stable} establishes linear convergence to a strictly complementary Nash equilibrium. Corollary~\ref{relative} establishes that this equilibrium belongs to the relative interior of the Nash set.
\end{proof}

\subsection{Linear Convergence for Alternating OMWU}
For alternating updates, the characteristic polynomial becomes
\begin{equation}\label{altpoly}
 P_1(\zeta)=\zeta(\zeta-1)^2+\tau^2((1+a)\zeta-a)((1+b)\zeta-b).
\end{equation}
\begin{mainlemma}[Linear stability of alternating OMWU]\label{altstable}
Suppose $a+b>0$ and $\tau>0$. Every root of \eqref{altpoly} has modulus strictly smaller than one if and only if
\[
 0<\tau<\frac{2}{\sqrt{(1+2a)(1+2b)}}.
\]
At equality, $-1$ is a root. Above this threshold, at least one root has modulus strictly greater than one.
\end{mainlemma}
\begin{proof}
For sufficiently small positive $\tau$, the two roots approaching one satisfy
\[
 \zeta=1\pm i\tau-\frac{1+a+b}{2}\tau^2+O(\tau^3).
\]
Indeed, substituting $\zeta=1+\tau w$ into \eqref{altpoly} and dividing by $\tau^2$ gives $w^2+1+\tau(w^3+(2+a+b)w)+O(\tau^2)=0$ near the simple roots $w=\pm i$. Consequently, $|\zeta|^2=1-(a+b)\tau^2+O(\tau^3)<1$ for sufficiently small positive $\tau$. The remaining root approaches zero.

We next determine when a root can reach the unit circle. Write $\zeta=e^{i\theta}$. Dividing \eqref{altpoly} by $\zeta^2$ and taking imaginary parts gives
\[
 \tau^2\sin\theta\big(a+b+2ab(1-\cos\theta)\big)=0.
\]
Since $a+b>0$, we must have $\sin\theta=0$. However, $P_1(1)=\tau^2>0$, while
\[
 P_1(-1)=-4+\tau^2(1+2a)(1+2b).
\]
Thus, the only possible contact with the unit circle is at $-1$ when $\tau=2/\sqrt{(1+2a)(1+2b)}$. Continuity of the roots proves stability below this threshold. Above it, $P_1(-1)>0$, while $P_1(\zeta)\to-\infty$ as $\zeta\to-\infty$. Hence there is a real root strictly smaller than $-1$.
\end{proof}
The threshold obtained from the linearized dynamics coincides exactly with the optimized learning rate in Appendix~\ref{alt} whenever $2s\min\{a,b\}\ge1$.

\paragraph{Applying the stability criterion.}
Suppose $2s\min\{a,b\}\ge1$. Lemma~\ref{optalt} then gives $r_c=r_*$. For $r<r_*$, Proposition~\ref{strictdec} establishes linear convergence to a single strictly complementary equilibrium in the relative interior of the Nash set. For $r=r_*$, Proposition~\ref{pointprop} establishes convergence to a single Nash equilibrium. At equality, a supported singular value $\sigma=1$ produces the eigenvalue $-1$. Consequently, Proposition~\ref{stable} need not apply. Appendix~\ref{lower} proves strict complementarity and the sharp rate at equality.

When $s\ge1$ and $2s\min\{a,b\}<1$, equation \eqref{altgap} gives $R_{\mathrm{alt}}<r_*$. Thus, even at $r=R_{\mathrm{alt}}$, every positive singular value satisfies $r\sigma\le R_{\mathrm{alt}}<r_*$. Lemmas~\ref{linear} and~\ref{altstable} give $q_S<1$, and Proposition~\ref{stable} establishes linear convergence at this endpoint as well.

\subsection{Explicit Sufficient Learning Rates}\label{mainrates}
We collect the game-independent learning-rate conditions for both update orders below.

\begin{mainthm}[Sufficient learning rates]\label{cut}
For every finite two-player zero-sum matrix game with payoffs in $[-1,1]$, every strictly positive initialization, nonnegative prediction strengths, and positive learning rates, the conclusion of Theorem~\ref{standard} holds in each of the following cases, with the constants $C$ and $q$ allowed to depend also on the prediction strengths.

\smallskip
\noindent\textbf{Simultaneous updates ($\lambda_X+\lambda_Y>1$).}
\begin{enumerate}
\item $1<\lambda_X+\lambda_Y<2$ and
\[
 \max\{\eta_X,\eta_Y\}<\frac{6(\lambda_X+\lambda_Y-1)}{3((\lambda_X+\lambda_Y)^2+|\lambda_X-\lambda_Y|)+2(1+2\max\{\lambda_X,\lambda_Y\})}.
\]
\item $\lambda_X+\lambda_Y\ge2$ and
\[
 \sqrt{\eta_X\eta_Y}<\frac{2(\lambda_X+\lambda_Y-1)}{(\lambda_X+\lambda_Y)^2+|\lambda_X-\lambda_Y|}.
\]
\end{enumerate}
\smallskip
\noindent\textbf{Alternating updates ($\lambda_X+\lambda_Y>0$).}
\begin{enumerate}
\item $2(\lambda_X+\lambda_Y)\min\{\lambda_X,\lambda_Y\}\ge1$ and
\[
 \boxed{\sqrt{\eta_X\eta_Y}<\frac{2}{\sqrt{(1+2\lambda_X)(1+2\lambda_Y)}}.}
\]
\item $\lambda_X+\lambda_Y\ge1$ and $2(\lambda_X+\lambda_Y)\min\{\lambda_X,\lambda_Y\}<1$ and
\[
 \sqrt{\eta_X\eta_Y}\le\frac{\sqrt{2(\lambda_X+\lambda_Y)-1}}{\max\{\lambda_X,\lambda_Y\}+(\lambda_X+\lambda_Y)\min\{\lambda_X,\lambda_Y\}}.
\]
\item $0<\lambda_X+\lambda_Y<1$ and
\[
 \max\{\eta_X,\eta_Y\}\le\frac{\lambda_X+\lambda_Y}{1+2\max\{\lambda_X,\lambda_Y\}}.
\]
\end{enumerate}
\end{mainthm}
For standard simultaneous OMWU we recover $\sqrt{\eta_X\eta_Y}<1/2$ (Theorem~\ref{standard} also covers equality). For equal alternating strengths $\lambda_X=\lambda_Y=\lambda\ge1/2$, the first alternating condition simplifies to $\sqrt{\eta_X\eta_Y}<2/(1+2\lambda)$, recovering $\sqrt{\eta_X\eta_Y}<2/3$ for standard OMWU. The second gives $\sqrt{\eta_X\eta_Y}\le1$ when one player uses standard OMWU and the other uses MWU. The third covers arbitrarily small positive prediction by just one player. These conditions are sufficient, not necessarily exact. Restrictions on the geometric mean allow one learning rate to be large if the other is sufficiently small; restrictions on the maximum require both rates to be small. All conditions are independent of the number of actions.

\begin{proof}[Proof of Theorem~\ref{cut}]
For simultaneous updates with $s>1$, choose $k_X=k_Y=s/2$ and $\ell=(a-b)/2$ as in Appendix~\ref{common}. Coefficients at least one avoid the learning-rate-dependent comparison between the two orientations of KL divergence. Both satisfy this condition when $s\ge2$; otherwise the estimate includes a restriction on each learning rate. If $1<s<2$, equation~\eqref{simsufficient} holds whenever
\[
 \max\{\eta_X,\eta_Y\}\left(\frac{1+2\max\{a,b\}}{6}+\frac{s^2+|a-b|}{4}\right)<\frac{s-1}{2},
\]
since $r\le\max\{\eta_X,\eta_Y\}$ and $\sigma_i=\eta_i(1+2\lambda_i)/6$. This is precisely the first simultaneous condition. If $s\ge2$, both $\sigma_i$ vanish by the choice of coefficients, and \eqref{simsufficient} reduces to the second simultaneous condition. In either case, $c_X,c_Y>0$ and $r<r_c$, so Proposition~\ref{strictdec} gives linear convergence.

For alternating updates, the coefficients satisfy $k_X+k_Y=1+s$. When $s\ge1$, choosing $k_X,k_Y\ge1$ again avoids the learning-rate-dependent KL comparison. With $c_i=k_i-1/2$, we have $c_X+c_Y=s$ and $c_X,c_Y\ge1/2$. The quadratic decrease condition is $r<r_c$ with $r_c$ given by \eqref{altrewrite}. Lemma~\ref{optalt} maximizes this quantity by balancing the two terms in its denominator whenever the resulting coefficients are feasible, and otherwise at the constrained maximum where the coefficient corresponding to the larger prediction strength equals $1/2$. If $2s\min\{a,b\}\ge1$, then $s\ge1$ and the first case of Lemma~\ref{optalt} gives $r_c=r_*$. The strict inequality $r<r_*$ gives the claim by Proposition~\ref{strictdec}. If $s\ge1$ and $2s\min\{a,b\}<1$, Lemma~\ref{optalt} gives $r_c=R_{\mathrm{alt}}$. Proposition~\ref{strictdec} gives the claim when $r<R_{\mathrm{alt}}$, and the preceding stability argument gives it when $r=R_{\mathrm{alt}}$. Finally, if $0<s<1$, both coefficients cannot be at least one, so Lemma~\ref{smallalt} instead chooses $k_X=k_Y=(1+s)/2$ and gives positive margins and $r<r_c$ under the third alternating condition; Proposition~\ref{strictdec} applies again.
\end{proof}

\subsection{Completing the Positive Prediction-Strength Guarantees}
\begin{proof}[Proof of sufficiency in Theorem~\ref{threshold}]
For simultaneous updates with $a+b>1$ and alternating updates with $a+b>0$, the corresponding upper learning-rate limit in Theorem~\ref{cut} is strictly positive. Because $r\le\max\{\eta_X,\eta_Y\}$, any positive $h$ strictly below that limit guarantees its learning-rate condition for all $0<\eta_X,\eta_Y\le h$. Theorem~\ref{cut} therefore gives the conclusion of Theorem~\ref{standard} throughout both prediction-strength regions.
\end{proof}
We next show that the prediction thresholds in Theorem~\ref{threshold} are necessary, beginning with a single counterexample to simultaneous OMWU that applies to every pair of positive learning rates whenever $\lambda_X+\lambda_Y\le1$.

\section{A Fixed Counterexample for Simultaneous OMWU}\label{fixed}
Theorem~\ref{threshold} establishes that simultaneous OMWU converges linearly in every finite two-player zero-sum matrix game for sufficiently small learning rates whenever $\lambda_X+\lambda_Y>1$. We now establish that this condition is necessary. In fact, a single fixed game exhibits nonconvergence for every pair of prediction strengths satisfying $\lambda_X+\lambda_Y\le1$ and every pair of positive learning rates.

\begin{mainprop}[A fixed counterexample for simultaneous OMWU]\label{fixedprop}
There exists a $9\times4$ zero-sum matrix game with payoffs in $[-1,1]$ such that, for every $\lambda_X,\lambda_Y\ge0$ with $\lambda_X+\lambda_Y\le1$ and every $\eta_X,\eta_Y>0$, simultaneous OMWU initialized with repeated uniform strategies satisfies
\begin{equation}\label{positivegap}
 \inf_{t\ge0}\Gap(z_t)>0.
\end{equation}
\end{mainprop}
The positive lower bound may depend on the prediction strengths and learning rates. The game and initialization are independent of all four parameters.

\subsection{Constructing the Game}
Our construction begins with a simple modification of matching pennies. Consider the matrix
\[
 B=\begin{pmatrix}-1&1\\-1&1\\1&-1\end{pmatrix}.
\]
We obtain $B$ by duplicating the first row of the usual matching pennies matrix. In ordinary matching pennies, uniform initialization is already a Nash equilibrium, and OMWU remains there indefinitely. In the modified game, uniform initialization assigns total probability $2/3$ to the first two rows and probability $1/3$ to the third row. These two groups of actions must each receive total probability $1/2$ at equilibrium.

We construct the final game using two copies of this modified game with different payoff scales. Player $X$ chooses a pair $(i,k)\in\{1,2,3\}^2$, and player $Y$ chooses a pair $(j,\ell)\in\{1,2\}^2$. Define
\begin{equation}\label{fixedmatrix}
 \boxed{A_{(i,k),(j,\ell)}=\frac{240B_{ij}+B_{k\ell}}{241}.}
\end{equation}
The resulting game has nine row actions, four column actions, and payoffs in $[-1,1]$. The first component accounts for $240/241$ of the payoff, while the second accounts for $1/241$.

The difference in scale allows us to cover two regimes. For sufficiently small effective learning rates, we establish nonconvergence by examining the update near equilibrium. For sufficiently large effective learning rates, at least one player repeatedly plays close to a pure strategy after aggregating the duplicated actions. The two scales ensure that at least one argument applies for every pair of positive learning rates.

\subsection{Decomposing the Dynamics}
\begin{mainlemma}[Product decomposition]\label{product}
Under repeated uniform initialization, simultaneous OMWU on the game in \eqref{fixedmatrix} preserves product strategies
\[
 x_t=x_t^{(1)}\otimes x_t^{(2)},\qquad y_t=y_t^{(1)}\otimes y_t^{(2)}.
\]
The component strategies follow simultaneous OMWU on $B$ with effective learning rates
\[
 (\eta_X^{(1)},\eta_Y^{(1)})=\frac{240}{241}(\eta_X,\eta_Y),\qquad
 (\eta_X^{(2)},\eta_Y^{(2)})=\frac1{241}(\eta_X,\eta_Y).
\]
Moreover,
\begin{equation}\label{productgap}
 \Gap(z_t)=\frac{240}{241}\Gap(z_t^{(1)})+\frac1{241}\Gap(z_t^{(2)}).
\end{equation}
\end{mainlemma}
\begin{proof}
Uniform initialization gives a product distribution for each player. Suppose the strategies at the current and preceding iterations are product distributions. By additivity, the predicted utility of a row action $(i,k)$ satisfies
\[
 \widehat g_t^X(i,k)=\frac{240}{241}\widehat g_t^{X,(1)}(i)+\frac1{241}\widehat g_t^{X,(2)}(k).
\]
Consequently, the unnormalized multiplicative update factors as
\[
 x_t(i,k)\exp\big(\eta_X\widehat g_t^X(i,k)\big)
 =x_t^{(1)}(i)\exp\big(\eta_X^{(1)}\widehat g_t^{X,(1)}(i)\big)
 \cdot x_t^{(2)}(k)\exp\big(\eta_X^{(2)}\widehat g_t^{X,(2)}(k)\big).
\]
The normalization constant also factors into the product of the two component normalization constants. The same argument applies to player $Y$, proving the claim by induction. Finally, each player can choose its best response independently in the two components, giving \eqref{productgap}.
\end{proof}
It suffices to establish that the Nash gap of at least one component remains bounded away from zero.

\subsection{A Two-Dimensional Representation}\label{twod}
Consider a single component with effective learning rates $H,h>0$. Aggregate the first two row actions into the positive action and the third into the negative action. Similarly, associate the first and second column actions with the positive and negative actions, respectively. Let
\[
 X_t=x_{t,1}+x_{t,2}-x_{t,3},\qquad Y_t=y_{t,1}-y_{t,2}.
\]
The expected payoff in this component is $-X_tY_t$, so
\begin{equation}\label{signgap}
 \Gap(z_t)=|X_t|+|Y_t|.
\end{equation}
In particular, equilibrium corresponds to $X_t=Y_t=0$. Introduce the logarithmic probability ratios
\[
 u_t=\frac12\log\frac{x_{t,1}+x_{t,2}}{x_{t,3}},\qquad v_t=\frac12\log\frac{y_{t,1}}{y_{t,2}}.
\]
Then $X_t=\tanh u_t$ and $Y_t=\tanh v_t$. Since the first two row actions receive identical multiplicative factors, their combined probability evolves exactly as the probability of a single action. Writing $a=\lambda_X$ and $b=\lambda_Y$, the updates become
\begin{equation}\label{signupdate}
\begin{aligned}
 u_{t+1}&=u_t+H\big((1+a)Y_t-aY_{t-1}\big),\\
 v_{t+1}&=v_t-h\big((1+b)X_t-bX_{t-1}\big).
\end{aligned}
\end{equation}
Repeated uniform initialization gives
\begin{equation}\label{signstart}
 (X_{-1},Y_{-1})=(X_0,Y_0)=(1/3,0).
\end{equation}
We may assume $H\ge h$. Otherwise, applying $(X_t,Y_t)\mapsto(Y_t,-X_t)$ and interchanging the learning rates and prediction strengths preserves the form of \eqref{signupdate} and the gap. The initial signed means then become $(0,-1/3)$.

Let $r_0=\sqrt{Hh}$. We show that the component gap remains bounded away from zero if $r_0<1/8$ or $r_0\ge30$. The ratio between the two thresholds is exactly $240$. Thus, the two copies in \eqref{fixedmatrix} cover every possible pair of positive learning rates.

\subsection{Small Learning Rates}
Instability of the linearized update alone does not establish nonconvergence from a specified initialization. A trajectory might approach equilibrium along a stable direction, even when other directions are unstable. We identify an invariant restriction on consecutive iterates that excludes every such stable trajectory. Define
\[
 w_t=\left(\frac{u_t}{\sqrt H},\frac{v_t}{\sqrt h}\right).
\]
Throughout this subsection, assume $r_0<1/8$ and $a+b\le1$.
\subsubsection{An invariant restriction on consecutive iterates}
\begin{mainlemma}[Consecutive iterates]\label{halfretain}
For every $t\ge0$,
\begin{equation}\label{retain}
 \|w_{t+1}\|_2\ge\frac12\|w_t\|_2.
\end{equation}
The same conclusion holds for the linearization of \eqref{signupdate} whenever $\|w_{-1}\|_2\le2\|w_0\|_2$.
\end{mainlemma}
\begin{proof}
Since $|\tanh x|\le|x|$ and $a,b\le1$, equation \eqref{signupdate} gives
\[
 \|w_{t+1}-w_t\|_2\le r_0\big(2\|w_t\|_2+\|w_{t-1}\|_2\big).
\]
If $\|w_{t-1}\|_2\le2\|w_t\|_2$, the right-hand side is at most $4r_0\|w_t\|_2\le\|w_t\|_2/2$. The triangle inequality gives \eqref{retain}. Repeated initialization satisfies the required initial inequality, so the result follows by induction. The linearized dynamics satisfy the same estimates because linearization replaces $\tanh x$ by $x$.
\end{proof}
In particular, every trajectory starting from repeated initialization satisfies
\begin{equation}\label{retainall}
 \|w_t\|_2\ge2^{-t}\|w_0\|_2.
\end{equation}
We next establish that every bounded trajectory of the linearized dynamics must decay strictly faster than the rate permitted by \eqref{retainall} for a nonzero start.

\subsubsection{The linearized dynamics}
Linearizing \eqref{signupdate} at the origin gives
\[
\begin{aligned}
 u_{t+1}&=u_t+H\big((1+a)v_t-av_{t-1}\big),\\
 v_{t+1}&=v_t-h\big((1+b)u_t-bu_{t-1}\big).
\end{aligned}
\]
As in Lemma~\ref{linear}, the characteristic polynomial is
\begin{equation}\label{smallpoly}
 P(\zeta)=\zeta^2(\zeta-1)^2+r_0^2\big((1+a)\zeta-a\big)\big((1+b)\zeta-b\big).
\end{equation}

\begin{mainlemma}[Location of the characteristic roots]\label{annulus}
Suppose $a+b\le1$ and $0<r_0<1/8$. Then $P$ has no root satisfying
\begin{equation}\label{closedannulus}
 1/2\le|\zeta|\le1.
\end{equation}
\end{mainlemma}
\begin{proof}
For real $\zeta\in[1/2,1]$, both factors $(1+a)\zeta-a$ and $(1+b)\zeta-b$ are nonnegative. For $\zeta\in[-1,-1/2]$, both are negative. In either case their product is nonnegative. The first term in \eqref{smallpoly} is strictly positive in this range except at $\zeta=1$, where $P(1)=r_0^2>0$.

Now suppose $\zeta$ is a nonreal root satisfying \eqref{closedannulus}. Define $R=|\zeta|^2$, $t=\operatorname{Re}(1/\zeta)$, $s=a+b$, and $c=ab$. Dividing \eqref{smallpoly} by $\zeta^3$, taking imaginary parts, and multiplying by $-R/\operatorname{Im}\zeta$ gives
\begin{equation}\label{impart}
 0=1-R+r_0^2\left[1-s+(1-t)(2s-4ct)-c\left(\frac1R-1\right)\right].
\end{equation}
Since $R\ge1/4$, we have $t\le2$. Moreover, $4c\le s^2\le s$, so $2s-4ct\ge0$. If $t\le1$, the product $(1-t)(2s-4ct)$ is nonnegative. If $t>1$, then $2s-4ct\le2$ and $t-1\le1/R-1$. In either case, the right-hand side of \eqref{impart} is at least
\[
 (1-R)\left(1-\frac{r_0^2(2+c)}R\right).
\]
This is strictly positive for $1/4\le R<1$ since $r_0<1/8$ and $c\le1/4$. When $R=1$, nonreal $\zeta$ gives $t<1$, and the expression in brackets in \eqref{impart} becomes $1-s+(1-t)(2s-4ct)>0$, including when $s=1$. This yields a contradiction in every case.
\end{proof}

\begin{mainlemma}[Growth of the linearized trajectories]\label{lingrow}
Every nonzero trajectory of the linearized dynamics satisfying $\|w_{-1}\|_2\le2\|w_0\|_2$ is unbounded.
\end{mainlemma}
\begin{proof}
Suppose such a trajectory is bounded. By Lemma~\ref{annulus}, every eigenvalue has modulus either strictly smaller than $1/2$ or strictly greater than one. Boundedness implies that the initial history has zero component in every generalized eigenspace associated with an eigenvalue of modulus greater than one. Consequently, there exist $C<\infty$ and $0<q<1/2$ such that $\|w_t\|_2\le Cq^t$. We can choose $q$ strictly larger than the modulus of every stable eigenvalue to account for polynomial factors from nontrivial Jordan blocks.

However, Lemma~\ref{halfretain} implies $\|w_t\|_2\ge2^{-t}\|w_0\|_2$. Since the trajectory is nonzero and satisfies the initial restriction, $\|w_0\|_2>0$. These estimates are incompatible as $t\to\infty$.
\end{proof}

\subsubsection{Returning to the nonlinear dynamics}
\begin{mainlemma}[Growth near equilibrium]\label{nongrow}
There exist $\varepsilon>0$ and a positive integer $K$ such that, whenever $0<\|w_t\|_2\le\varepsilon$ and $\|w_{t-1}\|_2\le2\|w_t\|_2$, there exists $k\in\{1,\ldots,K\}$ satisfying
\begin{equation}\label{double}
 \|w_{t+k}\|_2>2\|w_t\|_2.
\end{equation}
\end{mainlemma}
\begin{proof}
Consider the compact set of normalized histories
\[
 \mathcal C=\{(w,w_-):\|w\|_2=1,\ \|w_-\|_2\le2\}.
\]
By Lemma~\ref{lingrow}, every linearized trajectory starting in $\mathcal C$ is unbounded. For every initial history in $\mathcal C$, the current coordinate therefore reaches a norm greater than three at some finite iteration. By continuity, the same strict inequality holds in a neighborhood of each such history. A finite subcover gives a common integer $K$ such that every initial history in $\mathcal C$ reaches a current norm greater than three within $K$ iterations.

Let $F$ denote the nonlinear update on histories and $L$ its derivative at the origin. Since the origin is a fixed point, for each $k\le K$ we have $F^k(h)=L^kh+o(\|h\|_2)$. There are finitely many such $k$, and every admissible history satisfies $\|(w_t,w_{t-1})\|_2\le\sqrt5\|w_t\|_2$. Thus, for sufficiently small $\varepsilon>0$, the difference between the nonlinear and linearized current coordinates during the first $K$ iterations is at most $\|w_t\|_2$. Since the linearized trajectory more than triples its initial current norm within $K$ iterations, the nonlinear trajectory more than doubles it.
\end{proof}

\begin{mainlemma}[Nonconvergence for small learning rates]\label{smallfail}
Suppose $a+b\le1$ and $0<\sqrt{Hh}<1/8$. Then the component initialized as in \eqref{signstart}, or with the transformed initialization, satisfies $\inf_{t\ge0}(|X_t|+|Y_t|)>0$.
\end{mainlemma}
\begin{proof}
Partition the trajectory into consecutive blocks. If a block begins at an iteration $t$ satisfying $\|w_t\|_2>\varepsilon$, end the block after one iteration. By Lemma~\ref{halfretain}, the next block begins with norm at least $\varepsilon/2$. Otherwise, end the block at the first iteration satisfying \eqref{double}. By Lemma~\ref{nongrow}, this occurs within $K$ iterations, and the next block begins with more than twice the norm at the current block's beginning.

Inductively, every block begins with norm at least $\min\{\|w_0\|_2,\varepsilon/2\}>0$. Applying Lemma~\ref{halfretain} within each block gives
\[
 \|w_t\|_2\ge2^{-K}\min\{\|w_0\|_2,\varepsilon/2\}
\]
for every $t\ge0$. Since $H,h>0$ are fixed, $(u_t,v_t)$ remains bounded away from the origin. Therefore $|\tanh u_t|+|\tanh v_t|$ also remains bounded away from zero.
\end{proof}

\subsection{Large Learning Rates}
We next consider $\sqrt{Hh}\ge30$. Whenever the row player's signed mean leaves a neighborhood of either extreme, the column player's signed mean is bounded away from zero and the row player returns to an extreme during the following iteration.

\begin{mainlemma}[Nonconvergence for large learning rates]\label{largefail}
Suppose $a+b\le1$ and $\sqrt{Hh}\ge30$. From either initialization above, $\inf_{t\ge0}(|X_t|+|Y_t|)>0$.
\end{mainlemma}
\begin{proof}
Assume $H\ge h$, applying the transformation in Section~\ref{twod} if necessary. Define
\[
 R=0.99,\qquad T=\operatorname{atanh}(R)<2.7,\qquad d=\tanh(0.98h).
\]
For every $k>0$,
\begin{equation}\label{tanhscale}
 H\tanh(kh)\ge30\tanh(30k).
\end{equation}
When $h\ge30$, this follows from $H\ge h$. When $h<30$, it follows from $Hh\ge900$ and the fact that $\tanh(x)/x$ decreases for $x>0$. In particular,
\begin{equation}\label{hd}
 Hd>29.
\end{equation}
Under the transformed initialization, $|u_1|=H/3>T$. Under the original initialization, $u_1=u_0$ and $u_2\le\operatorname{atanh}(1/3)-H\tanh(h/3)<-T$. Thus $|X_t|\ge R$ within the first two iterations.

Suppose $|X_t|\ge R$ and $|X_{t+1}|<R$. By simultaneously reversing both signs if necessary, assume $X_t\ge R$. Write $A_t=(1+a)Y_t-aY_{t-1}$. Since $u_t\ge T$ and $u_{t+1}<T$, we have $A_t<0$. We claim that
\begin{equation}\label{exit}
 Y_{t+1}<-d/4.
\end{equation}
Suppose otherwise. Since $X_t\ge R$ and $b\le1$, $(1+b)X_t-bX_{t-1}\ge R-b(1-R)\ge0.98$. Defining $D=\tanh(h((1+b)X_t-bX_{t-1}))$, we have $D\ge d$. The addition formula gives
\[
 Y_t=\frac{Y_{t+1}+D}{1+DY_{t+1}}\ge\frac{3d}{4}.
\]
Since $A_t<0$, necessarily $a>0$, $Y_{t-1}>Y_t>0$, and $Y_t<a/(1+a)\le1/2$. Consequently $d<2/3$, which implies $h<1$. Concavity gives $d>(2/3)h$.

\emph{Case 1.} If $X_{t-1}\le0$, the preceding column update and the Lipschitz continuity of $\tanh$ imply
\[
 a(Y_{t-1}-Y_t)\le abh\le h/4<Y_t,
\]
where $ab\le1/4$ follows from $a+b\le1$. This contradicts $A_t=Y_t-a(Y_{t-1}-Y_t)<0$.

\emph{Case 2.} If $X_{t-1}>0$, then $u_{t-1}>0$. The preceding column update and the addition formula give $Y_{t-2}-Y_{t-1}\le\tanh((1+2b)h)$, using $Y_{t-1}>0$. This also holds at $t=1$ by repeated initialization. Adding two consecutive row updates gives
\[
 u_{t+1}=u_{t-1}+H\big[(1+a)Y_t+(1-a)Y_{t-1}-a(Y_{t-2}-Y_{t-1})\big].
\]
Since $Y_{t-1}>Y_t\ge3d/4$, we obtain
\[
 u_{t+1}\ge H\big(3d/2-a\tanh((1+2b)h)\big)
 \ge Hd\left(\frac32-\frac{9}{8\cdot0.98}\right)>T,
\]
using $a(1+2b)\le a(3-2a)\le9/8$ and monotonicity of $\tanh(x)/x$. This contradicts $|X_{t+1}|<R$.

Both cases yield contradictions, proving \eqref{exit}. Finally, since $Y_t>Y_{t+1}$, we have
\[
 u_{t+2}=u_{t+1}+H\big((1+a)Y_{t+1}-aY_t\big)<T-Hd/4<-T.
\]
Thus, whenever $|X_{t+1}|<R$ immediately after $|X_t|\ge R$, we have $|Y_{t+1}|\ge d/4$ and $|X_{t+2}|\ge R$. The initial gap is $1/3$, and under the original initialization the first row update preserves $X_1=1/3$. Hence $\inf_{t\ge0}(|X_t|+|Y_t|)\ge\min\{1/3,d/4,R\}>0$.
\end{proof}

\subsection{Combining the Two Components}
\begin{proof}[Proof of Proposition~\ref{fixedprop}]
Fix $a,b\ge0$ with $a+b\le1$ and arbitrary positive learning rates. Let $r=\sqrt{\eta_X\eta_Y}$. By Lemma~\ref{product}, the two components have effective geometric mean learning rates $r_1=240r/241$ and $r_2=r/241$. In particular, $r_1=240r_2$.

If $r_1\ge30$, Lemma~\ref{largefail} gives $\inf_{t\ge0}\Gap(z_t^{(1)})>0$. Otherwise, $r_2=r_1/240<30/240=1/8$, so Lemma~\ref{smallfail} gives $\inf_{t\ge0}\Gap(z_t^{(2)})>0$. In either case, \eqref{productgap} implies $\inf_{t\ge0}\Gap(z_t)>0$. Neither the game nor the initialization depends on the prediction strengths or learning rates.
\end{proof}
This completes the necessity direction of Theorem~\ref{threshold} for simultaneous updates.

\section{Counterexamples and Sharp Learning Rates for Alternating Updates}\label{lower}
Write $a=\lambda_X$ and $b=\lambda_Y$. We now establish the necessity of positive prediction under alternating updates and the sharpness of the learning-rate threshold in Theorem~\ref{sharpalt}. We first construct a $2\times2$ game in which alternating MWU without prediction follows an exact periodic orbit. For arbitrary $a+b>0$, we then show how the dynamics change at
\[
 r_*=\frac{2}{\sqrt{(1+2a)(1+2b)}}.
\]
At equality we construct a game exhibiting polynomial convergence. Above this threshold we construct a $2\times2$ game in which the iterates fail to approach equilibrium. All constructions use repeated uniform initialization.

\subsection{Alternating MWU Without Prediction}
\begin{mainprop}[Periodic behavior without prediction]\label{periodic}
For every pair of positive learning rates $\eta_X,\eta_Y$, there exists a $2\times2$ zero-sum matrix game with payoffs in $[-1,1]$ in which alternating MWU, initialized with repeated uniform strategies, follows a nonconstant periodic orbit.
\end{mainprop}
The construction exploits a symmetry of the alternating update. We choose the payoffs so that the trajectory returns to a particular line after finitely many iterations. The symmetry then forces the trajectory to return to its initial profile after the same number of additional iterations.

\begin{proof}
Fix arbitrary positive learning rates and write $r_{\mathrm{in}}=\sqrt{\eta_X\eta_Y}$. For a parameter $0<r<r_{\mathrm{in}}$, define $\sigma=r/r_{\mathrm{in}}$, $h=\sigma\eta_X$, and $k=\sigma\eta_Y$. Consider the game with actions $i,j\in\{-1,1\}$ and payoff matrix
\begin{equation}\label{periodgame}
 A_{ij}=\sigma i(j-\delta),
\end{equation}
where $\delta>0$ will be chosen sufficiently small. In the half log-odds coordinates of Appendix~\ref{fixed}, alternating MWU takes the form
\begin{equation}\label{periodmap}
 u_{t+1}=u_t-h(\tanh v_t-\delta),\qquad v_{t+1}=v_t+k\tanh u_{t+1}.
\end{equation}
Uniform initialization corresponds to $(u_0,v_0)=(0,0)$. Define the individual updates
\[
 H(u,v)=\big(u-h(\tanh v-\delta),v\big),\qquad
 K(u,v)=\big(u,v+k\tanh u\big).
\]
One complete iteration is $F=K\circ H$. The reflection $R(u,v)=(-u,v)$ satisfies $RHR=H^{-1}$ and $RKR=K^{-1}$. Consequently, $J=KR$ satisfies
\begin{equation}\label{reversing}
 J^2=I,\qquad JFJ=F^{-1}.
\end{equation}
The fixed points of $J$ are precisely the points on the line $u=0$. Suppose $u_n=0$ for some $n\ge1$. Since both the initial profile and the profile at iteration $n$ are fixed by $J$,
\[
 F^n(0,0)=JF^n(0,0)=F^{-n}J(0,0)=F^{-n}(0,0).
\]
Applying $F^n$ to both sides yields
\begin{equation}\label{return}
 F^{2n}(0,0)=(0,0).
\end{equation}

\emph{Choosing the payoff parameters.}
When $\delta=0$, the trajectory remains at the origin. Let $U_t$ and $V_t$ denote the derivatives of $u_t$ and $v_t$ with respect to $\delta$ at zero. Differentiating \eqref{periodmap} gives
\[
 U_{t+1}=U_t-hV_t+h,\qquad V_{t+1}=V_t+kU_{t+1}.
\]
Eliminating $V_t$ gives
\begin{equation}\label{perder}
 U_{t+2}=(2-r^2)U_{t+1}-U_t,\qquad U_0=0,\quad U_1=h.
\end{equation}
For $0<r<2$, define $\theta=2\arcsin(r/2)$. The solution to \eqref{perder} is
\begin{equation}\label{sinreturn}
 U_n=h\frac{\sin(n\theta)}{\sin\theta}.
\end{equation}
Choose $n\ge2$ sufficiently large that $r_0=2\sin(\pi/(2n))<r_{\mathrm{in}}$. At $r=r_0$, $U_n=0$, and $U_n$ changes sign as $r$ crosses $r_0$. Choose $0<r_-<r_0<r_+<\min\{2,r_{\mathrm{in}}\}$ sufficiently close to $r_0$ that $U_n(r_-)$ and $U_n(r_+)$ have opposite signs.

For fixed sufficiently small $\delta>0$, the corresponding values $u_n(r_-,\delta)$ and $u_n(r_+,\delta)$ retain these opposite signs. We may also require $r_+(1+\delta)<r_{\mathrm{in}}$, ensuring that the payoffs in \eqref{periodgame} belong to $[-1,1]$. Continuity in $r$ guarantees an intermediate value satisfying $u_n(r,\delta)=0$. By \eqref{return}, the trajectory is periodic. Since $u_1=h\delta>0$, it is nonconstant. The initial Nash gap $\sigma\delta>0$ recurs every $2n$ iterations.
\end{proof}
Combining Propositions~\ref{periodic} and~\ref{fixedprop} with Appendix~\ref{rate} completes the proof of Theorem~\ref{threshold}.

\subsection{Sharp Alternating Learning-Rate Thresholds}
Write $s=\lambda_X+\lambda_Y$ and $r=\sqrt{\eta_X\eta_Y}$. The sufficient condition in the first alternating case of Theorem~\ref{cut} is sharp in the following sense.
\begin{mainthm}[Sharp alternating learning rates]\label{sharpalt}
Suppose that $2s\min\{\lambda_X,\lambda_Y\}\ge1$ and define
\[
 \boxed{r_*=\frac{2}{\sqrt{(1+2\lambda_X)(1+2\lambda_Y)}}}.
\]
Under alternating updates, the following statements hold.
\begin{enumerate}
\item \textbf{Below the threshold.} If $r<r_*$, the conclusion of Theorem~\ref{standard} holds.
\item \textbf{At the threshold.} If $r=r_*$, the last iterate converges to a strictly complementary equilibrium $z^*\in\operatorname{ri}(\mathcal Z)$ with
\[
 \|z_t-z^*\|_2+\Gap(z_t)=O(t^{-1/2}).
\]
Convergence is linear unless the payoff matrix on the limiting support is matching pennies up to duplicating and permuting actions. Some games attain $\Gap(z_t)=\Theta(t^{-1/2})$.
\item \textbf{Above the threshold.} If $r>r_*$, there exists a $2\times2$ game in which the iterates fail to approach the Nash equilibrium set.
\end{enumerate}
\end{mainthm}
For equal prediction strengths $\lambda_X=\lambda_Y=\lambda\ge1/2$, the threshold simplifies to $r_*=2/(1+2\lambda)$. In particular, standard alternating OMWU converges linearly for $r<2/3$, converges at $r=2/3$, and can fail to converge for $r>2/3$.

The slow convergence and nonconvergence examples extend to every pair of prediction strengths satisfying $s>0$. The matching positive guarantee in Theorem~\ref{sharpalt} requires the additional condition stated above.

\subsection{Behavior at the Critical Learning Rate}
We now consider $s=a+b>0$. By Lemma~\ref{altstable}, at $r=r_*$ the linearized alternating update on matching pennies acquires an eigenvalue of $-1$. To first order, the corresponding displacement changes sign at every iteration without changing magnitude. The first nonzero higher-order term decreases the magnitude proportionally to its cube. The following lemma captures the argument we will use for both update orders.

\begin{mainlemma}[Behavior of a critical component]\label{radial}
Suppose a dynamical system near the origin has a nonnegative scalar component $w$, a remaining component $H$, and a parameter $\mu\ge0$. Whenever $w>0$ and $\|H\|\le\varepsilon w$, suppose that
\begin{align}
 w'&=w(1+\alpha\mu-\beta w^2)
 +O\big((\varepsilon+\mu+w^2)(\mu+w^2)w\big),\label{radialmain}\\
 \|H'\|&\le\rho\|H\|+C(\mu w+w^3),\label{radialstable}
\end{align}
where $\alpha,\beta>0$, $\rho\in(0,1)$, and the constants are independent of sufficiently small $\varepsilon,\mu,w$ and the iteration. Then for sufficiently small $\varepsilon>0$ the following hold.
\begin{enumerate}
\item When $\mu=0$, every sufficiently small trajectory entering $w>0$, $\|H\|\le\varepsilon w$ satisfies
\begin{equation}\label{slowlimit}
 \lim_{t\to\infty}\sqrt t\,w_t=\frac1{\sqrt{2\beta}}.
\end{equation}
\item There exists $K>0$ such that for all sufficiently small $\mu>0$, every trajectory entering this region with $0<w_{\mathrm{in}}\le K\sqrt\mu$ remains bounded away from zero.
\end{enumerate}
\end{mainlemma}
\begin{proof}
Choose $\varepsilon$ sufficiently small and then restrict $w$ and $\mu$ so that \eqref{radialmain} implies
\begin{equation}\label{cubics}
 (1+\alpha\mu/2)w-2\beta w^3\le w'\le(1+2\alpha\mu)w-\beta w^3/2.
\end{equation}
Both expressions are increasing in $w$ near zero. Moreover, $\|H'\|\le(\rho\varepsilon+C(\mu+w^2))w$. For sufficiently small $\mu,w$, we have $\rho\varepsilon+C(\mu+w^2)\le\varepsilon(1-2\beta w^2)$. Hence $\|H'\|\le\varepsilon w'$ while the trajectory remains in the chosen neighborhood.

\emph{At equality.} When $\mu=0$, \eqref{cubics} implies $w_t\downarrow0$ and $w_{t+1}/w_t\to1$. Dividing \eqref{radialstable} by $w_{t+1}^3$ gives
\[
 \frac{\|H_{t+1}\|}{w_{t+1}^3}\le\rho\left(\frac{w_t}{w_{t+1}}\right)^3
 \frac{\|H_t\|}{w_t^3}+C\left(\frac{w_t}{w_{t+1}}\right)^3.
\]
The first coefficient tends to $\rho<1$, so $\|H_t\|=O(w_t^3)$. Using $\varepsilon=O(w_t^2)$ in \eqref{radialmain} now gives $w_{t+1}=w_t-\beta w_t^3+O(w_t^5)$. Consequently, $w_{t+1}^{-2}-w_t^{-2}\to2\beta$. Averaging these differences proves \eqref{slowlimit}.

\emph{Above equality.} Choose $K^2>4\alpha/\beta$. For sufficiently small $\mu>0$, the upper expression in \eqref{cubics} maps $K\sqrt\mu$ below itself. The lower expression is at least $w$ whenever $w\le\sqrt{\alpha\mu/(4\beta)}$. Monotonicity therefore gives
\begin{equation}\label{trapping}
 \min\left\{w_{\mathrm{in}},\sqrt{\frac{\alpha\mu}{4\beta}}\right\}\le w_t\le K\sqrt\mu
\end{equation}
at every subsequent iteration. For fixed $\mu>0$, the lower endpoint is positive.
\end{proof}

In both applications the limiting linear map preserves the magnitude of the critical component and contracts the rest. If the initial direction has a nonzero critical component, a fixed finite number of linear iterations places it strictly inside $\|H\|\le\varepsilon w$. For maps fixing zero and converging in $C^1$ to the critical map, a nonlinear start of the form $\xi e+o(\xi)$ has the same property for small positive $\xi$ and small $\mu$. Indeed, dividing by $\xi$ gives the limiting linear orbit at each fixed time by induction. The entrance radius is therefore $\Theta(\xi)$.

\subsection{The Critical Direction of Alternating OMWU}
Consider the game $A_{ij}=ij$ for $i,j\in\{-1,1\}$. Let $h,k>0$ be the learning rates with their ratio held fixed, and write $r=\sqrt{hk}$. Let $u,v$ be the current half log odds and $p$ the preceding column coordinate. One iteration of alternating OMWU is the map $F_r$ given by
\begin{equation}\label{altlog}
\begin{aligned}
 u'&=u-h\big((1+a)\tanh v-a\tanh p\big),\\
 v'&=v+k\big((1+b)\tanh u'-b\tanh u\big),\qquad p'=v.
\end{aligned}
\end{equation}
The unique equilibrium corresponds to the origin. The derivative there is
\[
 DF_r(0)=\begin{pmatrix}
 1&-h(1+a)&ha\\
 k&1-hk(1+a)(1+b)&hk(1+b)a\\
 0&1&0
 \end{pmatrix}.
\]
Its characteristic polynomial is \eqref{altpoly} with $\tau=r$. Define $A_0=1+2a$ and $B_0=1+2b$. At $r_*=2/\sqrt{A_0B_0}$ the polynomial factors as
\[
 P(\zeta)=(\zeta+1)(\zeta^2+B\zeta+C),\qquad
 B=r_*^2(1+a)(1+b)-3,\quad C=r_*^2ab.
\]
The remaining roots lie strictly inside the unit circle. Indeed, $0\le C<1$, $1+B+C=r_*^2/2>0$, and
\begin{equation}\label{altD}
 D:=1-B+C=\frac{4(a+b+4ab)}{A_0B_0}>0.
\end{equation}
Nonreal roots have modulus $\sqrt C<1$. For real roots, positivity at $1$ and $-1$ together with $C<1$ places both roots in $(-1,1)$.

Let $h_*,k_*$ denote the learning rates at $r=r_*$. Since $F_r$ is odd, multiplying the state at iteration $t$ by $(-1)^t$ transforms the update into $-F_r$. This removes the alternating sign associated with the eigenvalue $-1$. The transformed derivative $T=-DF_{r_*}(0)$ has a simple eigenvalue of one with right and left eigenvectors
\begin{equation}\label{alteigen}
 e=(d,-1,1)^\top,\qquad d=-h_*A_0/2,\qquad
 \ell=\frac1D(k_*,-2,k_*h_*aB_0).
\end{equation}
Direct substitution gives $Te=e$, $\ell T=\ell$, and $\ell e=1$. Thus the transformed state decomposes uniquely as $ze+H$ with $\ell H=0$. Here $z$ measures displacement along the critical direction. Since the remaining eigenvalues have modulus strictly smaller than one, we can choose a norm on $\ker\ell$ dominating the Euclidean norm such that $\|TH\|\le\rho\|H\|$ for some $\rho<1$.

\subsection{The Cubic Term}
\begin{mainlemma}[Expansion along the critical direction]\label{cubic}
Let $\mu=r-r_*$. Along the critical direction, the transformed update satisfies
\begin{equation}\label{cubicexp}
 -\ell F_r(ze)=(1+\alpha\mu)z-\beta z^3+O(\mu^2|z|+|\mu z^3|+|z|^5),
\end{equation}
where
\begin{equation}\label{alphabeta}
 \alpha=\frac8{r_*D}>0,\qquad \beta=\frac{4(1+d^2)}{3D}>0.
\end{equation}
\end{mainlemma}
\begin{proof}
Write $\tau=(r-r_*)/r_*$, so $h=h_*(1+\tau)$ and $k=k_*(1+\tau)$. Substitute $(u,v,p)=(dz,-z,z)$ into \eqref{altlog}. Using $\tanh x=x-x^3/3+O(x^5)$ and $h_*A_0=-2d$, the first update gives
\[
 u'=-dz-2d\tau z+\frac{2d}{3}z^3+O(|\tau z^3|+|z|^5).
\]
Substituting into the second update yields
\[
\begin{aligned}
 F_r(ze)={}&-ze+\tau z\begin{pmatrix}-2d\\-k_*d(3+4b)\\0\end{pmatrix}
 +\frac{z^3}{3}\begin{pmatrix}2d\\ k_*\big(2(1+b)d+B_0d^3\big)\\0\end{pmatrix}\\
 &+O(\tau^2|z|+|\tau z^3|+|z|^5).
\end{aligned}
\]
Multiplying by $-\ell$ and using $k_*B_0d=-2$ gives
\[
 -\ell F_r(ze)=z+\frac8D\tau z-\frac{4(1+d^2)}{3D}z^3+O(\tau^2|z|+|\tau z^3|+|z|^5).
\]
Substituting $\tau=\mu/r_*$ proves the claim.
\end{proof}
At equality, the linear term preserves the displacement while the negative cubic term gradually decreases its magnitude. Above equality, the additional positive linear term causes sufficiently small positive displacements to grow.

\subsection{Polynomial Convergence at Equality}
\begin{mainprop}[Polynomial convergence at the alternating threshold]\label{slowalt}
Fix $a,b\ge0$ with $a+b>0$ and positive learning rates satisfying $\sqrt{\eta_X\eta_Y}=2/\sqrt{(1+2a)(1+2b)}$. There exists a finite zero-sum matrix game with payoffs in $[-1,1]$ such that alternating OMWU from repeated uniform initialization satisfies $\Gap(z_t)=\Theta(t^{-1/2})$. More precisely,
\begin{equation}\label{slowconstant}
 \lim_{t\to\infty}\sqrt t\,\Gap(z_t)=\frac{|d|+1}{\sqrt{2\beta}},
\end{equation}
where $d$ and $\beta$ are defined in \eqref{alteigen} and \eqref{alphabeta}.
\end{mainprop}
\begin{proof}
At $r=r_*$, smoothness and oddness of the transformed update give
\begin{align}
 z'&=z-\beta z^3+O\big(|z|^5+\|H\|(|z|+\|H\|)^2\big),\label{altcenter}\\
 \|H'\|&\le\rho\|H\|+C(|z|+\|H\|)^3.\label{altremain}
\end{align}
Indeed, the derivative of the nonlinear remainder is quadratic near the origin, and the linear contribution from $H$ to the critical component vanishes because $\ell TH=\ell H=0$. For $z>0$ and $\|H\|\le\varepsilon z$, these estimates satisfy the assumptions of Lemma~\ref{radial} with $w=z$ and $\mu=0$.

Starting from $A_{ij}=ij$, use $n+1$ copies of the positive row and $n$ copies of the negative row. Leave the two column actions unchanged. After aggregating identical actions, repeated uniform initialization gives
\begin{equation}\label{dupstart}
 (u_0,v_0,p_0)=\left(\frac12\log\left(1+\frac1n\right),0,0\right).
\end{equation}
As $n\to\infty$, these states approach the origin along the direction $(1,0,0)^\top$. By \eqref{alteigen}, its critical component is $\ell(1,0,0)^\top=k_*/D>0$. The finite-iteration argument following Lemma~\ref{radial} therefore ensures entry into the required region for all sufficiently large $n$.

Writing $w_t$ for the positive scalar critical component after entry, Lemma~\ref{radial} gives $\sqrt t\,w_t\to1/\sqrt{2\beta}$ and $\|H_t\|=O(w_t^3)$. Returning to the original coordinates, the gap is $|\tanh u_t|+|\tanh v_t|$. Since the first two entries of the critical eigenvector are $d$ and $-1$, we obtain
\[
 \Gap(z_t)=(|d|+1)w_t+O(w_t^3).
\]
Multiplying by $\sqrt t$ proves \eqref{slowconstant}.
\end{proof}

\begin{maincor}[Standard alternating OMWU at equality]\label{slowspecial}
There exists a finite zero-sum matrix game with payoffs in $[-1,1]$ such that standard alternating OMWU with $\eta_X=\eta_Y=2/3$ and repeated uniform initialization satisfies
\begin{equation}\label{sqrt2}
 \boxed{\lim_{t\to\infty}\sqrt t\,\Gap(z_t)=\sqrt2.}
\end{equation}
\end{maincor}
\begin{proof}
Taking $a=b=1$ and $h_*=k_*=2/3$ gives $A_0=B_0=3$, $d=-1$, and $D=8/3$. Consequently $\beta=4(1+d^2)/(3D)=1$. Substituting into \eqref{slowconstant} gives $(|d|+1)/\sqrt{2\beta}=\sqrt2$.
\end{proof}
Thus the distinction between strict and non-strict learning-rate conditions in Theorem~\ref{sharpalt} is necessary. For standard alternating OMWU at the largest universally convergent learning rate, the last iterate can converge at the same polynomial order as the classical average-iterate guarantee for MWU.

\subsection{Nonconvergence Above the Critical Learning Rate}
\begin{mainprop}[Nonconvergence above the alternating threshold]\label{abovealt}
Fix $a,b\ge0$ with $a+b>0$. For every pair of positive learning rates satisfying $\sqrt{\eta_X\eta_Y}>2/\sqrt{(1+2a)(1+2b)}$, there exists a $2\times2$ zero-sum matrix game with payoffs in $[-1,1]$ in which alternating OMWU from repeated uniform initialization satisfies $\liminf_{t\to\infty}\Gap(z_t)>0$.
\end{mainprop}
\begin{proof}
Let $r_{\mathrm{in}}=\sqrt{\eta_X\eta_Y}>r_*$. Choose a sufficiently small $\mu>0$ and define $\sigma=(r_*+\mu)/r_{\mathrm{in}}$. Consider the game
\begin{equation}\label{abovegame}
 A_{ij}=\sigma\big(ij+j\tanh(\mu^2)\big),\qquad i,j\in\{-1,1\}.
\end{equation}
Since $r_{\mathrm{in}}>r_*$, we may choose $\mu$ sufficiently small that $\sigma(1+\tanh(\mu^2))\le1$. The factor $\sigma$ places the effective learning rates slightly above the critical threshold. The additive perturbation shifts the equilibrium slightly away from uniform play.

The unique equilibrium has half log odds $(-\mu^2,0)$. Centering the first coordinate at this equilibrium, repeated uniform initialization becomes
\begin{equation}\label{abovestart}
 (u_0,v_0,p_0)=\mu^2(1,0,0).
\end{equation}
The effective learning rates $h=\sigma\eta_X$ and $k=\sigma\eta_Y$ satisfy $\sqrt{hk}=r_*+\mu$. The centered update differs from \eqref{altlog} by replacing the row response $\tanh u$ in the column update with $\tanh(u-\mu^2)+\tanh(\mu^2)$. For sufficiently small $u$ and $\mu$,
\begin{equation}\label{shifted}
 \tanh(u-\mu^2)+\tanh(\mu^2)-\tanh u=O(\mu^4|u|+\mu^2u^2).
\end{equation}
This follows by integrating the difference of the derivatives from zero and using $|\tanh'' x|\le2|x|$.

We again apply the alternating-sign transformation and decompose the state into its critical and remaining components. Although the perturbation removes exact oddness, \eqref{shifted} provides the same error estimate at even and odd iterations. Combining Lemma~\ref{cubic} with \eqref{shifted}, for $z>0$ and $\|H\|\le\varepsilon z$ we obtain
\begin{align}
 z'&=(1+\alpha\mu)z-\beta z^3+O\big((\varepsilon+\mu)(\mu z+z^3)+z^5+\mu^2z^2\big),\label{abovecrit}\\
 \|H'\|&\le\rho\|H\|+C(\mu z+z^3).\label{abovestable}
\end{align}
The additional linear contribution from $H$ is $O(\mu\|H\|)$ by smooth dependence of the derivative on the effective learning rate. The remaining errors follow from the cubic expansion and the shifted response estimate. These inequalities satisfy the assumptions of Lemma~\ref{radial}.

The initial direction in \eqref{abovestart} is the same as in Proposition~\ref{slowalt} and has a strictly positive critical component. The centered maps converge in $C^1$ to the critical map, so the trajectory enters the required region after a fixed finite number of iterations with $z_{\mathrm{in}}=\Theta(\mu^2)$. For sufficiently small $\mu$, we have $0<z_{\mathrm{in}}\le K\sqrt\mu$. Lemma~\ref{radial} gives
\[
 w_t\ge\min\left\{z_{\mathrm{in}},\sqrt{\frac{\alpha\mu}{4\beta}}\right\}>0
\]
for the critical component at every subsequent iteration. Choosing $\varepsilon<1/2$ gives $|v_t|\ge w_t/2$ by the second coordinate of the critical eigenvector. Finally, the gap in \eqref{abovegame} satisfies
\[
 \Gap(z_t)\ge\sigma(1-\tanh(\mu^2))|\tanh v_t|.
\]
Thus $\liminf_{t\to\infty}\Gap(z_t)>0$.
\end{proof}

\subsection{A Sharp Upper Rate at Equality}\label{endpointproof}
We now show why the matching-pennies example captures the worst possible rate. First we identify when the supported dynamics can have a critical component. Then we separate the probabilities of the two signs from the relative probabilities of actions carrying the same sign.

\begin{mainprop}[Alternating updates at equality]\label{endpointprop}
Suppose $2(a+b)\min\{a,b\}\ge1$ and $r=r_*$. From every strictly positive initialization the limit $z^*$ is strictly complementary and
\[
 \|z_t-z^*\|_2+\Gap(z_t)=O(t^{-1/2}).
\]
Convergence is linear unless $A_S$ is matching pennies with possibly duplicated actions, up to permutations. Moreover, the series of strategy deviations converges and
\begin{equation}\label{signedtail}
 \left\|\sum_{k=t}^\infty(z_k-z^*)\right\|_2=O(t^{-1/2}).
\end{equation}
\end{mainprop}
\begin{proof}
Appendices~\ref{alt} and~\ref{point} give point convergence, positive limiting probabilities on the union of equilibrium supports, and $\sum_t m_t<\infty$. If every singular value in Lemma~\ref{linear} is strictly below one, Lemma~\ref{altstable} gives $q_S<1$. Proposition~\ref{stable} then gives all claims, including \eqref{signedtail} by geometric summation.

\paragraph{When can a singular value equal one?}
Choose unit vectors $u,v$ attaining the singular value one and put $f=C_X^{1/2}u$, $g=C_Y^{1/2}v$. By Lemma~\ref{linear},
\[
 1=f^\top A_Sg\le\|f\|_1\|g\|_1\le1,\qquad \|f\|_1,\|g\|_1\le1.
\]
Let $\xi$ be the signs of $f$, choosing either sign at zero. Then
\[
 1=\xi^\top f\le\|C_X^{1/2}\xi\|_2
 =\sqrt{1-(\xi^\top x^*)^2}\le1.
\]
Equality forces $\xi^\top x^*=0$ and $u=C_X^{1/2}\xi$, so $f_i=x_i^*\xi_i$. Similarly $g_j=y_j^*\psi_j$ for signs $\psi$ with $\psi^\top y^*=0$. Every supported coordinate is nonzero in these two vectors. Equality in the payoff estimate therefore forces
\[
 (A_S)_{ij}=\xi_i\psi_j\qquad\text{for every supported pair }(i,j).
\]
Each player has two sign groups, each of limiting mass $1/2$. On this support $\mathcal N$ consists exactly of displacements summing to zero within each group, since preserving the difference between opposite signs requires preserving the opponent's sign balance.

\paragraph{Separating group masses from choices within groups.}
For any of the four groups $G$, write $z_t(G)=\sum_{i\in G}z_{t,i}$ and set
\[
 w_{t,i}=\frac{z_{t,i}}{2z_t(G)}\quad(i\in G),\qquad
 \delta_{G,t}=z_t(G)-1/2.
\]
Set $w_t$ to zero outside $S$. Then $w_t\to z^*$ and $w_t-z^*\in\mathcal N$. We claim that
\begin{equation}\label{groupest}
 \sup_T\left|\sum_{t=1}^T\delta_{G,t}\right|<\infty,
 \qquad \sum_t\|w_{t+1}-w_t\|_2<\infty .
\end{equation}
For the first claim, compare two supported actions of the other player with opposite signs. Their utility difference at $z_t$ is, up to sign, twice the difference of the two group masses of this player, plus $O(m_t)$. Thus it equals $\pm4\delta_{G,t}+O(m_t)$. By \eqref{logdiff} its partial sums telescope to bounded differences of supported corrected logarithms. For the second claim, two actions in the same group have identical payoffs against all supported opponent actions. Their log probability ratio therefore changes by at most $C(m_{t-1}+m_t+m_{t+1})$ in one step, including the fresh row strategy used in the column update. These changes are summable. Normalizing the ratios to a fixed group mass is smooth near their positive limits, proving \eqref{groupest}.

Now $z_{t,G}-w_{t,G}=2\delta_{G,t}w_{t,G}$, with subscripts $G$ denoting restriction. If $D_j=\sum_{t=1}^j\delta_{G,t}$, summation by parts gives
\[
 \sum_{t=1}^T\delta_{G,t}w_{t,G}
 =D_Tw_{T,G}+\sum_{t=1}^{T-1}D_t(w_{t,G}-w_{t+1,G}).
\]
Both terms stay bounded by \eqref{groupest}. Including the summable mass outside $S$ gives
\begin{equation}\label{groupreplace}
 \sup_T\left\|\sum_{t=1}^T(z_t-w_t)\right\|_2<\infty .
\end{equation}

\paragraph{Why unused actions cannot remain best responses.}
Suppose $J\ne\varnothing$ and now take $N_T=\sum_{t=1}^T(w_t-z^*)\in\mathcal N$. By Lemma~\ref{diverge}, \eqref{groupreplace}, and $a_j(z^*)=0$, we have $a_j(N_T)\to+\infty$ for every $j\in J$. Rescaling a group adds a constant to its logarithms, so $\langle\ell_S(w_t)-\ell_S(z_t),h\rangle=0$ for every $h\in\mathcal N$. Lemma~\ref{displacement} with $p_t=w_t$ and $n=w_t-z^*$ gives
\[
 \|w_t-z^*\|_2\le C(B_t+m_t+m_{t-1}+\rho^t).
\]
Consequently $\sum_{t=1}^T\|w_t-z^*\|_2^2\le C(1+\sum_{t=1}^TB_t^2)$. Summing \eqref{tailineq} for $w_t$ gives exactly \eqref{keytie} with this $N_T$. The two comparisons following \eqref{keytie} apply unchanged. Taking $h=N_T$ gives \eqref{appN}, and taking $h=\bar z-z^*$ gives $\sum_tB_t<\infty$. This contradicts $a_j(N_T)\to+\infty$. Thus $J$ is empty. Lemma~\ref{roots} and the preceding displacement estimate give, for some $q<1$ with $q>0$,
\begin{equation}\label{groupfast}
 m_t+\|w_t-z^*\|_2=O(q^t).
\end{equation}
The relative-interior argument of Corollary~\ref{relative} applies as well.

\paragraph{How fast do the group masses converge?}
Use $u_t,v_t$ for half the log ratios of positive to negative group masses for the two players. The signed difference of a player's group masses is the total supported mass times the hyperbolic tangent of that player's coordinate. Thus the three coordinates $(u_t,v_t,v_{t-1})$ follow \eqref{altlog} up to $O(q^t)$. Indeed, by \eqref{groupfast} each action's log multiplier before normalization differs from the matching-pennies multiplier in log units by $O(q^t)$. A group's multiplier is a weighted average of these multipliers, so its logarithm lies between the extreme log multipliers. The column update uses the new row balance, as in \eqref{altlog}.

Multiply the state by $(-1)^t$ and write it as $ze+H$ as in \eqref{alteigen}. It tends to zero by point convergence. Equations~\eqref{altcenter}--\eqref{altremain} give
\[
 z'=z-\beta z^3+O\big(|z|^5+\|H\|(|z|+\|H\|)^2+q^t\big),\qquad
 \|H'\|\le\rho\|H\|+C(|z|+\|H\|)^3+Cq^t .
\]
We need a rate even if the critical component is initially zero. Fix a small $\varepsilon>0$ and measure both components by $R_t=\max\{|z|,\|H\|/\varepsilon\}$. For large $t$,
\[
 \|H'\|/\varepsilon\le \tfrac{1+\rho}{2}R_t+C_\varepsilon q^t,\qquad
 |z'|\le R_t-\beta R_t^3+C(R_t^5+\varepsilon R_t^3+q^t).
\]
The second inequality uses monotonicity of $x-\beta x^3$ near zero for $x\ge0$, with $C$ independent of $\varepsilon\le1$. Choosing $\varepsilon$ small and then $t$ large yields $R_{t+1}\le R_t-cR_t^3+C_\varepsilon q^t$ for some $c>0$. Put $V_t=R_t+Kq^t$ with $K(1-q)\ge C_\varepsilon+1$. Then
\[
 V_t-V_{t+1}\ge cR_t^3+q^t\ge c'V_t^3,
\]
since $V_t^3\le4(R_t^3+K^3q^{3t})$. Convexity gives $V_{t+1}^{-2}-V_t^{-2}\ge2c'$, hence $R_t=O(t^{-1/2})$. Returning to probabilities and using \eqref{groupfast} proves the distance estimate. The gap estimate follows by Lipschitz continuity.

\paragraph{The sum of the deviations.}
Return to the opposite-sign comparison in \eqref{groupest}. The corrected logarithms on $S$ now differ from their limits by $O(t^{-1/2})$. Telescoping \eqref{logdiff} from $t$ to infinity and using \eqref{groupfast} gives $\sum_{k=t}^\infty\delta_{G,k}=O(t^{-1/2})$. Since $z_{k,G}-z_G^*=2\delta_{G,k}z_G^*+O(q^k)$, this proves \eqref{signedtail}.
\end{proof}

\subsection{Completing the Proof of Theorem~\ref{sharpalt}}
\begin{proof}[Proof of Theorem~\ref{sharpalt}]
Suppose $2(a+b)\min\{a,b\}\ge1$. Appendices~\ref{alt} and~\ref{rate} establish linear convergence to a single strictly complementary equilibrium whenever $r<r_*$, and convergence to a single equilibrium whenever $r=r_*$. Proposition~\ref{endpointprop} gives strict complementarity and the upper rate at equality. Proposition~\ref{slowalt} proves that rate is sharp. Proposition~\ref{abovealt} establishes that convergence cannot be guaranteed above equality. Consequently, $r_*=2/\sqrt{(1+2a)(1+2b)}$ is the exact universal learning-rate threshold under the stated prediction-strength condition.
\end{proof}
Propositions~\ref{slowalt} and~\ref{abovealt} hold more generally whenever $a+b>0$. Thus, even outside the region covered by Theorem~\ref{sharpalt}, $r<r_*$ remains necessary for universal linear convergence.

\section{Necessary Learning-Rate Conditions for Simultaneous OMWU}\label{obstruction}
Write $s=\lambda_X+\lambda_Y$ and $r=\sqrt{\eta_X\eta_Y}$. We now investigate the largest learning rates for which simultaneous OMWU can guarantee linear convergence in every finite two-player zero-sum matrix game.
\begin{mainprop}[Learning-rate restrictions for standard simultaneous OMWU]\label{stdnecessary}
Suppose $\lambda_X=\lambda_Y=1$ and the players update simultaneously.
\begin{enumerate}
\item If $r=1/\sqrt3$, there exists a game for which $\Gap(z_t)=\Theta(t^{-1/2})$.
\item If $r>1/\sqrt3$, there exists a $2\times2$ game for which $\inf_{t\ge0}\Gap(z_t)>0$.
\end{enumerate}
\end{mainprop}

\begin{mainprop}[Necessary learning-rate condition]\label{necessary}
Suppose that $s>1$ and define
\[
R_0=\left(\frac{2(s-1)}{\lambda_X^2+\lambda_Y^2+s\sqrt{(\lambda_X-\lambda_Y)^2+4\lambda_X^2\lambda_Y^2}}\right)^{1/2}.
\]
Under simultaneous updates, the following statements hold.
\begin{enumerate}
\item If $r=R_0$, there exists a game for which $\Gap(z_t)=\Theta(t^{-1/2})$.
\item If $r>R_0$, there exists a $2\times2$ game for which $\inf_{t\ge0}\Gap(z_t)>0$.
\end{enumerate}
Both statements hold under repeated uniform initialization.
\end{mainprop}

For $\lambda_X=\lambda_Y=1$, the threshold is $R_0=1/\sqrt3$, so Proposition~\ref{necessary} implies Proposition~\ref{stdnecessary}. Write $a=\lambda_X$ and $b=\lambda_Y$ as before. To prove Proposition~\ref{necessary}, we construct a game exhibiting polynomial convergence at $r=R_0$ and a $2\times2$ game exhibiting nonconvergence for every $r>R_0$.

The analysis shares the main ideas of the alternating counterexamples in Appendix~\ref{lower}. Under alternating updates the critical eigenvalue is $-1$. Simultaneous updates acquire a complex conjugate pair of eigenvalues on the unit circle. We therefore examine how the nonlinear update changes the magnitude of the corresponding two-dimensional component.

\subsection{The Linear Stability Threshold}
Recall from Lemma~\ref{linear} that the characteristic polynomial associated with a positive singular value of the supported game under simultaneous updates is
\begin{equation}\label{simpoly}
 P_0(\zeta,\tau)=\zeta^2(\zeta-1)^2+\tau^2((1+a)\zeta-a)((1+b)\zeta-b),
\end{equation}
where $\tau=r\sigma$.
\begin{mainlemma}[Linear stability of simultaneous OMWU]\label{simstable}
Suppose $a+b>1$ and $\tau>0$. Every root of $P_0(\cdot,\tau)$ has modulus strictly smaller than one if and only if $0<\tau<R_0$. At $\tau=R_0$, precisely one complex conjugate pair of simple roots lies on the unit circle, and the remaining roots have modulus strictly smaller than one. For every $\tau>R_0$, at least one root has modulus strictly greater than one.
\end{mainlemma}
\begin{proof}
For sufficiently small positive $\tau$, the two roots approaching one satisfy $\zeta=1\pm i\tau-s\tau^2/2+O(\tau^3)$, by substituting $\zeta=1+\tau w$ as in Lemma~\ref{altstable}. Consequently, $|\zeta|^2=1-(s-1)\tau^2+O(\tau^3)<1$. The remaining two roots approach zero.

To determine when a root can reach the unit circle, write $\zeta=e^{i\theta}$, $x=\cos\theta$, and $c=ab$. Since $P_0(1,\tau)=\tau^2>0$ and $P_0(-1,\tau)=4+\tau^2(1+2a)(1+2b)>0$, neither real point on the unit circle is a root. Dividing \eqref{simpoly} by $\zeta^3$ and taking imaginary parts gives
\[
 -\tau^2\sin\theta\left[1-s+(1-x)(2s-4cx)\right]=0.
\]
Thus, a nonreal unit root must satisfy
\begin{equation}\label{simangle}
 B(x):=1-s+(1-x)(2s-4cx)=0.
\end{equation}
We have $B(0)=1+s>0$ and $B(1)=1-s<0$. Moreover, $B$ is convex and strictly positive for $x\le0$. Consequently, there is exactly one solution in $(-1,1)$, and it belongs to $(0,1)$. Taking real parts after division by $\zeta^3$ and using \eqref{simangle} gives
\begin{equation}\label{simradius}
 \tau^2=\frac{2(1-x)}{s+2c(1-x)}.
\end{equation}
Solving \eqref{simangle} yields
\[
 \frac{s-1}{1-x}=s-2c+\sqrt{(a-b)^2+4c^2}.
\]
Substitution into \eqref{simradius} gives $\tau^2=2(s-1)/(s^2-2c+s\sqrt{(a-b)^2+4c^2})=R_0^2$. Thus $R_0$ is the only positive parameter value at which a root can reach the unit circle.

To verify that the roots cross the unit circle, define $Q(\zeta,\tau)=P_0(\zeta,\tau)/\zeta^3$. At the unit root $\zeta=e^{i\theta}$ with positive imaginary part, write $Q_\theta$ for the angular derivative of $Q(e^{i\theta},R_0)$. Then
\[
 \operatorname{Im}Q_\theta=R_0^2\sin^2\theta\,B'(x)<0,\qquad
 Q_\tau(\zeta,R_0)=2R_0\big(s+2c(1-x)\big)>0.
\]
Here $B'(x)<0$ since $B$ crosses zero from positive to negative values. In particular, $Q_\zeta\ne0$, so the unit root is simple. Its smooth continuation $\zeta(\tau)$ satisfies
\begin{equation}\label{crossing}
 \alpha:=\left.\frac{d}{d\tau}|\zeta(\tau)|\right|_{\tau=R_0}
 =\operatorname{Re}\left(-i\frac{Q_\tau}{Q_\theta}\right)>0.
\end{equation}
Hence the conjugate pair crosses from inside to outside the unit circle as $\tau$ increases through $R_0$. Since no other unit-circle crossings are possible, the result follows by continuity of the roots.
\end{proof}

For standard simultaneous OMWU, substituting $a=b=1$ gives $R_0=1/\sqrt3$. The linear stability threshold is therefore strictly larger than the sufficient learning rate of $1/2$ established in Theorem~\ref{standard}.

\subsection{Constructing the Counterexamples}
Fix the prescribed learning rates and write $r=\sqrt{\eta_X\eta_Y}$. For a sufficiently small parameter $\mu\ge0$, define $\tau=R_0+\mu$, $\gamma=\tau/r$, and $\varepsilon=\mu^2$. Consider
\begin{equation}\label{simgame}
 A_{ij}=\gamma(i-\varepsilon)j,\qquad i,j\in\{-1,1\}.
\end{equation}
At equality, we take $r=R_0$ and $\mu=0$, recovering unscaled matching pennies. We will duplicate certain actions to obtain a non-equilibrium uniform initialization, as in Appendix~\ref{lower}. Above equality, take $r>R_0$ and choose $\mu>0$ sufficiently small that $\gamma(1+\varepsilon)\le1$. This ensures all payoffs belong to $[-1,1]$.

The equilibrium signed means are $(\varepsilon,0)$. Let $u,v$ denote the half log odds and define the effective learning rates $H=\gamma\eta_X$ and $h=\gamma\eta_Y$. We center the coordinates at equilibrium and rescale them according to the learning rates,
\[
 X=\frac{u-\operatorname{atanh}\varepsilon}{\sqrt H},\qquad Y=\frac{v}{\sqrt h}.
\]
For the history $W=(X,Y,X_-,Y_-)^\top$, the simultaneous OMWU update becomes
\begin{equation}\label{simmap}
\begin{aligned}
 X'&=X-\tau\big((1+a)\psi_Y(Y)-a\psi_Y(Y_-)\big),\\
 Y'&=Y+\tau\big((1+b)\psi_X(X)-b\psi_X(X_-)\big),
\end{aligned}
\end{equation}
where
\[
 \psi_X(t)=\frac{\tanh(\sqrt H\,t+\operatorname{atanh}\varepsilon)-\varepsilon}{\sqrt H},
 \qquad \psi_Y(t)=\frac{\tanh(\sqrt h\,t)}{\sqrt h}.
\]
The remaining coordinates are obtained by copying the current coordinates into memory. Replacing both responses in \eqref{simmap} with the identity gives the linear map
\begin{equation}\label{simmatrix}
 L(\tau)=\begin{pmatrix}
 1&-\tau(1+a)&0&\tau a\\
 \tau(1+b)&1&-\tau b&0\\
 1&0&0&0\\
 0&1&0&0
 \end{pmatrix}.
\end{equation}
Its characteristic polynomial is \eqref{simpoly}. The two response functions satisfy
\begin{equation}\label{simresponse}
 \psi_i(t)=t-d_it^3+O\left(|t|^5+\mu^4|t|+\mu^2t^2\right),
 \qquad d_X=H/3,\quad d_Y=h/3.
\end{equation}
For the shifted response, the additional error terms follow by integrating the difference between the derivatives of the shifted and unshifted hyperbolic tangents, as in Proposition~\ref{abovealt}. The effective steps remain in a compact subset of $(0,\infty)$ as $\mu\to0$.

\subsection{The Critical Component}
Let $\zeta=e^{i\theta}$ be the unit root of Lemma~\ref{simstable} with positive imaginary part. Recall that $0<\theta<\pi/2$. Since this root is simple, we can choose smoothly varying right and left eigenvectors $v_\tau,\ell_\tau$ associated with its continuation $\zeta(\tau)$, normalized so that $\ell_\tau v_\tau=1$. The left eigenvector is a complex row and satisfies $\ell_\tau\overline{v_\tau}=0$. Defining $Z=\ell_\tau W$, every real history admits the decomposition
\begin{equation}\label{simdecomp}
 W=Zv_\tau+\overline Z\,\overline{v_\tau}+D,\qquad \ell_\tau D=0.
\end{equation}
The complex scalar $Z$ represents the two-dimensional component associated with the critical conjugate pair. Under the linear map, $Z'=\zeta(\tau)Z$. At equality $|\zeta|=1$, so the linear map rotates this component without changing its magnitude.

By Lemma~\ref{simstable}, the other eigenvalues lie strictly inside the unit circle at $\tau=R_0$. Choose a norm contracting the complementary subspace at $R_0$ as in Proposition~\ref{stable} and extend it to the ambient space. By continuity of the subspace, for some $\rho<1$ and all sufficiently small $\mu$ we have $\|L(\tau)D\|\le\rho\|D\|$.

\subsection{The Cubic Change in Radius}
The leading nonlinear change in radius can be expressed using the derivative of the critical eigenvalue obtained in Lemma~\ref{simstable}. This avoids directly computing all entries of the left and right eigenvectors.

\begin{mainlemma}[Cubic coefficient for simultaneous updates]\label{simcubic}
There exists a local coordinate $z=Z+O(|Z|^3)$ such that, writing $w=|z|$, the update satisfies
\begin{equation}\label{simradial}
 w'=w(1+\alpha\mu-\beta w^2)+O\big((\delta+\mu+w^2)(\mu+w^2)w\big)
\end{equation}
whenever $\|D\|\le\delta w$, where $\alpha>0$ is defined in \eqref{crossing} and
\begin{equation}\label{simbeta}
 \beta=\frac{3R_0}{2}\alpha\sum_{i=X,Y}d_i(0)|v_{*,i}|^2>0.
\end{equation}
Here $v_*=v_{R_0}$, $v_{*,i}$ denotes its current coordinate for player $i$, and $d_i(0)$ denotes the corresponding coefficient evaluated at $\mu=0$. Moreover,
\begin{equation}\label{simstablepart}
 \|D'\|\le\rho\|D\|+C(\mu w+w^3).
\end{equation}
\end{mainlemma}
\begin{proof}
First consider the cubic terms at $\mu=0$ and $D=0$. Let $B_i$ denote the derivative of the linear map with respect to a scalar multiplier $g$ applied to player $i$'s response, evaluated at $g=1$ and $\tau=R_0$. The multiplier applies to both the current and preceding response of that player. Multiplying either response by $g$ introduces a factor of $g$ in the second term of the characteristic polynomial, giving $P_0(\zeta,R_0\sqrt g)$. Differentiating the eigenvalue equation and multiplying by the left eigenvector $\ell_*=\ell_{R_0}$ gives
\begin{equation}\label{eigder}
 \ell_*B_iv_*=\frac{R_0}{2}\zeta'(R_0).
\end{equation}
By \eqref{simdecomp}, a current coordinate on the critical subspace has the form $Zv_{*,i}+\overline Z\,\overline{v_{*,i}}$. In its cube, the coefficient of $Z^2\overline Z$ is $3|v_{*,i}|^2v_{*,i}$. The preceding eigenvector coordinate equals the current coordinate divided by $\zeta$. Since $|\zeta|=1$, their magnitudes agree. Thus the coefficient of $Z^2\overline Z$ in the update of $Z$ is
\[
 C_{21}=-3\sum_{i=X,Y}d_i(0)|v_{*,i}|^2\ell_*B_iv_*
 =-\frac{3R_0}{2}\zeta'(R_0)\sum_{i=X,Y}d_i(0)|v_{*,i}|^2.
\]
Since $\operatorname{Re}(\overline\zeta\zeta'(R_0))=\alpha$, the quantity $-\operatorname{Re}(\overline\zeta C_{21})$ is precisely the positive coefficient $\beta$ in \eqref{simbeta}.

\emph{Removing the remaining cubic terms.}
Write the cubic terms as $\sum_{p+q=3}C_{pq}Z^p\overline Z^q$ and define
\begin{equation}\label{cubicchange}
 z=Z+\sum_{\substack{p+q=3\\(p,q)\ne(2,1)}}
 \frac{C_{pq}}{\zeta-\zeta^p\overline\zeta^q}Z^p\overline Z^q.
\end{equation}
The denominators are nonzero because $0<\theta<\pi/2$ implies $\zeta^2,\zeta^4\ne1$. The transformation has identity derivative at the origin. Substituting the linear update into its cubic correction cancels all cubic terms except $C_{21}z^2\overline z$ at $\mu=0$ on the critical subspace.

For sufficiently small $\mu$ and $\|D\|\le\delta|z|$, the transformed update satisfies
\begin{equation}\label{simexp}
 z'=\zeta(\tau)z+C_{21}z^2\overline z+
 O\big((\mu+\delta)|z|^3+|z|^5+\mu^4|z|+\mu^2|z|^2\big).
\end{equation}
Smooth dependence of the cubic coefficients on $\mu$ contributes $O(\mu|z|^3)$, and cubic terms involving $D$ contribute $O(\delta|z|^3)$. Inserting an unshifted cubic error into a cubic monomial contributes $O(|z|^5)$. The remaining errors follow from \eqref{simresponse}. Similarly,
\[
 \|D'\|\le\rho\|D\|+C\left(|z|^3+\mu^4|z|+\mu^2|z|^2\right).
\]
Using $|\zeta(\tau)|=1+\alpha\mu+O(\mu^2)$ and taking the modulus of \eqref{simexp} for $w>0$ gives
\[
 \frac{w'}w=1+\alpha\mu-\beta w^2+O\big(\mu^2+(\mu+\delta)w^2+w^4\big).
\]
This proves \eqref{simradial} and \eqref{simstablepart}.
\end{proof}
Although the critical component rotates under simultaneous updates, its magnitude exhibits the same leading-order behavior as the critical component of alternating OMWU in Appendix~\ref{lower}.

\subsection{Relating the Critical Component to the Nash Gap}
We must verify that the critical component cannot be concentrated entirely in the preceding strategies. At $\mu=0$, the eigenvector equations give
\begin{equation}\label{simratio}
 \frac{v_{*,Y}}{v_{*,X}}=R_0\left(\frac1{\zeta-1}+\frac b\zeta\right).
\end{equation}
Since $0<\theta<\pi/2$, the right-hand side has strictly negative imaginary part. Consequently, the real-linear map $Z\mapsto2\operatorname{Re}(Z(v_{*,X},v_{*,Y})^\top)$ is invertible. Either current coordinate may vanish at particular phases of the rotation, but both cannot vanish simultaneously on the nonzero critical subspace. By continuity, for sufficiently small $\mu,\delta,w$, there exist $c,C>0$ such that
\begin{equation}\label{currentradius}
 cw\le\sqrt{X^2+Y^2}\le Cw
\end{equation}
whenever $\|D\|\le\delta w$. The gap of the matrix in \eqref{simgame} is
\[
 \Gap(z_t)=\gamma\big(|\tanh u_t-\varepsilon|+|\tanh v_t|+\varepsilon\tanh v_t\big).
\]
Since the response derivatives remain positive near equilibrium and $\varepsilon$ is small, \eqref{currentradius} implies
\begin{equation}\label{gapradius}
 c'w_t\le\Gap(z_t)\le C'w_t
\end{equation}
for some $c',C'>0$.

\subsection{Polynomial Convergence at Equality}
Take $r=R_0$ and $\mu=0$, so $\gamma=1$ and $\varepsilon=0$. As in Appendix~\ref{lower}, use $k+1$ copies of the positive row action and $k$ copies of the negative row action. Keep one column of each sign. After aggregating identical actions, repeated uniform initialization gives
\begin{equation}\label{simdup}
 W_0=\xi e,\qquad e=(1,0,1,0)^\top,\qquad \xi=\frac{\log(1+1/k)}{2\sqrt H}.
\end{equation}
The left eigenvector equations imply
\begin{equation}\label{siminit}
 \ell_*e=\frac{R_0(\ell_*)_Y}{\zeta-1}\ne0.
\end{equation}
Indeed, $L(R_0)e=e+(0,R_0,0,0)^\top$, and $(\ell_*)_Y=0$ would force every coordinate of $\ell_*$ to vanish. Thus the critical component of $L(R_0)^ne$ has fixed positive magnitude while its remaining component decays exponentially. For sufficiently large $k$, the finite-iteration argument following Lemma~\ref{radial} ensures that the nonlinear trajectory enters the required region.

Applying Lemma~\ref{radial} with $\mu=0$ gives $\sqrt t\,w_t\to1/\sqrt{2\beta}$. Combining this with \eqref{gapradius} establishes
\begin{equation}\label{simslow}
 \Gap(z_t)=\Theta(t^{-1/2}).
\end{equation}
Here the critical component rotates, so the relationship between the radius and the Nash gap may vary throughout the trajectory. The two-sided estimate in \eqref{gapradius} suffices to establish the claimed rate.

\subsection{Nonconvergence Above the Threshold}
Suppose $r>R_0$. Use the $2\times2$ game in \eqref{simgame}, choosing $\mu>0$ sufficiently small. With one action of each sign for each player, repeated uniform initialization gives $W_0=\xi e$ with $\xi=-\operatorname{atanh}(\mu^2)/\sqrt H$. In particular, $|\xi|=\Theta(\mu^2)$. Equation \eqref{siminit} again establishes that the initial direction has a nonzero critical component.

By the finite-iteration argument following Lemma~\ref{radial}, there exists a fixed iteration $n$ at which the trajectory enters the required region with $w_n=\Theta(\mu^2)$. For sufficiently small $\mu>0$, we have $0<w_n\le K\sqrt\mu$. Applying Lemmas~\ref{radial} and~\ref{simcubic} gives
\[
 w_t\ge\min\left\{w_n,\sqrt{\frac{\alpha\mu}{4\beta}}\right\}>0
 \qquad(t\ge n).
\]
By \eqref{gapradius}, $\inf_{t\ge n}\Gap(z_t)>0$.

It remains to ensure that none of the finitely many preceding iterates is an equilibrium. For each $j<n$, consider $f_j(\mu)=\tanh u_j(\mu)-\mu^2$. The original finite sequence of log-odds updates from uniform initialization makes $f_j$ real analytic in $\mu$. At the analytically extended parameter value $\mu=-R_0$, the payoff multiplier satisfies $\gamma=0$, so every iterate remains uniform and $f_j(-R_0)=-R_0^2\ne0$. Hence each $f_j$ has isolated zeros. Choosing $\mu>0$ sufficiently small avoids the zeros of all finitely many functions simultaneously. The corresponding initial gaps are strictly positive, so
\begin{equation}\label{simfail}
 \inf_{t\ge0}\Gap(z_t)>0.
\end{equation}
This completes the proof of Proposition~\ref{necessary}.

Taking $a=b=1$ in Proposition~\ref{necessary} proves Proposition~\ref{stdnecessary}. Table~\ref{tab:standard} compares this result with Theorems~\ref{standard} and~\ref{sharpalt}.
\begin{table}[htbp]
\caption{Universal learning-rate guarantees for standard OMWU with a common learning rate. All negative examples use repeated uniform initialization.}
\label{tab:standard}
\centering
\begin{tabular}{@{}lll@{}}
\toprule
Learning rate & Simultaneous & Alternating\\\midrule
$0<\eta\le1/2$ & Linear & Linear\\
$1/2<\eta<1/\sqrt3$ & Open & Linear\\
$\eta=1/\sqrt3$ & Polynomial example & Linear\\
$1/\sqrt3<\eta<2/3$ & Failure possible & Linear\\
$\eta=2/3$ & Failure possible & Sharp $O(t^{-1/2})$ rate\\
$\eta>2/3$ & Failure possible & Failure possible\\\bottomrule
\end{tabular}
\Description{Simultaneous updates admit a polynomial example at one over the square root of three. Alternating updates converge linearly up to but excluding two thirds.}
\end{table}

\section{Equilibrium Selection in Matrix Games}\label{selectionappendix}
Recall the weighted divergence $D(z\Vert z_t)=\eta_X^{-1}\KL(x\Vert x_t)+\eta_Y^{-1}\KL(y\Vert y_t)$ from Section~\ref{overview}. When a fully mixed equilibrium exists, the limiting equilibrium can be characterized explicitly.

\begin{maincor}[Equilibrium selection]\label{selection}
Suppose that the game admits a fully mixed Nash equilibrium. Under any of the matrix-game convergence guarantees established in this paper, the limiting equilibrium is the unique solution to
\[
 \underset{(x,y)\in\mathcal Z}{\operatorname{minimize}}\quad
 \frac{\KL(x\Vert x_0)}{\eta_X}+\frac{\KL(y\Vert y_0)}{\eta_Y}.
\]
In particular, under uniform initialization and equal learning rates, $(x^*,y^*)$ uniquely maximizes $H(x)+H(y)$ over $\mathcal Z$, where $H$ denotes Shannon entropy.
\end{maincor}
Consequently, whenever a fully mixed equilibrium exists, changing the prediction strengths or update order preserves the limiting equilibrium, provided that the initialization and learning rates remain fixed and the corresponding convergence guarantees apply.

\begin{proof}[Proof of Corollary~\ref{selection}]
By the support characterization in Appendix~\ref{point}, the limiting equilibrium $z^*=(x^*,y^*)$ is fully mixed. Let $z=(x,y)$ be any Nash equilibrium. Since every action is supported by some equilibrium, every optimal opponent strategy gives each action the game value. Consequently,
\begin{equation}\label{mainnull}
 A(y-y^*)=0,\qquad A^\top(x-x^*)=0.
\end{equation}
Taking the inner product of the row player's logarithmic update with $x-x^*$ gives
\[
 \frac1{\eta_X}\langle x-x^*,\log x_{t+1}-\log x_t\rangle
 =-(x-x^*)^\top A\big(y_t+\lambda_X(y_t-y_{t-1})\big)=0.
\]
Similarly, under either update order, $\langle y-y^*,\log y_{t+1}-\log y_t\rangle=0$. Hence $D(z\Vert z_t)-D(z^*\Vert z_t)$ remains constant throughout the trajectory. Taking $t\to\infty$ yields
\begin{equation}\label{mainpyth}
 \boxed{D(z\Vert z_0)=D(z\Vert z^*)+D(z^*\Vert z_0).}
\end{equation}
Since $D(z\Vert z^*)\ge0$ with equality precisely when $z=z^*$, the limiting equilibrium uniquely minimizes $D(z\Vert z_0)$ over $\mathcal Z$. Under uniform initialization and equal learning rates, $D(z\Vert z_0)=(\log m+\log n-H(x)-H(y))/\eta$, so the limit maximizes the sum of the players' entropies.
\end{proof}

\section{Extension to Extensive-Form Games}\label{efg}
We now prove Theorem~\ref{efgth} for KOMWU in its equivalent sequence-form formulation as optimistic mirror descent with unit-weight dilated entropy \citep{komwu,bai,dilent}. With corresponding initializations and the update conventions below, the realization plans are exactly those induced by normal-form OMWU. This correspondence transfers our matrix-game guarantees to realization plans. To establish linear convergence of behavioral strategies even when the player's own probability of reaching an information set vanishes, we analyze the local action weights before normalization. This also identifies precisely which actions retain positive probability.

\subsection{Optimistic Mirror Descent with Dilated Entropy}
Consider a finite two-player zero-sum extensive-form game with perfect recall and terminal payoffs in $[-1,1]$. Let $\mathcal X$ and $\mathcal Y$ be the sequence-form strategy spaces and $A$ the sequence-form payoff matrix incorporating chance probabilities. The saddle-point problem is
\begin{equation}
 \min_{x\in\mathcal X}\max_{y\in\mathcal Y}x^\top Ay.
\end{equation}
Fix one player. Perfect recall gives each information set $I$ a unique preceding own sequence $\sigma(I)$, possibly the empty sequence $\emptyset$. Each action $a$ at $I$ extends it to $Ia$. A realization plan $x$ satisfies
\begin{equation}
 x_\emptyset=1,\qquad \sum_a x_{Ia}=x_{\sigma(I)},\qquad x_{Ia}\ge0.
\end{equation}
Write $p^x_{Ia}=x_{Ia}/x_{\sigma(I)}$ when the denominator is positive. At a zero parent any local distribution represents the same plan. For a positive current plan $x$ and any feasible $u$, let
\begin{equation}
 D_{\rm dil}(u\Vert x)=\sum_I u_{\sigma(I)}\KL(p^u_I\Vert p^x_I).
\end{equation}
Terms with $u_{\sigma(I)}=0$ are zero. For the analysis in this appendix, we use costs, defined as the negatives of the utilities in Section~\ref{pre}. The update minimizes predicted cost plus the dilated KL divergence divided by the learning rate, or equivalently maximizes predicted utility minus that term. Given a predicted cost vector $g_t^X$, player $X$ performs the update
\begin{equation}
 x_{t+1}=\underset{u\in\mathcal X}{\arg\min}\left\{\eta_X\langle g_t^X,u\rangle+D_{\rm dil}(u\Vert x_t)\right\}.
\end{equation}
Player $Y$ performs the analogous update over $\mathcal Y$. Under this convention, the predicted cost vectors are
\begin{equation}
\begin{aligned}
g_t^X&=A\big(y_t+\lambda_X(y_t-y_{t-1})\big),\\
g_t^Y&=-A^\top\big(x_{t+\chi}+\lambda_Y(x_{t+\chi}-x_{t-1+\chi})\big),
\end{aligned}
\end{equation}
where $\chi=0$ denotes simultaneous updates and $\chi=1$ denotes alternating updates with $X$ updating first. We omit the constant empty-sequence coordinate in the minimization. All initial local probabilities are positive. The update optimizes over the entire realization plan. Our results therefore do not directly apply to independent multiplicative weights updates at each information set using raw counterfactual values.

\subsection{Equivalence with OMWU}
Let $\Omega$ be the set of complete assignments of actions. Let $\omega\in\Omega$ assign one action $\omega_I$ to every information set of the player. Its deterministic plan $w(\omega)$ has $w_\emptyset=1$ and $w_{Ia}=w_{\sigma(I)}\mathbf1_{\{\omega_I=a\}}$. Call $I$ active if $w_{\sigma(I)}=1$. This depends only on earlier own choices. Distinct assignments can give the same plan. Let $V$ have columns $w(\omega)$, retaining all copies. Independent draws from $p^u_I$ give $\mathbb E w=u$ by induction, so $V$ maps the probability simplex onto the feasible plans.

Start with independent draws from $p^0_I=p^{x_0}_I$ and denote their law by $\pi_0$. For a vector $C$ on nonempty sequences, multiply $\pi_0(\omega)$ by $\exp(-\langle C,w(\omega)\rangle)$ and normalize to obtain $\pi_C$. 
\begin{mainlemma}[Equivalence of the updates]\label{efgequiv}
Define recursively from the leaves
\begin{equation}
 R_{Ia}(C)=p^0_{Ia}e^{-C_{Ia}}\!\!\prod_{J:\,\sigma(J)=Ia}\!\! Z_J(C),
 \qquad Z_I(C)=\sum_a R_{Ia}(C),\qquad
 p^C_{Ia}=\frac{R_{Ia}(C)}{Z_I(C)} .
\end{equation}
Write $Z(C)=\prod_{I:\,\sigma(I)=\emptyset} Z_I(C)$. Then $x(C)=V\pi_C$ is the realization plan induced by $p^C$. Moreover, for every cost vector $g$ and learning rate $\eta>0$,
\begin{equation}
 x(C+\eta g)=\underset{u\in\mathcal X}{\arg\min}\left\{\eta\langle g,u\rangle+D_{\rm dil}(u\Vert x(C))\right\}.
\end{equation}
\end{mainlemma}
\begin{proof}
For every assignment,
\begin{equation}
 \prod_{I\ {\rm active}}\frac{p^C_{I,\omega_I}}{p^0_{I,\omega_I}}
   =\frac{\exp(-\langle C,w(\omega)\rangle)}{Z(C)}.
\end{equation}
Indeed, every active nonroot factor $Z_J$ cancels against the factor supplied by its parent action. Multiplying the left side by $\pi_0$ gives the law obtained by sampling in ancestor order from $p^C_I$ at active sets and $p^0_I$ elsewhere. This law sums to one. Hence it equals $\pi_C$, and $x(C)=V\pi_C$ is precisely the realization plan of $p^C$.

Take the log of the identity at $C$ minus its log at $C'$, and average under independent draws from $p^u$ for an arbitrary feasible $u$. Since the probability of each active action $Ia$ is $u_{Ia}$, this gives
\begin{equation}
 D_{\rm dil}(u\Vert x(C'))-D_{\rm dil}(u\Vert x(C))
 =\langle C'-C,u\rangle+\log\frac{Z(C')}{Z(C)} .
\end{equation}
For $C'=C+\eta g$ the mirror objective therefore differs from $D_{\rm dil}(u\Vert x(C'))$ by a constant. Its unique minimizer is $x(C')$, since equality to zero forces the local distributions to agree successively from the roots. 
\end{proof}
Starting at $C=0$ and adding the predicted costs times $\eta$ thus gives exactly the expectations of the OMWU iterates on assignments.

\subsection{Convergence of the Realization Plans}
The matrix on assignments is $V_X^\top A V_Y$. Its entries are expected terminal payoffs in $[-1,1]$. At $y=V_Y\pi_Y$ the row cost is $V_X^\top Ay$, and at $\widetilde x=V_X\widetilde\pi_X$ the column cost is $-V_Y^\top A^\top\widetilde x$. Thus both observation orders and the linear predictions agree under the maps $V_X,V_Y$. If a different positive previous profile is used, lift it by independent draws as well.

For $x=V_X\pi_X$, $y=V_Y\pi_Y$ and $B=V_X^\top A V_Y$, surjectivity gives
\begin{equation}
\begin{aligned}
\Gap_B(\pi_X,\pi_Y)
&=\max_{\nu_Y}\pi_X^\top B\nu_Y-\min_{\nu_X}\nu_X^\top B\pi_Y\\
&=\max_{v\in\mathcal Y}x^\top Av-\min_{u\in\mathcal X}u^\top Ay=\Gap_A(x,y).
\end{aligned}
\end{equation}
Thus the matrix Nash set maps onto the sequence-form Nash set. A linear map sends relative interior to relative interior of the image. Thus, whenever the matrix iterates converge linearly to a relative-interior equilibrium, the realization plans do as well, and the gap converges linearly to zero. 
In particular, the sequence-form formulation of standard simultaneous KOMWU converges linearly whenever $r=\sqrt{\eta_X\eta_Y}\le1/2$. For sufficiently small positive learning rates, convergence is guaranteed in every game precisely when
\begin{equation}
\begin{array}{ll}
\lambda_X+\lambda_Y>1 & \text{under simultaneous updates},\\
\lambda_X+\lambda_Y>0 & \text{under alternating updates}.
\end{array}
\end{equation}
All sufficient learning-rate conditions in Theorem~\ref{cut} transfer in the same way. None of these learning-rate conditions depends on the size or depth of the game.

Conversely, a matrix game embeds with one decision per player and the first action hidden from the second. Each assignment is then a single action, so the negative examples retain their uniform starts. This proves both directions of the prediction thresholds.

\subsection{Convergence of the Behavioral Strategies}\label{continuation}
The deterministic plan $w(\omega)$ records whether $\omega$ prescribes every action in a given sequence. Thus $x(C)=V\pi_C$ gives \eqref{mainlocalratio} directly. The events $E$ and $F$ there are nonempty by perfect recall, and both have positive probability at every finite time.

Let $g^\infty$ be the cost vector (the negative of the utility vector) against the limiting opponent plan. For a nonempty set $E$ of assignments write $d_E=\min_{\omega\in E}\langle g^\infty,w(\omega)\rangle$. For the events in \eqref{mainlocalratio}, $d_F-d_E$ is the extra minimum cost, or equivalently the utility shortfall, of requiring $a$ at $I$. Indeed, after fixing the preceding sequence, choices outside the subtree of $I$ can be optimized identically in both problems. The remaining costs add across successor information sets, so the difference is exactly the excess over the minimum continuation cost at $I$.

\begin{mainlemma}[Asymptotic behavioral strategies]\label{efglocal}
In the regimes of linear convergence, at every information set the local action probabilities satisfy
\begin{equation}\label{mainlocalasymptotic}
 p_{Ia,t}=e^{-t\eta(d_F-d_E)}\big(c_{Ia}+O(\rho^t)\big),
\end{equation}
for constants $c_{Ia}>0$ and $\rho\in(0,1)$. At equality in Theorem~\ref{sharpalt} it holds with error $O(t^{-1/2})$ inside the parentheses.
\end{mainlemma}
\begin{proof}
Write $e_t=q^t$ for some $q\in(0,1)$ in the regimes of linear convergence and $e_t=t^{-1/2}$ at the alternating threshold. In both cases
\[
 C_t=\eta\sum_{k=0}^{t-1}g_k=t\eta g^\infty+c+O(e_t)
\]
for a fixed vector $c$. Indeed, the series of deviations of the opponent's realization plans has tail $O(e_t)$, by geometric summation or by applying the realization map to \eqref{signedtail}. Shifting the starting index by one preserves this estimate. The predicted costs are fixed linear combinations of these plans at the current and adjacent iterations, with coefficients on the ordinary costs summing to one. This proves the expansion for either update order.

Factor the smallest limiting cost out of the unnormalized weights on $E$. This gives
\[
 \sum_{\omega\in E}\pi_0(\omega)e^{-\langle C_t,w(\omega)\rangle}
 =e^{-t\eta d_E}\big(H_E+O(e_t)\big),\qquad
 H_E=\sum_{\substack{\omega\in E\\ \langle g^\infty,w(\omega)\rangle=d_E}}
 \pi_0(\omega)e^{-\langle c,w(\omega)\rangle}>0.
\]
Each minimizing term incurs error $O(e_t)$ after factoring, and each remaining term decreases exponentially because its excess cost is positive. There are finitely many assignments, so we may increase $q<1$ to cover all these rates. Applying the same argument to $F$ and dividing cancels the common normalization, giving $c_{Ia}=H_F/H_E>0$.
\end{proof}
Thus even when the player's own reach vanishes, a local action has positive limiting probability exactly when $d_F=d_E$. Actions with strictly lower optimal continuation utility vanish exponentially in both regimes. These utilities include opponent and chance reach factors and do not specify beliefs at unreached information sets. This completes the proof of Theorem~\ref{efgth}.

\subsection{Convergence at the Alternating Learning-Rate Threshold}
\begin{maincor}[Extensive-form convergence at equality]\label{efgendpoint}
Under the hypotheses of Theorem~\ref{efgth} and the prediction-strength condition of Theorem~\ref{sharpalt}, suppose alternating updates use $\sqrt{\eta_X\eta_Y}=r_*$. Then the realization plans and behavioral strategies converge to their limits, and the Nash gap converges to zero, with rate $O(t^{-1/2})$. The limiting realization plans belong to the relative interior of the equilibrium set.
\end{maincor}
\begin{proof}
Proposition~\ref{endpointprop} and the linear realization maps give convergence of the plans to a relative-interior equilibrium and decay of the Nash gap at rate $O(t^{-1/2})$. Its signed tail estimate \eqref{signedtail} gives the corresponding rate for the behavioral strategies by Lemma~\ref{efglocal}. The matrix-game embedding also preserves the slow endpoint example.
\end{proof}

\subsection{Equilibrium Selection}
\begin{maincor}[Equilibrium selection in extensive-form games]\label{efgselection}
If a strictly positive equilibrium plan pair exists, the limit in Theorem~\ref{efgth} or Corollary~\ref{efgendpoint} uniquely minimizes $\sum_{i=X,Y}\eta_i^{-1}D_{\rm dil}(u_i\Vert x_{i,0})$ over equilibrium plans $u$, where $x_{i,0}$ is player $i$'s initial plan.
\end{maincor}
\begin{proof}
Independent draws lift a positive equilibrium to a fully mixed equilibrium on assignments. For a plan $u$, let $\nu_u$ sample from $p_I^u$ at active sets and $p_I^0$ elsewhere. Any lift $\nu$ of $u$ assigns probability $u_{Ia}$ to choosing $a$ at an active $I$, so $\nu$ is supported on the support of $\nu_u$. Averaging $\log(\nu_u/\pi_0)$ under $\nu$ gives
\[
 \KL(\nu\Vert\pi_0)=\KL(\nu\Vert\nu_u)+D_{\rm dil}(u\Vert x_0).
\]
Thus $\nu_u$ minimizes KL over lifts. Every lift of an equilibrium is a matrix equilibrium, so the claim follows from Corollary~\ref{selection}.
\end{proof}
With fixed initialization and learning rates, all covered prediction strengths and update orders therefore select the same limiting realization plans.

\end{document}